\documentclass[times,tighten]{aastex631}

\usepackage{amsmath}
\usepackage[table]{xcolor}
\usepackage{bm}
\usepackage{mathrsfs}
\usepackage{xcolor}
\usepackage{physics}
\usepackage{sansmath}

\usepackage{seqsplit}

\usepackage[T1]{fontenc}
\usepackage{times}
\usepackage{graphicx}
\usepackage{url}
\usepackage{epsfig}
\usepackage{upgreek}
\usepackage{textcomp}
\usepackage{threeparttable}
\usepackage{threeparttablex}
\usepackage{booktabs}
\usepackage{ulem}
\usepackage{tikz}

\pgfkeys{
  /supernova/radius/.store in=\snRadius,
  /supernova/apex angle/.store in=\snApexAngle,
  /supernova/base/.store in=\snBase,
  /supernova/gap/.store in=\snGap,
  /supernova/border/.store in=\snBorder,
  /supernova/size/.store in=\snSize
}

\newcommand{\supernova}[1][]{%
  \leavevmode%
  \begingroup%
  \pgfkeys{%
    /supernova/.cd,%
    radius=0.34,%
    apex angle=48,%
    base=0.25,%
    gap=0.06,%
    border=0.45pt,%
    size=1,%
    #1%
  }%
  \pgfmathsetmacro{\snHalfBase}{0.5*\snBase}%
  \pgfmathsetmacro{\snHeight}{%
    \snHalfBase/tan(\snApexAngle/2)%
  }%
  \pgfmathsetmacro{\snBaseRadius}{%
    \snRadius+\snGap%
  }%
  \pgfmathsetmacro{\snTipRadius}{%
    \snBaseRadius+\snHeight%
  }%
  \pgfmathsetlengthmacro{\snScaledBorder}{%
    \snSize*\snBorder%
  }%
  \begin{tikzpicture}[
    baseline=-0.75ex,
    x=1em,
    y=1em,
    scale=\snSize
  ]%
    \foreach \angle in {0,45,...,315}{%
      \begin{scope}[rotate=\angle]%
        \path[
          fill=red,
          draw=yellow,
          line width=\snScaledBorder,
          line join=miter
        ]%
        (-\snHalfBase,\snBaseRadius) --
        (0,\snTipRadius) --
        (\snHalfBase,\snBaseRadius) -- cycle;%
      \end{scope}%
    }%
    \path[
      fill=red,
      draw=yellow,
      line width=\snScaledBorder
    ]%
    (0,0) circle[radius=\snRadius];%
  \end{tikzpicture}%
  \endgroup%
}

\usepackage{float}
\usepackage{hyperref}
\usepackage{subeqnarray}

\usepackage{amssymb}
\usepackage{color}
\usepackage{empheq}
\usepackage{cases}

\def\dotP{\dot{P}_0}

\def\ergs{{\mathrm{erg\,s^{-1}}}}

\def\kms{{\mathrm{km\,s^{-1}}}}

\def\pp{\partial}
\def\pVe{{V}_{\!{\rm e}}}

\def\Vshift{V_{\rm shift}}
\def\mathV{\mathscr{V}}
\def\sunm{M_{\odot}}

\usepackage{amssymb}
\usepackage{longtable}
\usepackage{multirow}

\newcommand{\mbh}{$M_\bullet$}

\def\mbh{M_{\bullet}}

\def\ergs{\rm erg~s^{-1}}

\def\kms{\rm km~s^{-1}}

\def\qg{q_{\rm g}}

\def\sunm{M_{\odot}}

\def\Tes{T_{\rm es}}
\def\sSMBH{s\kern -1pt@\kern-1pt SMBH-disk}
\def\Ve{V_{\rm e}}

\def\vstar{V_{\star}}

\def\ihep{State Key Laboratory for Particle Astrophysics, Institute of High Energy Physics,
Chinese Academy of Sciences, 19B Yuquan Road, Beijing 100049, China}

\def\naoc{National Astronomical Observatories of China, Chinese Academy of Sciences,
 20A Datun Road, Beijing 100020, China}

\def\ucas{School of Astronomy and Space Science, University 
of Chinese Academy of Sciences, 19A Yuquan Road, Beijing 100049, China}

\def\SHAO{Shanghai Astronomical Observatory, Chinese Academy of Sciences, 80 Nandan Road, Shanghai 230030, China}

\def\BNU{School of Physics and Astronomy, Beijing Normal University, Beijing 100875, China}

\def\BNULab{Key Laboratory of Multiscale Spin Physics (Beijing Normal University), Ministry of Education, Beijing 100875, China}

\def\HZUST{Department of Astronomy, School of Physics, Huazhong University of Science and Technology, Luoyu Road 1037, Wuhan, China}

\def\DoAPKU{Department of Astronomy, School of Physics, Peking University, Beijing 100871, China}

\def\KIAA{Kavli Institute for Astronomy and Astrophysics, Peking University, Beijing 100871, China}

\def\ZZU{School of Physics, Zhengzhou University, Zhengzhou, 450001, China}

\def\WLU{Department of Astronomy, Westlake University, Hangzhou, Zhejiang 310030, China}

\def\Tsinghua{Department of Astronomy, Tsinghua University, Beijing 100084,  China}

\begin{document}

\title{\Large Infall-outflow interactions govern evolution of little red dots}

\author{Jian-Min Wang}
\affil{\ihep}
\affil{\ucas}
\affil{\naoc}

\author{Jia-Qi Feng}
\affil{\ihep}
\affil{\ucas}

\author{Yan-Rong Li}
\affil{\ihep}

\author{Hao Zhang}
\affil{\ihep}
\affil{\ucas}

\author{Yu-Yang Songsheng}
\affil{\ihep}

\author{Yu Zhao}
\affil{\ihep}
\affil{\ucas}

\author{Feng-Na Fang}
\affil{\ihep}

\author{Chen-Liang Huang}
\affil{\SHAO}

\author{Pu Du}
\affil{\ihep}

\author{Wei-Jian Guo}
\affil{\naoc}

\author{Chen Hu}
\affil{\ihep}

\author{Cheng Cheng}
\affil{\naoc}

\author{Minyong Guo}
\affil{\BNU}
\affil{\BNULab}

\author{Lin-Hua Jiang}
\affil{\DoAPKU}
\affil{\KIAA}

\author{Hui Li}
\affil{\Tsinghua}

\author{Jun-Rong Liu}
\affil{\ZZU}

\author{Ying-Jie Peng}
\affil{\DoAPKU}
\affil{\KIAA}

\author{Yong Shi}
\affil{\WLU}

\author{Jie Wang}
\affil{\naoc}

\author{Xi-Lu Wang}
\affil{\ihep}

\author{Qing-Wen Wu}
\affil{\HZUST}

\author{Yan-Jun Xu}
\affil{\ihep}

\author{Yi-Peng Zhao}
\affil{\ihep}

\author{Zhen-Ya Zheng}
\affil{\SHAO}

\begin{abstract}
Despite intensive investigations, the JWST-discovered little red dots (LRDs) remain growing puzzles as to their physical nature including the origins of UV continuum and exponential profiles of broad Balmer lines, the prevalence of absorption features in these lines and non-detection of variations.
Here we report three correlations among the scattering velocities ($\pVe$) obtained from the profiles, absorption trough shifts ($\Vshift$), and rest-frame ultraviolet continuum luminosity ($L_{\rm UV}$) in the largest sample of LRDs.
In the $\Vshift-\pVe$ plane, there are two distinct populations, both exhibiting their own correlations, together pointing to an association between absorber dynamics and origins of the exponential profiles.
A canonical model of infall-outflow interacting system (IOIS) formed during collapse of primordial clouds is developed to explain the correlations.
The model shows horseshoe-shaped and horn-shaped evolutionary tracks which are in agreement with the observed $\Vshift-\pVe$ and $\Vshift-L_{\rm UV}$ planes.
Moreover, we show that warm electrons produced by the IOIS play dual roles in formation of the exponential profiles and yields of prominent UV continuum.
We draw a conclusion that the evolution of LRDs is governed by the competition between stellar outflow-feedback from galactic centers and the collapse-driven infall of primordial clouds.
\end{abstract}

\section{Introduction}
The LRDs discovered by JWST  \citep{Labbe2023a,Harikane2023,Matthee2024,Maiolino2024} puzzle astronomers in many aspects \citep{Inayoshi2026}.
The warm-electron scattering (WES) model, which explains the exponential profiles of the Balmer lines \citep{Weymann1970,Laor2006,Huang2018} described by $F_{\lambda}\propto e^{-V/\Ve}$, provides a compelling solution to the issuses of overmassive black holes \citep{Rusakov2026,Naidu2025,Sneppen2026,Matthee2026,Scholtz2026,Juodzbalis2026}, where $\pVe$ is the exponential velocity. 
The seed of the exponential profiles is from the ionized gas in vicinity of less massive black holes in galactic centers formed via direct collapse of primordial clouds \citep{Cenci2025,Pacucci2026b,Chon2026}. 
As a new characteristic of the LRDs, the commonly observed Balmer narrow-absorption features \citep{Davis2026,Juodzbalis2026,Torralba2026b,Rusakov2026,Zhuang2025,Sneppen2026,Juodzbalis2026,Yanagiesawa2026} are formed around a distance of $D_{\rm abs}\sim R_{\rm LRD}$ (the LRD sizes), however, they are extremely rare in active galactic nuclei \citep[AGNs;][]{Shangguan2026}.
The dynamical timescales are $\Delta t_{\rm abs}\sim D_{\rm abs}/\Vshift
\approx 1.0\,R_{100}V_{100}^{-1}\,$Myr, roughly similar to that of free-fall collapse of primordial gas clouds, where $R_{100}=R_{\rm LRD}/100\,$pc and $V_{100}=\Vshift/100\,\kms$.
Moreover, the absorption features are characterized by either redshifted, blueshifted or vanishing offset velocities ($\Vshift$), implying co-existence of inflows and outflows at large scales because of non-detection of variations \citep{LiuZR2026}.
All these observations pose new puzzles for the current understanding of the LRDs.
This implies that these absorbers are potentially linked with the collapse-driven infall (CDI) or outflows from galactic centers.
In the meanwhile, the energies released by the collapse are channelled into electrons responsible for the exponential profiles and a significant fraction of UV continuum luminosity ($L_{\rm UV}$), whose origins remain open \citep{Ando2026}.

In this paper, we find evidence for a physical connection between the dynamics of absorbers, maintenance of the WES gas, UV continuum and no variability.
A canonical model of infall-outflow interacting system (IOIS) of collapsing primordial clouds is developed to explain such a connection, revealing evolutionary tracks from observations.

\begin{figure} 
\centering
{\includegraphics[clip,width=\textwidth]{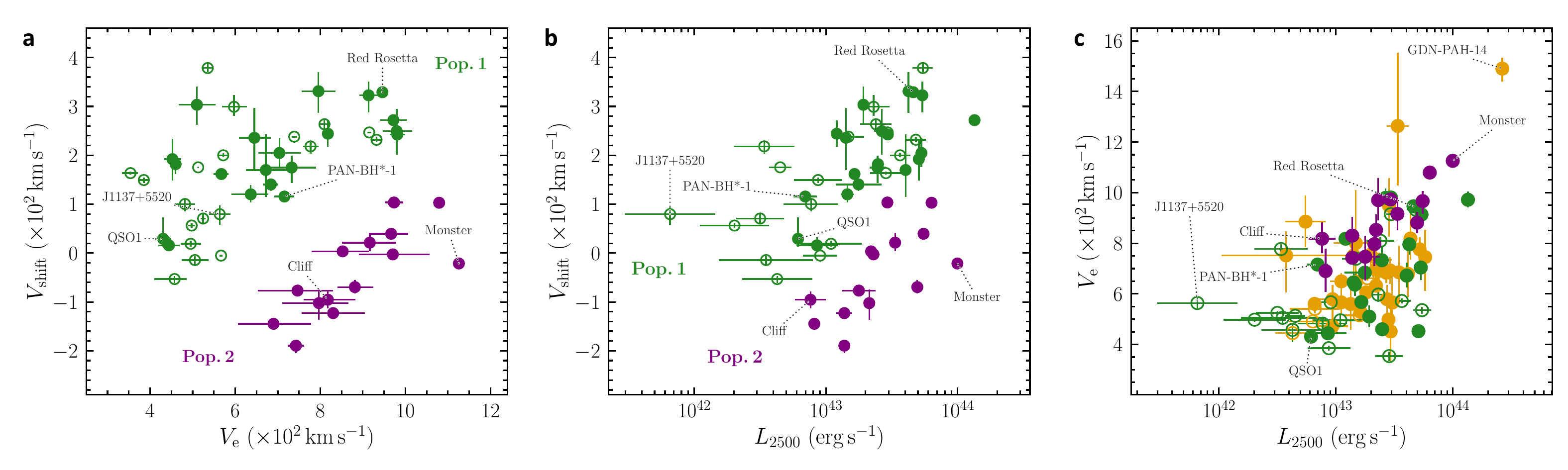}}
\caption{\footnotesize Spectral relations among the absorption features, velocities of exponential profiles and UV continuum luminosities.
Panel {\textbf{a:}} the $\Vshift-\pVe$ plane, which shows two populations identified by the subspace clustering method introduced in \S\ref{sec:robustness}. 
Circles are analogs of the LRDs discovered in local Universe.
Both populations show their own $\Vshift-\pVe$ correlations.
Panel {\textbf{b:}} the $\Vshift-L_{2500}$ relation.
Though there is no correlation for the entire sample, Pop.1s and Pop.2s show their own significant correlations.
Panel {\textbf{c:}} the $\pVe-L_{2500}$ plane, where the two populations mix with each other and follow the same relation.
Yellow points are exp-LRDs without absorption features.
We show that the two populations result from the IOIS of collapsing primordial clouds with stellar feedback from the core proto-bulges.
}
\label{fig:Ve-Vshift}
\end{figure}

\section{Two distinct populations from observations}%
The present sample is described in \S\,\ref{sec:sample}.
There are 91 objects with exponential profiles (hereafter exp-LRDs) listed in Table\,\ref{tab:exp-LRDs}, and 78 LRDs with Gaussian profiles (hereafter Gauss-LRDs, to be reported separately). 
Therefore, at least $\sim 54\%$ of the LRDs exhibit exponential Balmer-line profiles though the present sample (the largest so far) is heterogeneous, indicating that exp-LRDs are prevalent.
Two examples of the exp-LRDs with blueshifted and redshifted absorption features are shown in Figure\,\ref{fig:Fitting-examples}.
We find that 53 of 91 exp-LRDs show absorption features in light of the current spectral resolution of NIRSpec.
This fraction is much higher than the statistics of small samples \citep{Juodzbalis2026,Scholtz2026,Yanagiesawa2026}; by contrast, only $\sim 10\%$ of Gauss-LRDs show the features.
The simple statistics shows that the absorbing clumps have a covering factor of $f_{\rm cov}\approx 58\%$ if we assume that they are isotropically distributed over the $4\pi$ solid angle.
The prevalence of absorption features in the exp-LRDs suggests that the absorbers are intrinsically associated with the origins of warm electrons.

Figure\,\ref{fig:Ve-Vshift}\textbf{a} clearly reveals two populations separated by distinct correlations in the $\Vshift-\pVe$ plane.
We refer to them as  Population\,1s and 2s (hereafter Pop.\,1s and 2s) with Spearman rank correlation coefficients and corresponding $p$-values of $(r_{\rm s},p_{\rm s})=(0.64, 1.1\times10^{-5}),(0.82, 3.3\times10^{-4})$, respectively.
Roughly, the two populations are distinguished by the absorption offset velocities in the $\Vshift-\pVe$ plane.
Pop.\,1s (including all the local analogs) have blueshifted absorption features and Pop.\,2s (mostly) have redshifted ones, but both populations contain a few objects with opposite cases.
The Kolmogorov–Smirnov test yields a significance exceeding 5.6\,$\sigma$ for the bimodal $\Vshift-\pVe$ correlations of exp-LRDs, confirming that the two populations are statistically distinct (see \S\ref{sec:robustness}). 
Given that $\pVe$ represents the thermal state of the scattering electrons \citep{Laor2006} (see also subsequent sections), the $\Vshift-\pVe$ correlations directly couple the thermal state of the WES gas to the dynamics of cold absorbers. 
While $\Vshift$	is traditionally interpreted as simple inflows or outflows, this correlation raises a critical puzzle: what determines whether an LRD drives blue- or red-shifted absorption, and why are these kinematic features so tightly linked to the WES gas?

Figure\,\ref{fig:Ve-Vshift}\textbf{b} shows the $\Vshift-L_{2500}$ plane, where $L_{2500}$ is the 2500\,\AA\, luminosity in UV bands.
There is no correlation for the entire sample, however, it is obvious that $\Vshift-L_{2500}$ correlations exist for each population as distinguished in the $\Vshift-\pVe$ plane.
The Spearman rank correlation coefficients and corresponding $p$-values are $(r_{\rm s},p_{\rm s})=(0.71, 3.4\times10^{-7}),(0.75, 2.0\times10^{-3})$ for Pop.\,1s, and 2s, respectively.

This plot further reinforces the intrinsic difference between the two populations.
If accelerations of the cold clumps were driven by the UV continuum, this would imply that the large differences of absorber's dynamics depend on radiation pressure due to their optical depth ($\tau_{\rm a}$) of H$\alpha$ photons. 
However, there are no systematic differences among $\tau_{\rm a}$ as shown by in Figure\,\ref{fig:Ve-Balmer}, where $\tau_{\rm a}$ is obtained by fitting spectra in \S\,\ref{sec:sample}.
As results, alternatively, both $\Vshift$ and $L_{2500}$ are caused by the same mechanism as we demonstrate subsequently.

Figure\,\ref{fig:Ve-Vshift}\textbf{c} shows the $\pVe-L_{2500}$ relation of the total exp-LRDs including those without absorption features.
It shows a significant non-linear correlation between $\pVe$ and $L_{\rm UV}$ for the entire sample, with a Spearman rank correlation coefficient and corresponding $p$-value of $(r_{\rm s},p_{\rm s})=(0.5,1.3\times 10^{-6})$.
In light of the physical meanings of $V_{\rm e}$, we expect that the $\pVe-L_{\rm UV}$ relation can be used to explore whether the observed UV continuum originates from the electrons.
Figure\,\ref{fig:Ve-Vshift}\textbf{c} shows a significant non-linear correlation between $\pVe$ and $L_{\rm UV}$ for the entire sample.
Several remarks are pointed out.
The exp‑LRDs without absorption features also follow the same relation, indicating that their absorbing clumps lie out of the observer’s line of sight.
This fact supports the idea that the percentages of LRDs with absorption features is determined by the covering factor of clumps.
Second, the two populations are not distinguished in the $\pVe-L_{2500}$ plane though Pop.2s have less scatter than Pop.1s.
This indicates that mechanisms for $\pVe$ and $L_{\rm 2500}$ could be the same for both Pop.1s and Pop.2s.
The $\pVe$ and $L_{\rm 2500}$ correlation clearly provides evidence that the warm electrons have dual roles in contributing substantially to both the observed UV continuum and the exponential profiles.
Naturally the scattering electrons and UV continuum are co-spatial.

The three observables of $\Vshift$, $\pVe$ and $L_{2500}$ are found to be correlated with each other, indicating that the gaseous dynamics with dissipation of kinematic energies and origins of the scattering electrons are coupled.
Their correlations are suggestive of the necessity of developing a global scenario for the exp-LRDs systematically explaining these observed properties including the potential evolutionary relations.
Actually, the prevalence of blueshifted, redshifted exp-LRDs, in particular, those objects with vanishing offset velocities, prompts us to consider the dynamical interactions between outflows and infall at galactic scales, which are driven by spatially in-homogeneous collapse of primordial clouds.
A dynamical model unifying the two populations is the theoretical goal of the present paper for evolution of LRDs in \S\,\ref{sec:toymodel}.

\begin{figure} 
\centering
{\includegraphics[clip,width=0.9\textwidth]{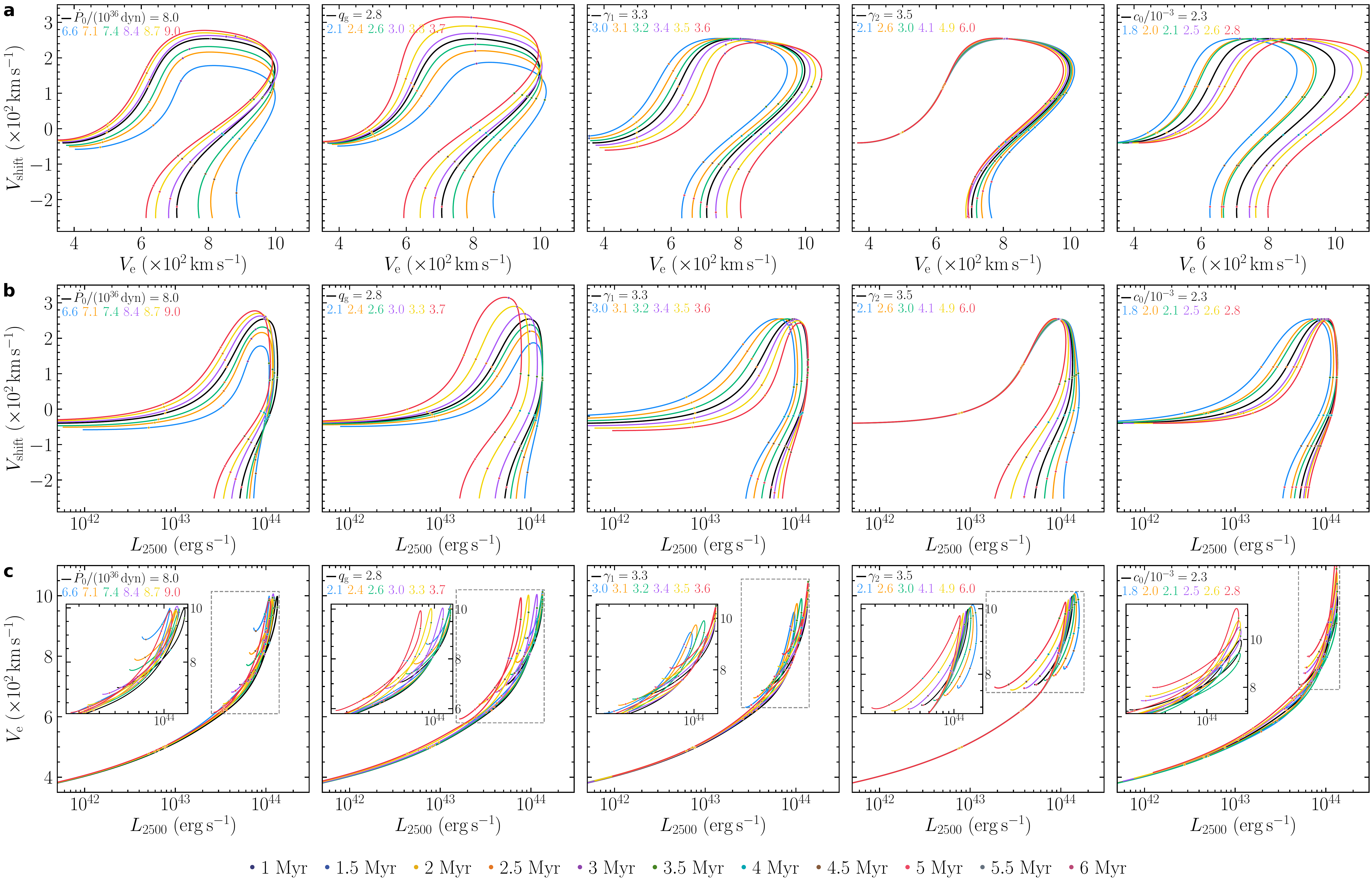}}\hfill
\caption{\footnotesize Dynamical, radiative and thermal solutions of the IOIS.
The case for a primordial cloud with the fixed $(M_{\rm gas,0},R_{\rm out,0})=(1.4\times10^{10}\sunm, 1.2\,$kpc) shows dependence of the IOIS solutions on feedback momentum rates ($\dotP$), density distributions of primordial clouds ($\qg$), rising and declining indices of the stellar feedback ($\gamma_1,\gamma_2$) and the ram-pressure compression factor ($c_0$).
Panel {\textbf{a:}} the horseshoe-shaped evolutionary tracks in the $\Vshift-\pVe$ plane of the IOIS solutions.
Panel {\textbf{b:}} the horn-shaped tracks in the $\Vshift-L_{2500}$ plane.
Panel {\textbf{c:}} very sharp turnaround curves in the $\pVe-L_{2500}$ plane when $L_{2500}$ gets bright enough.
The sub-plots inside the panels are shown for clarifications of narrower ranges.
}
\label{fig:M1R1}
\end{figure}

\begin{figure} 
\centering
{\includegraphics[clip,width=0.9\textwidth]{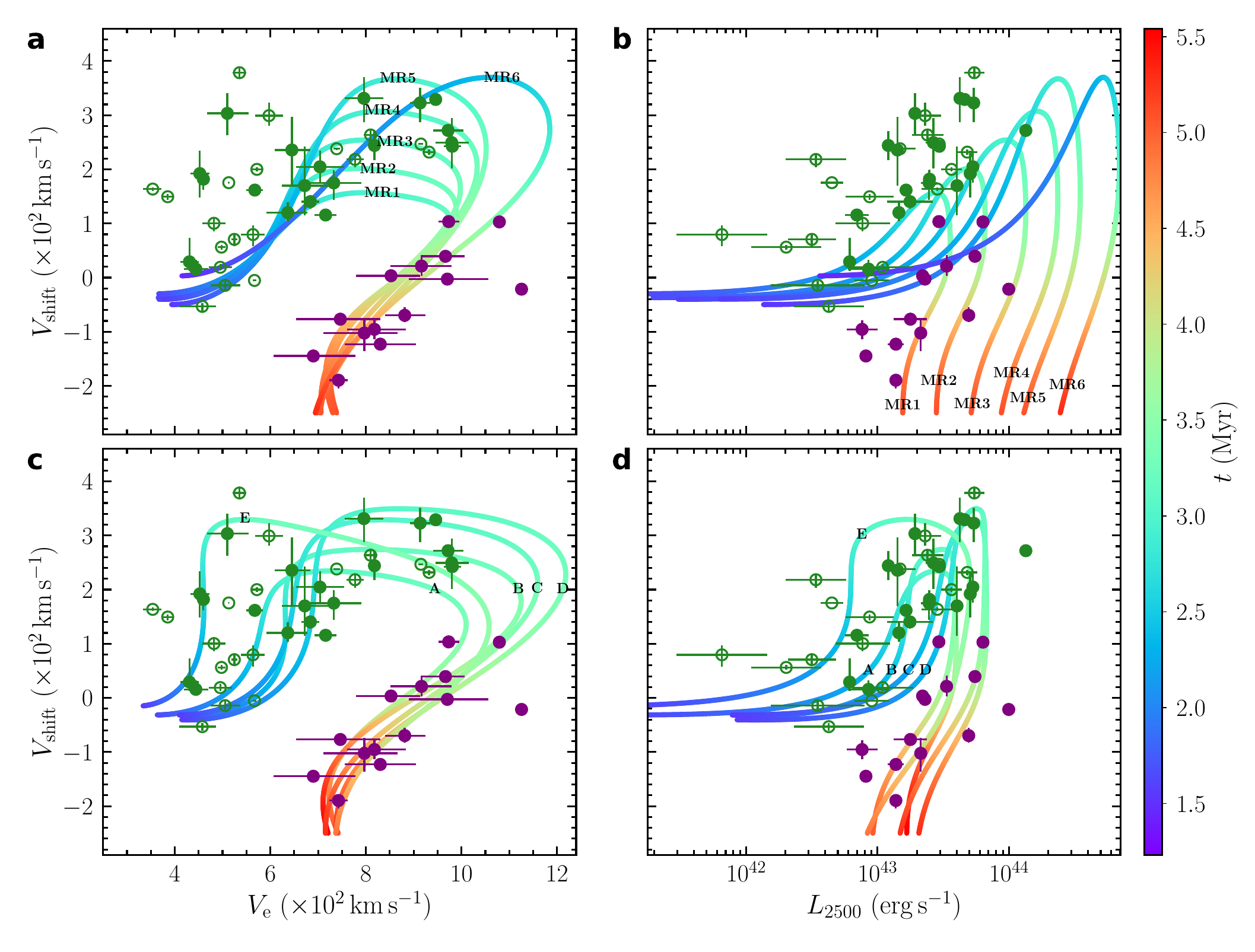}}
\caption{\footnotesize
Comparisons of series solutions of the IOIS models with observations in the $\Vshift-\pVe$ and $\Vshift-L_{2500}$ planes. 
The initial conditions of $(M_{\rm gas,0},R_{\rm gas,0})$ are fixed for MR1-MR5, and other parameters are listed in Table\,\ref{tab:combined-model-parameters}.
Panel~{\textbf{a:}} the horseshoe tracks versus $M_{\rm gas,0}/R_{\rm gas,0}$ and $c_0$, and MR6 shows more extreme behaviors with high-$\pVe$ and high-$\Vshift$.
Panel~{\textbf{b:}} the corresponding $\Vshift-L_{2500}$ plane, indicating that the $\Vshift-\pVe$ tracks can be partially covered but poorly encompass the $\Vshift-L_{2500}$ tracks.
Panels\,{\textbf{c:}} and {\textbf{d:}}  the tracks after adjustment of parameters in order to cover most of the observational points.
The two plots show the robustness of the present IOIS model, but there are still a few LRDs characterized by high-$\Vshift$ and low-$\pVe$.
These objects could have such strong stellar feedback that the primordial clouds are fully blown away breaking the IOIS.
}
\label{fig:MR_velocity}
\end{figure}

\section{Theoretical IOIS of collapsing primordial clouds}
The presence of numerous brightest galaxies in high-$z$ Universe motivates the idea that the LRDs could be descendants of the galaxies after the feedback-free phase \citep{Dekel2025} in light of their number density being approximately the same as that of LRDs.
Considering the inside-out fast growth of compact proto-bulges \citep{Dekel2025,Baker2025}, we show below that the proto-bulges will impact on the CDI of the primordial clouds with non-uniform density, leading to the two populations.
Detailed equations of the IOIS model are given in \S\,\ref{sec:toymodel}, but we briefly describe the main physics below.

\subsection{Collapse} For simple illustrations, we consider a radially inhomogeneous spherical cloud \citep{Pacucci2025} with two typical densities.
The outskirts of the cloud are collapsing with a timescale of $t_{\rm out}\approx 5\,n_{2}^{-1/2}\,$Myr, and the core with a timescale of $t_{\rm core}=0.5\,n_{4}^{-1/2}$Myr, where $n_{2}=n_{\rm out}/10^2\,{\rm cm^{-3}}$ is the outskirt density ($R_{\rm out}\sim 1\,$kpc) and $n_{4}=n_{\rm core}/10^4\,{\rm cm^{-3}}$ is the core density ($R_{\rm core}\sim 100\,$pc) as typical parameters of primordial clouds \citep{Dekel2023}.
Accordingly, the typical masses of the outskirts are about $M_{\rm outskirt}\approx 10^{10}\,\sunm$, and the proto-bulge of
$M_{\rm PB}\approx10^9\,\sunm$, and we find $M_{\rm PB}\ll M_{\rm outskirt}$.
This initial dense core satisfying the feedback-free conditions will undergo instantaneous starbursts in the inside-out mode, which has been observed in a high-$z$ galaxy \citep{Baker2025}.
Collapse of the cloud cores driven by self-gravity instability \citep{Hunter1964,Abel2000} rapidly converts the core gas into thousands of star clusters (denoted as proto-bulges) without stellar feedback \citep{Dekel2023}, appearing as high-$z$ bright  galaxies \citep{Dekel2023}.
Given top-heavy starbursts in the core, the bright phase of these galaxies is short-lived.
On the other hand, outskirt collapse of the clouds, which is described by Eqs.\,(\ref{eq:rhog}) and (\ref{eq:Vg}) in \S\,\ref{sec:toymodel}, is significantly slower than the proto-bulge formation.
During the collapse, 
the CDI will interact with outflows from the proto-bulges, giving rise to the LRD phenomena. 

\subsection{Stellar feedback}
We consider the stellar feedback from the proto-bulge, in which population III stars (hereafter pop-III stars) dominate \citep{Dekel2025}.
Stellar winds of these stars are weak, but core-collapse supernovae (CCSNs) of the stars have strong feedback to the surroundings, depending on initial mass function (IMF).
A large number of numerical simulations of pop-III stars have shown diverse IMFs \citep[see a summary of IMF in Fig.\,1 in][]{Venditti2026} but a double power-law like IMF appears \citep{Hirano2014,Hirano2015} for mass ranges of $m_*\in(10-10^3)\sunm$.
Moreover, the IMF of pop-III stars from LIGO detection of gravitational waves is described by double power-laws \citep{Golomb2024}.
In such a circumstance, stellar feedback can be in principle approximately described by a double power-law function of time (Eq.\,\ref{eq:dotMSF}).
The rising phase continues with an index of $\gamma_1$ until the turning time $t_0$.
After its peak, the feedback decays with an index of $\gamma_2$.
According to main sequence lifetimes of pop-III stars ($m_*\gtrsim 10\,\sunm$), we take $t_0=2-3\,$Myr, which is consistent with results from {\tt{Starburst}} \citep{Leitherer1999}.
An additional parameter is $a_t$ for minor adjustments of the peak feedback.

\begin{figure*}
\centering
\includegraphics[clip,width=0.9\textwidth]{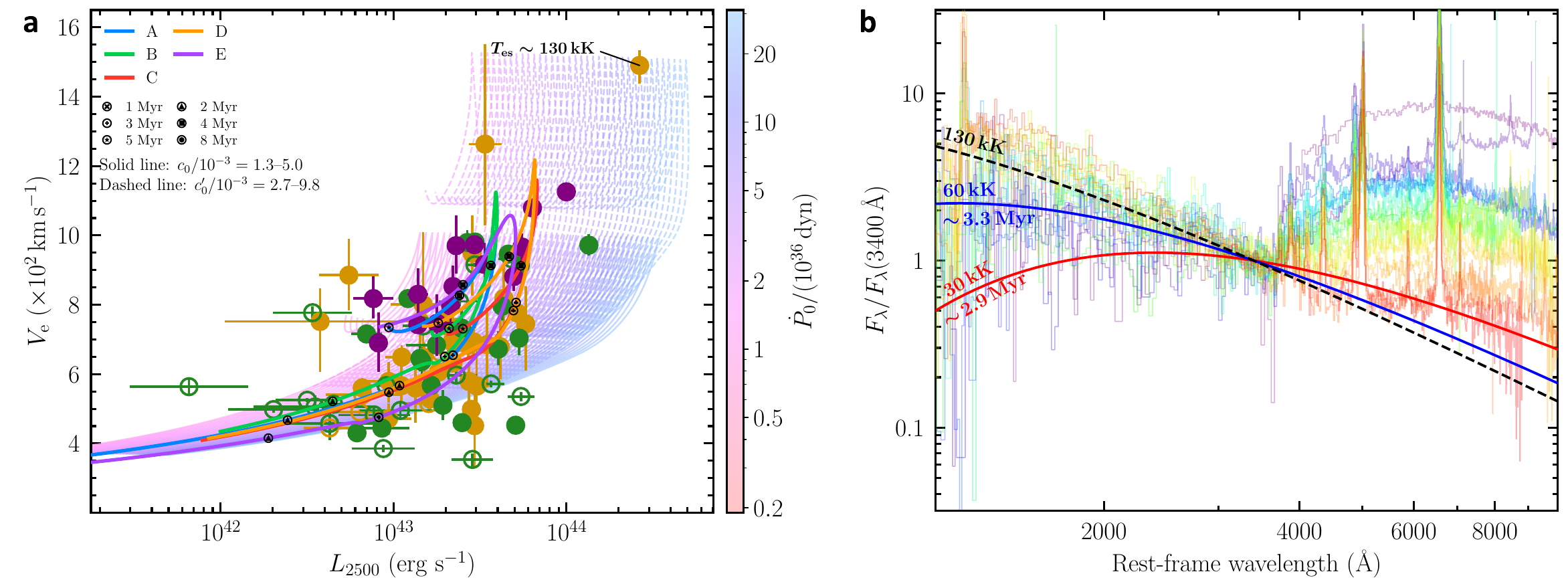}

\caption{\footnotesize
Panel\,{\textbf{a:}}
Comparison of the IOIS models with observations in the $\pVe-L_{2500}$ plane.
The IOIS model parameters are the same  as those in Figures\,\ref{fig:MR_velocity}{\textbf{c}} and \ref{fig:MR_velocity}{\textbf{d}}.
The colored solid curves are models A-E, respectively.
The dashed color-coded tracks are for higher values of $c_0$, yielding high-$\pVe$ for extreme objects. 
Panel\,{\textbf{b:}} The thermal bremsstrahlung emissions from the warm electrons are compared with the UV bands of the assembled SEDs of the LRDs. 
The curves are labeled by the electron temperatures and the IOIS ages. 
The theoretical spectra provide good coverage of the observed spectral shapes.} 
\label{fig:Ve-LUV}
\end{figure*}

\subsection{Evolutionary tracks and radiation in UV continuum} 
Interactions between the infall and outflows are unavoidable, forming an isothermal shocked shell \citep{Chevalier1983,Dekel2025}.
This isothermal condition can be justified by the fact that the cooling timescales are much shorter than the dynamical timescales for the typical values of the present case (see subsequent estimations of $c_0$).
The geometrically thin-shell approximation of colliding flows, i.e., the shell-thickness  ($\Delta R_{\rm sh}$) is much smaller than its radius $R_{\rm sh}$, is usually employed \citep{Chevalier1983}, where only density and temperature discontinuities appear as shocks.
However, for the present case, we introduce the slim-shell approximation ($0.1\lesssim\Delta R_{\rm sh}/R_{\rm sh}\lesssim 1$) in which star formation, warm medium and cold clumps have to be considered.
Detailed equations of the IOIS are given in \S\,\ref{sec:toymodel}, but a brief description of the slim-shell is given below.
A thickness parameter ($\beta$) is introduced in order to close up the collision equations of the IOIS.
A fraction ($\eta_{\rm e}$) of dissipated kinetic energies of the IOIS is assumed to be channelled into the radiation of warm electrons (Eq.\,\ref{eq:Lrad}), and the maintenance of the warm electrons is governed by compression of the slim-shell through ram pressures of the infall and outflows (see Eq.\ref{eq:heating}).
Conservation equations of mass and momentum of the CDI and outflows along with the inner structure of the slim-shell equations constitute the full description of the IOIS.

With solutions of the warm electrons from the IOIS equations, the scattering velocity of the H$\alpha$ exponential profile is approximated by $\pVe\approx(428\tau_{\rm es}+370)\,T_4^{1/2}\,{\rm km\,s^{-1}}$ derived from Monte Carlo simulations \citep{Rusakov2026}, where $\tau_{\rm es}$ is the Thomson optical depth of the WES regions, and $T_4=\Tes/10^4\,$K is the temperature.
In the meanwhile, we calculate the thermal bremsstrahlung emissions of the electrons 
 $L_{\rm Bol}({\rm es})=4\pi R_{\rm sh}^2\Delta R_{\rm sh}\epsilon_{\rm ff}$ in the IOIS model, where $\epsilon_{\rm ff}=1.68\times 10^{-27}n_{\rm es}^2T_{\rm es}^{1/2}\,{\rm erg\,s^{-1}cm^{-3}}$ is the bremsstrahlung emissivity and the Gaunt factor $g_{\rm ff}\approx 1.2$ is taken \citep{Rybicki1979}.
Additionally, the pressure balance between the absorbers and the medium of warm gas determines the density of the absorbers ($n_{\rm cl}$).
Spectral properties of the absorbers depend on self-consistent radiative transfer: their column density, temperature and surrounding UV radiation environment, but this is much beyond the scope of the present paper.
Detailed radiative transfer \citep{Chang2026} is needed for its emergent spectra from the cold clumps inside the slim-shell.
Given initial parameters of the IOIS, the evolutionary tracks in the $\Vshift-\pVe$ plane can be calculated by solving the IOIS equations.

In \S\,\ref{sec:toymodel}, detailed properties of the IOIS evolution are provided, but we only show the major results in Figure\,\ref{fig:M1R1}.
Table\,\ref{tab:combined-model-parameters} lists all the parameters and their values for different models.
Generally, the IOIS solutions show horseshoe-shaped tracks with downward openings in the $\Vshift-\pVe$ plane and horn-shaped tracks in the $\Vshift-L_{\rm UV}$ plane in Figure\,\ref{fig:M1R1}.
The two planes jointly provide constraints on the ranges of model parameters.

In the $\Vshift-\pVe$ plane, the horseshoe tracks are characterized by three phases.
Generally, the horseshoes have vertical, horizontal shifts  (i.e., $\Vshift$- and $\pVe$-shifts) and changes of its openings with some parameters.
First is the rising phase, whose slopes are mainly governed by $\qg$ and $\gamma_1$.
Figure\,\ref{fig:M1R1}\textbf{a} shows that the larger $\qg$ and $\gamma_1$ the steeper the rising slopes of the $\Vshift-\pVe$ relation.
The momentum rate $\dotP$ sensitively determines the tip $\Vshift$ of the slim-shell and the temperature of the warm electrons.
$c_0$ drives the horseshoes to $\pVe$-shifts without changes of the shapes as $\pVe\propto c_0^{1/2}$ for given ram pressures.
The tracks are not sensitive to $\gamma_2$.
As shown by Figure\,\ref{fig:Ve-Vshift}\textbf{a}, Pop.\,1s have larger scatters than Pop.2s in the $\Vshift-\pVe$ plane, and this suggests the roles of the diversity of initial outflows in the scatters.
Second is the turning phase, namely the middle part of the horseshoes, where the outflows are initially suppressed by the CDI until it dominates.
We find that 1) $\Vshift$-shifts depend on $\dotP$ and $\qg$, and 2) $\pVe$-shifts on $\gamma_1$ and $c_0$.
Except for $\Vshift$-shifts and $\pVe$-shifts, the length and slopes of this phase depend on some parameters, such as, the interval between the peaks of outflows and CDI (mainly by $\qg$, but also by gas dynamics represented by coefficients of the polytropic relation).
We find that the lower $\dotP$ and the larger $\qg$ (larger radial gradient of gas density), the narrower the turning phase.
Third, the decline phase of the horseshoes simply depends on $\dotP$, $\qg$, and weakly on $\gamma_2$.
Decreasing $\dotP$ and increasing $\qg$ result in steeper declines of the $\Vshift-\pVe$ relation.
Fourth, the openings of horseshoe tracks change with $\dotP$, $\qg$ and $\gamma_1$.

In Figure\,\ref{fig:M1R1}\textbf{b}, we show the $\Vshift-L_{2500}$ plane, exhibiting the horn-shaped tracks for the same values of parameters in Figure\,\ref{fig:M1R1}\textbf{a}.
First is the flat part between $10^{42}-10^{43}\,\ergs$, which lasts about $\sim 2\,$Myr.
After this flat part, $\Vshift$ increases with $L_{2500}$ quite fast until the horn tips drop dramatically sharply, and its slopes are sensitive to $\dotP,\qg$, $\gamma_1$ and $c_0$.
Third, $\dotP$, $\qg$ and $\gamma_1$ govern the $L_{2500}$- and $\Vshift$-shifts of the horns.
Last, $c_0$ drives the rising part of the $\Vshift-L_{2500}$ relation but has a weaker effect on the declining part.

We show theoretical $\pVe-L_{2500}$ curves in Figure\,\ref{fig:M1R1}\textbf{c} corresponding to the previous parameters.
Generally, the curves are insensitive to ($\dotP,\qg,\gamma_1,\gamma_2$) except for $c_0$ but with sharp turnaround phases.
Turnaround phases have more complex behaviors.
In order to show the properties, we plot sub-figures inside the panels.
It is more sensitive to changes of $c_0$ when $L_{2500}$ gets higher, in particular, the direction of the turnarounds can be changed.
We change $c_0$ from $1.3-5.0\times 10^{-3}$ as shown in Figure\,\ref{fig:M1R1}\textbf{c} so that $\pVe$ increases to $1500\,\kms$, which is consistent with our scaling estimations.
The insensitivity of the $\pVe-L_{2500}$ curves to ($\dotP, \qg, \gamma_1, \gamma_2$) except for $c_0$ implies that the two populations in the $\Vshift-\pVe$ plane are not distinguished (i.e., the CDI dominates or stellar feedback does). 
Actually, this is because both $\pVe$ and $L_{2500}$ are determined by energy dissipation of the IOIS.

\section{Comparisons of theoretical models with observations}
In the $\Vshift-\pVe$ plane, Figure\,\ref{fig:MR_velocity}\textbf{a} shows dependence of evolutionary tracks on major parameters of $(M_{\rm gas,0},R_{\rm gas,0},c_0)$ for a general comparison with observations.
We denote $M_{\rm gas,9}=M_{\rm gas,0}/10^9\,\sunm$, $R_{\rm gas,1}=R_{\rm gas,0}/1\,{\rm kpc}$ and $\mathscr{M}_R=M_{\rm gas,9}/R_{\rm gas,1}$.
Since $\pVe\propto T_{\rm es}^{1/2}\propto c_0^{1/2}p_{\rm ram}^{1/2}M_{\rm gas,0}^{-1/2}R_{\rm gas, 0}^{3/2}\propto c_0^{1/2}\mathscr{M}_R^{1/2}$, it implies that $\pVe$ is more sensitive to the three parameters, where we use approximations of $p_{\rm ram}\propto \dot{M}_{\rm g}V_{\rm g}/R_{\rm gas,0}^2\propto M_{\rm gas,0}/R_{\rm gas,0}t_{\rm ff}^2\propto M_{\rm gas,0}^2R_{\rm gas,0}^{-4}$.
From MR1 to MR5, the model parameters given in Table\,\ref{tab:combined-model-parameters} correspond to $\mathscr{M}_R^{1/2}=(2.5,2.7,3.4,4.2,5.2)$. 
The ratio of $M_{\rm gas,9}/R_{\rm gas, 1}^3\approx 8$ keeps for MR1-MR5 in order to constrain the evolutionary lifetime of these tracks at approximately 5\,Myr.
For simplest estimation, the tip velocity of the horseshoes is determined by $\Vshift\propto \mathscr{M}_R^{1/2}$ and $\pVe\propto c_0^{1/2}\mathscr{M}_R^{1/2}$.
It is found that the horseshoes shift in parallel towards high-$\Vshift$ and high-$\pVe$ when $\mathscr{M}_R$ increases from MR1 to MR5.
We find that the tip-$\Vshift$ of the horseshoes from numerical calculations follows the scaling changes approximately as shown in Figure\,\ref{fig:MR_velocity}\textbf{a}.
We note, however, that there are some objects deviating above these horseshoes.
MR6 shows the track with narrower turning phase and more inclinations covering different regions.
Figure\,\ref{fig:MR_velocity}\textbf{b} shows the corresponding $\Vshift-L_{2500}$ tracks.
It is clear that MR4, MR5 and MR6 have too bright UV luminosities compared with observations in UV bands whereas other models generate too slow $\Vshift$.
These plots show that the IOIS model can produce various tracks in wide ranges of the model parameters, and we have to jointly employ the $\Vshift-\pVe$ and $\Vshift-L_{2500}$ planes to constrain the parameters.

In Figures\,\ref{fig:MR_velocity}\textbf{c} and \ref{fig:MR_velocity}\textbf{d}, we show the solutions of models from A-E covering more objects in order to satisfy both the $\Vshift-\pVe$ and $\Vshift-L_{2500}$ planes, in particular, model E can cover those with high-$\Vshift$ and low-$\pVe$ in $\Vshift-\pVe$ plane and those with high-$\Vshift$ and low-$L_{2500}$. 
The large scatters of Pop.1s in the $\Vshift-\pVe$ plane can be explained by these models listed in Table\,\ref{tab:combined-model-parameters}, in the meanwhile, the models can reproduce the small scatters of Pop.2s in the $\Vshift-\pVe$ plane.
The joint constraints of the two planes greatly reduce spaces of the model parameters, and various shapes of the horseshoe tracks turn out the robustness of the IOIS models for the LRDs.

In Figure\,\ref{fig:Ve-LUV}\textbf{a}, we show the comparison of models A-E with the observed $\pVe-L_{2500}$ relation, covering all the observational points.
Moreover, Figure\,\ref{fig:Ve-LUV}\textbf{b} shows comparisons of the theoretical bremsstrahlung emissions from the IOIS model with the normalized spectral energy distributions (SEDs), indicating consistency between the models and the observed SEDs.
This indicates that the warm electrons are playing dual roles in both radiation of UV continuum and Thomson scattering broadening H$\alpha$ line.
We change $c_0$ for the most extreme object: GDN-PAH-14.
We also note the evolutionary implications in the $\pVe-L_{\rm UV}$ plane, starting from low-($\pVe, L_{\rm UV}$) to high-($\pVe, L_{\rm UV}$) but with short turning phase after the maximum $\pVe$.
Since the UV continuum is mainly contributed from the warm electrons at scales of 100\,pc in the IOIS models, variations in the observed UV continuum are expected to be substantially constant within a few hundred years, which is different from the known variation patterns of normal AGNs.
Indeed, this is in agreement with the fact that the LRDs have very weak variability \citep{LiuZR2026,Brooks2026} though robust monitoring is going on \citep{Pacucci2026}. 

We note, on the other hand, that the UV continuum contributed by super-Eddington accretion onto the central less massive black hole should be considered in the late phases.
The current data is not able to exclude this contribution, but it should not dominate over the UV emissions from the warm gas inside the slim-shell.
Additionally, the star formation rates of $\dot{\cal{R}}\sim 1\sunm\,{\rm yr}^{-1}$ in the shell and collapsing outskirts are estimated by the calculations (see Figure\,\ref{fig:phy_diag}), giving rise to \citep{Kennicutt1998} $L_{\rm UV,\star}=7.1\times 10^{42}\left(\dot{\cal{R}}/1.0\sunm\,{\rm yr}^{-1}\right)\,\rm erg\,s^{-1}$ in the range of $(1500-2800)\,$\AA.
This can be neglected.

\section{Further tests}
A key test should be done for the horseshoe distributions of the exp-LRDs  with more data.
First, the tip objects of the two populations merit dedicated searches.
They show large-$\Vshift$ and high-$\pVe$, in particular, the maximum-$\pVe$ is expected if the outskirt part of the primordial clouds would be fully blown away by the strong feedback of the proto-bulge or AGN feedback.
As one part of the horseshoe distribution, the objects at the openings of the horseshoe tracks should be rare clearly showing the two separated populations.
Second, Pop.2s follow much stronger correlations in the $\Vshift-\pVe$ plane compared with Pop.1s (but still show significant correlations). 
If the scatters of Pop.1s in the $\Vshift-\pVe$ plane are caused by diversities of the parameters of collapsing clouds, we should explore differences in other aspects.
Applications of the present model to individual LRDs for fitting UV continuum and Balmer profiles should be done in future.

The $10^4-10^5\,$K plasma associated with the isothermal shocks as a key structural ingredient in the IOIS framework urgently demands observational tests.
Observational features of such a plasma can be predicted by CLOUDY, appearing narrow emission lines, such as C\,{\sc iii}]1907,1909, C\,{\sc iv}, N\,{\sc iv}], UV-Fe\,{\sc ii} lines etc.
These lines are known to commonly appear in LRDs \citep{Ando2026}, in which strong lines are C\,{\sc iii}]1907,1909, C\,{\sc iv} with equivalent widths of $21.4\pm 1.9\,$\AA\, and $8.1\pm 2.3\,$\AA, respectively.
Moreover, the “case B” cascade fed by collisional excitation from the ground
state of hydrogen in the slim-shell has the approximate form \citep{Raga2015} ${\rm H\alpha/H\beta}=3.4e^{\left(0.77/T_4\right)}+0.98/(1+5/T_4)^4$, showing a range of 7.3 to 3.9 for $T_{\rm es}=10^4-10^5\,$K, respectively. 
The high Balmer decrement ($3-5$) of narrow lines observed in LRDs \citep{Kiyota2026} supports the existence of the warm plasma \citep[but also see][]{Nikopoulos2026}.
Offset shifts of these narrow lines are then expected to be detected if the IOIS has a spherical symmetry as suggested for systems hosted by low-spin halos \citep{Pacucci2025}.
Moreover, there is growing evidence for the weak radio emissions from local analogs of LRDs \citep{Rodriguez2026,Mazzolari2026,Wang2026radioLRD}, which could originate from free-free emissions \citep{Tanaka2026freefree}.
Simple estimations show that the radio emissions are in agreement with the slim-shell.
Coupling with radiative transfer for emission lines in the IOIS model will provide more constraints on the model parameters.

Subsequent evolution after Pop.2 phases can in principle be predicted but with some uncertainties.
Feedback from the proto-bulge is fading so that it is weaker than that from growing central black holes (see \S\,\ref{sec:SEAMBH}).
Considering that the CDI collides with the AGN outflows, we would suggest that the LRDs evolve into Pop.1s but could be more compact.
UV continuum from the accreting black holes dominates over that from the warm electrons and the scattering effects become weak so that simple Gaussian profiles appear. 
In the meanwhile, the cold clumps formed inside the CDI become optically thin so that absorption features become weak or disappear.
Little blue dots could be the successors of the LRDs \citep[but see][]{merida2026littlereddotsevolve}, in which the fraction of objects with absorption features is quite small \citep{Scholtz2026}. 
Alternatively, the episodic accretion of cold flow onto the LRDs \citep{Dekel2025,Dekel2023} will drive repeated cycles of the LRD evolution but depending on the feedback from either the proto-bulges or AGNs.

\section{Summary}
We report newly identified spectral properties of the enigmatic LRDs with exponential H$\alpha$ profiles.
Our analysis demonstrates that these discrete spectral features exhibit mutually consistent physical behaviors.
Taken together, these signatures converge toward a natural framework of primordial cloud evolution.
The collapse-driven infall of the cloud outskirts is interacting with outflows driven by stellar feedback, generating two populations of LRDs.
As a result of colliding interaction, the produced warm electrons are radiating the observed UV continuum, giving rise to the strong correlation between the scattering velocities of broad Balmer line profiles and the UV continuum luminosities.
Comparing the models with observations in the three $\Vshift-\pVe$, $\Vshift-L_{2500}$ and $\pVe-L_{2500}$ planes, we find that the exp-LRDs have an initial mass of primordial clouds ($\sim 10^{10}\,\sunm$) and radii of $\sim 1\,$kpc for the current sample.
The current results show that regions of UV continuum and warm electron scattering are co-spatial at scales of $\sim 100\,$pc.
The Gauss-LRDs, which sparingly show absorption features and lack warm electrons, differ markedly from the exp-LRDs and could be the descendants of Pop.\,2s after the stellar feedback becomes sufficiently weak (but significant accretion onto the central black holes within a few tens of Myr likely contributes to the UV continuum). 
This will be explored separately.
We also remark that an inevitable outcome of our LRD model is the presence of stellar-mass black holes in nuclear star clusters \citep{Miralda-Escude2000,DiCarlo2019,Mapelli2022,Pacucci2026b}, which sink into galactic center and radiate energy as the source of optical continuum \citep{Wang2025b,ChenYX2026,ZhangCX2025}.
The growing evidence from the spectral properties of the present sample sheds light on the formation and nature of LRDs governed by evolution of collapsing primordial clouds.

\vglue0.3cm
This research is supported by grants NSFC-12641301, -12333003, -12521005, -12573016, -12575048, -12403021, -92476203, the National Key R\&D Program of China (2023YFA1607903, and 2023YFA1607904), the National Science and Technology Major Project (2024ZD0300303), the China Manned Space Project (CMS-CSST-2025-A07), and the Strategic Priority Research Program of the Chinese Academy of Sciences (XDB1160202). M.G. also acknowledges support from the BNU Tang Scholar Program.

\bibliographystyle{aasjournal}
\bibliography{reference}

\appendix

\section{The LRD sample and spectral analysis}\label{sec:sample}

\subsection{The sample}
We collect all publicly available NIRSpec MSA spectra of LRDs from version 4.5
of the DAWN JWST Archive (DJA\footnote{\url{https://dawn-cph.github.io/dja/index.html}}) and from the published literature so far.
We select sources with V-shaped continua using the  popular criteria based on the slopes of optical and UV continua:
(i)  $\beta_{\rm opt} > 0.0$;
(ii)  $\beta_{\rm UV} < -0.2$;
(iii)  $\beta_{\rm UV}-\beta_{\rm opt} > 0.5$;
(iv) criteria (ii) and (iii) must be simultaneously satisfied for $\beta_{\rm UV}$ and $\beta_{\rm opt}$ measured from either photometry or spectroscopy.
There are 169 LRDs with high-quality NIRSpec spectra and DESI spectra etc. (for local analogs), 91 of which exhibit exponential profiles of the H$\alpha$ line (hereafter dubbed exp-LRDs; see also the main text for the selection of exp-LRDs). The sample is listed in Table\,\ref{tab:exp-LRDs}, together with the corresponding references.
Although it is heterogeneous, the present sample of exp-LRDs is the largest to date.
Limited by the NIRSpec wavelength coverage, LRDs with redshifts $z\gtrsim 7$ only show H$\beta$ and lack coverage of the H$\alpha$ line.
The present sample only focuses on LRDs with H$\alpha$ line. 
Generally, H$\beta$ absorption features follow those of H$\alpha$, which will be explored in the future.

Recently, studies have begun to investigate the incidence and physical properties of Balmer absorption features, and their connections to Balmer-break strength and continuum colors. Several intermediate correlations are observed for LRDs \citep{Matthee2026,Davis2026,ChenCH2026,Juodzbalis2026,Yanagiesawa2026}, such as the Balmer decrement with $L_{5100}$, yet no correlation is found with the UV continuum \citep{deGraaff2025a}.
However, the key to understanding the nature of LRDs remains elusive.
That said, one promising way is to explore the physical relation among the absorption features, the exponential profiles and the UV continuum.

\subsection{Fitting}
We begin by determining the systemic redshift of each source. Whenever available, we preferentially use the [O\,{\sc iii}] $\lambda\lambda4960,5008$ doublet, which is sufficiently strong in most sources to reliably measure the redshifts from the high-resolution grating spectra. 
When [O\,{\sc iii}] is unavailable, the other metal lines in LRD spectra are also weak,  making it difficult to determine the systemic redshifts. 
In this case, we instead use the narrow component of H$\alpha$ line, obtained from the spectral decomposition described below. 
This procedure assumes that the narrow H$\alpha$ has a negligible velocity offset relative to [O\,{\sc iii}]. 
We verify this assumption for sources in which both lines are measurable: the mean velocity offset is $\lesssim30$ km s$^{-1}$, and approximately 80\% of the sources have offsets smaller than 50 km s$^{-1}$.

After determining the systemic redshift, we shift each spectrum to the rest frame and normalize it by its maximum flux of the H$\alpha$ line. We model the total spectrum as
\begin{equation}
F_{\mathrm{total}}(\lambda)=F_{\mathrm{narrow}}(\lambda)+\left[F_{\mathrm{cont}}(\lambda)+F_{\mathrm{broad}}(\lambda)\right]\times {\mathscr{A}}(\lambda).
\end{equation}
The individual components are defined as follows: (1) The continuum, $F_{\mathrm{cont}}(\lambda)$, is modeled by a linear polynomial. 
(2) The narrow-line emission, $F_{\mathrm{narrow}}(\lambda)$, comprises the narrow H$\alpha$ and the [N\,{\sc ii}] $\lambda\lambda6549,6585$ doublet, each modeled by a Gaussian profile, with the velocity widths and velocity shifts of the three components tied together. 
The [N\,{\sc ii}] $\lambda6585/\lambda6549$ flux ratio is fixed at 3.05. 
(3) The broad H$\alpha$ profile is modeled as
$F_{\mathrm{broad}}(\lambda) = F_{\mathrm{core}}(\lambda) \otimes E(\lambda-\lambda_{\mathrm{c}}),$ following the general formalism of \cite{Rusakov2026}, in which an intrinsic Gaussian core, $F_{\mathrm{core}}(\lambda)$, is convolved with a double-sided exponential function, $E(\lambda-\lambda_{\mathrm{c}})$, where $\lambda_{\mathrm{c}}=6564.61$\AA\ denotes the centroid wavelength of the Gaussian core. 
Whereas \cite{Rusakov2026} adopted a symmetric exponential profile, we allow the two wings to have different characteristic scales, following \cite{Sneppen2026}. 
Specifically, the exponential term is proportional to $\exp\left(-|\lambda-\lambda_{\mathrm{c}}|/W_{\lambda}\right)$, $W_{\lambda}=W_{\rm blue}$ for $\lambda<\lambda_{\mathrm{c}}$ and $W_{\lambda}=W_{\rm red}$ for $\lambda\geq\lambda_{\mathrm{c}}$, corresponding to velocities of $V_{\rm blue} = cW_{\rm blue}/\lambda_c$ and $V_{\rm red} = cW_{\rm red}/\lambda_c$, where $c$ is the speed of light.
(4) If necessary, we include an absorption component through a multiplicative transmission function, $\mathscr{A}(\lambda) = \exp[-\tau(\lambda)],$ where the optical depth $\tau(\lambda)=\tau_{\mathrm{a}}\exp\left[-(\lambda-\lambda_{\mathrm{a}})^2/2\sigma_{\mathrm{a}}^2\right]$ is modeled as a Gaussian. 
The velocity shift of the absorption trough is defined as $V_{\rm shift}=c \times (\lambda_{\rm c}-\lambda_{\mathrm{a}})/\lambda_{\rm c}$.
The absorption is applied to both the continuum and the broad H$\alpha$ emission because, in several sources, the absorption trough extends substantially below the local continuum level. 
The narrow-line emission is treated as lying outside, or being largely unaffected by, the absorbing material along the line of sight.

\begin{figure*}[t]
    \centering

    \includegraphics[clip,width=0.85\textwidth]
    {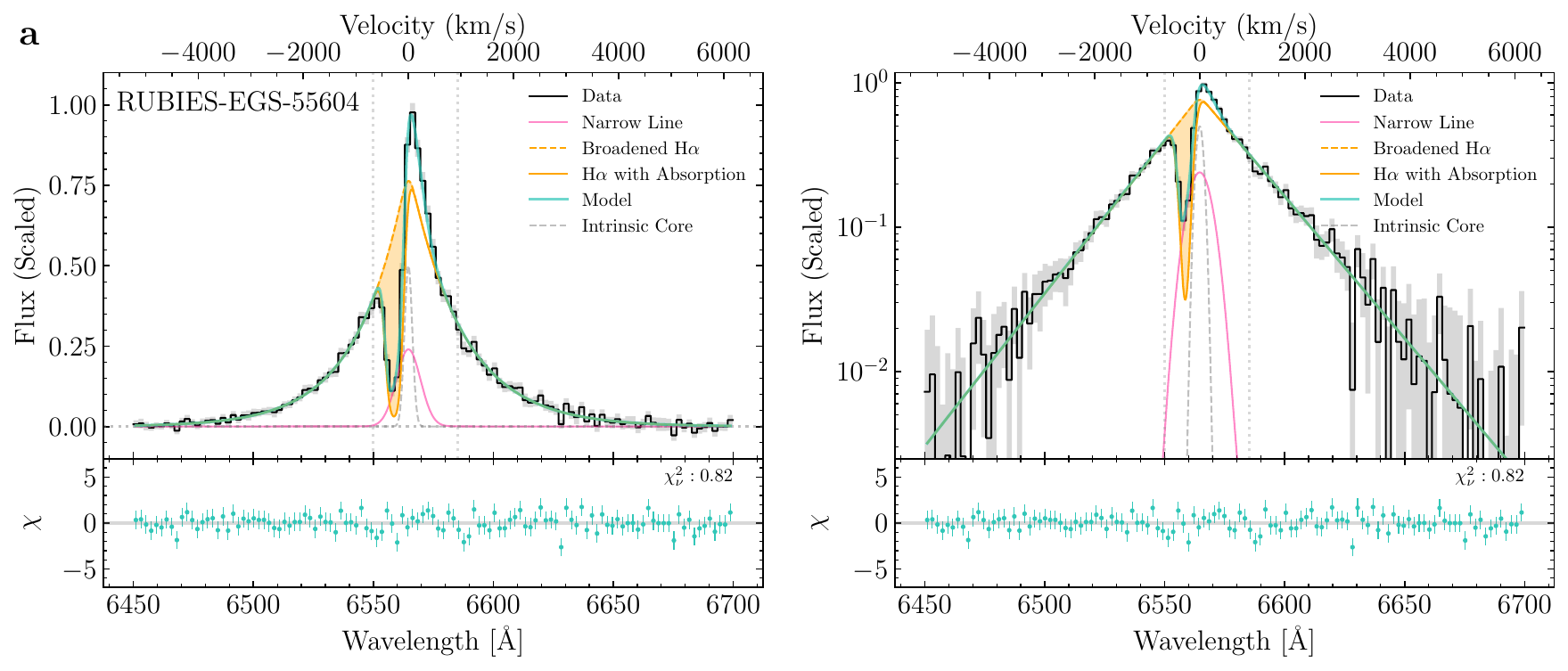}

    \vspace{0.4cm}

    \includegraphics[clip,width=0.85\textwidth]
    {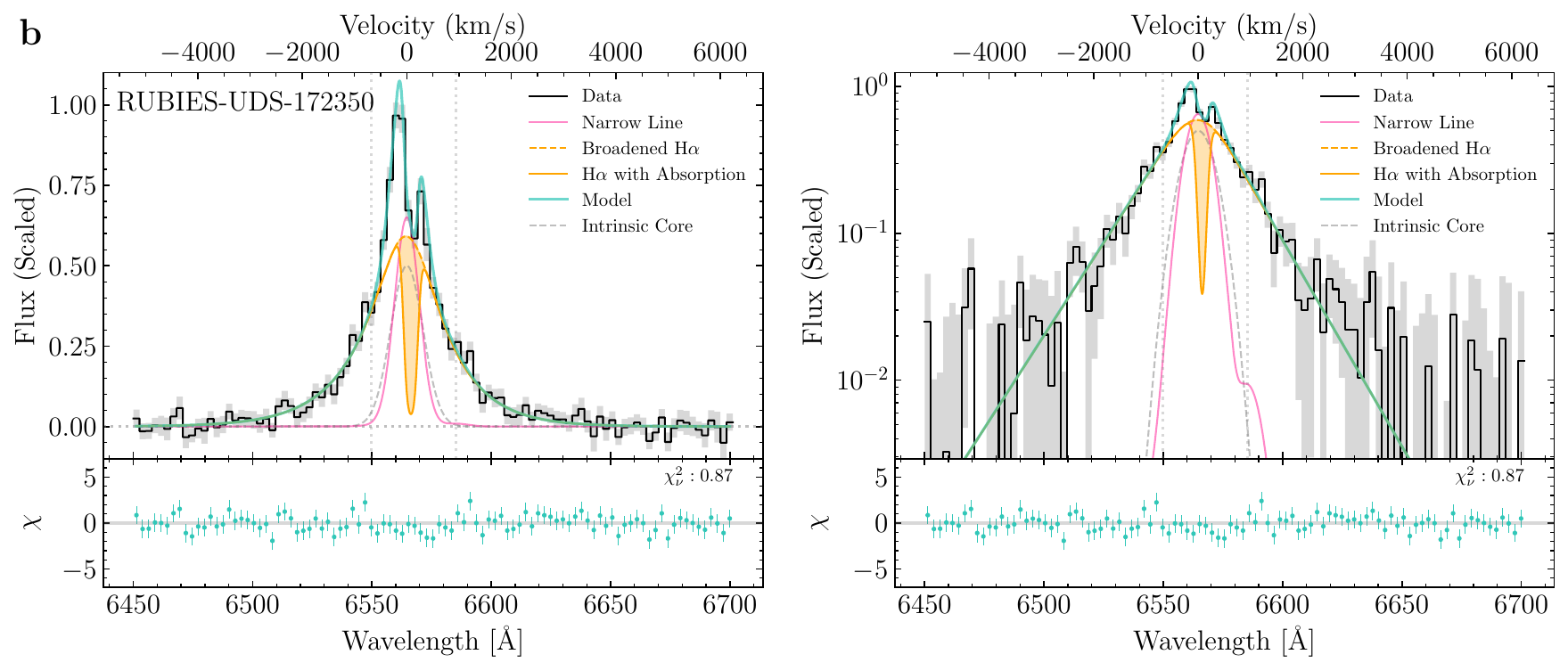}
    \caption{\footnotesize Two LRD examples of exponential broad H$\alpha$ profiles with blueshifted and redshifted absorption features.
    Panel {\textbf{a}}: the absorption trough is on the blue side of H$\alpha$ line (outflows) whereas the trough is on the red side (infall) in panel {\textbf{b}}.
    The absorption features are so prevalent that we have to address the corresponding dynamics of infall and outflows.
    The left and right panels show the same spectra on linear and logarithmic flux scales, respectively.}
    \label{fig:Fitting-examples}
\end{figure*}

By default, the centroids of the narrow emission lines are fixed at their vacuum rest wavelengths in the systemic frame. 
For sources with an independent systemic-redshift measurement from [O\,{\sc iii}], however, we allow the narrow H$\alpha$ component, together with the tied [N\,{\sc ii}] lines, to have a small velocity offset when significant residuals around the narrow-line centroids are present. 
This accounts for possible intrinsic offsets of the narrow H$\alpha$-emitting gas relative to the systemic velocity without compromising the redshift determination. 
For sources whose systemic redshift is instead determined from the narrow H$\alpha$, its centroid remains fixed by construction. 
We similarly fix the centroid of the broad H$\alpha$ Gaussian core at the systemic velocity to reduce degeneracy in the determination of the line centre. 
This choice is motivated by the absence of substantial systematic velocity offsets between the broad and narrow H$\alpha$ components in LRDs \citep{Matthee2024}. 
We further verify that free variation of the broad‑component centroid has a negligible effect on other inferred parameters.

We first perform an initial fit to the full sample of 169 sources using the \texttt{SciPy} Python package. This stage is used primarily for model selection. 
For each source, we use the Bayesian information criterion (BIC) to determine whether the broad H$\alpha$ profile is better described by an exponential-wing model or by a Gaussian profile, and whether an absorption component is required. 
The Gaussian and absorption-free cases correspond to $F_{\mathrm{broad}}=F_{\mathrm{core}}$ and ${\mathscr{A}}=1$, respectively.
We assess the robustness of these classifications through a series of sensitivity tests, including fits in which the centroids of the narrow and broad components are allowed to vary. 
We then examine whether the corresponding $\Delta{\rm BIC}$ values and preferred model classifications remain stable under these alternative assumptions. 
In nearly all cases, the preferred model remains unchanged, indicating that the model selection is not driven by a particular choice of fitting constraints. 
We therefore adopt, for each source, the statistically preferred model as the final and most robust description of the spectrum. 
On this basis, we identify 91 sources for which the exponential-wing model is preferred, 53 of which additionally require a significant absorption component.

After selecting the preferred model for each source, we perform the final parameter inference using the \texttt{emcee} Python package for Markov Chain Monte Carlo (MCMC) sampling.
The prior ranges of the model parameters are chosen by expanding around the maximum-likelihood solutions obtained from the initial fits, such that the posterior distributions are sufficiently sampled while clearly unphysical regions of parameter space are excluded. 
The ranges shown in the corner plots correspond to the adopted prior ranges for the respective parameters.
Table\,\ref{tab:exp-LRDs} summarizes the inferred parameters, quoted as the posterior medians with uncertainties given by the 16th and 84th percentiles.
For approximately 60\% of the sources, the width of the Gaussian core is poorly constrained, with the posterior accumulating near the lower boundary of the allowed range. 
This behaviour indicates that only a very narrow core is required by the fit, while the overall broad-line profile is governed primarily by the exponential wings.
Similar results were reported in \cite{Rusakov2026}.

Finally, we note that several LRDs exhibit Na\,{\sc i}\,D and Ca\,{\sc ii} absorption features, including JADES-GN-28074, JADES-GN-68797, and RUBIES-EGS-49140.
The presence of these features provides additional evidence for substantial gas motions, potentially associated with outflows or inflows.
However, the current quality of the NIRSpec spectra is insufficient to robustly assess whether the strengths or incidence of the Na\,{\sc i}\,D and Ca\,{\sc ii} lines differ between the two populations.

\subsection{Individual LRDs}
After applying the above standardized spectral-fitting procedure to the full sample, we find that a subset of sources exhibits significant residual structures or relatively large reduced chi-square values. 
In this section, we discuss these sources individually.

\begin{itemize}
\item 
In our sample, three sources, JADES-GN-28074, GLIMPSE-17775, and SDSS\_J1025+1402, have exceptionally high signal-to-noise ratios, with median values of 688, 728, and 1638 within the H$\alpha$ fitting window, respectively.
These values are substantially higher than the sample average of $\sim80$. 
An excessively high signal-to-noise ratio can lead to an inflated reduced chi-square. This could also alternatively signal that the present fitting model is oversimplified. 
\item There are several sources exhibiting clear residual structures around the line center, such as  \seqsplit{JADES-GN-73488}, \seqsplit{DESI\_J0129+0628}, \seqsplit{J0944-0249}, \seqsplit{J1042+3721}, \seqsplit{J1502+0250}, \seqsplit{J1646+1426}, and \seqsplit{J1717+3807}. 
For these sources, we obtain improved fits by allowing the centroid of the core component to vary. 
This suggests that, in these cases, the broad-line component may exhibit an overall velocity shift relative to the systemic redshifts.
\item In addition, several sources still exhibit imperfect fits around the line center, primarily near the absorption trough, such as DESI\_J1646+1426 and SDSS\_J1022+0841. 
We suggest that, for these sources, a simple Gaussian absorption component may not provide an adequate description of the absorption feature. 
We therefore tested more complex absorption models, including a Voigt profile or a P Cygni profile, and found that they can yield a noticeably improved goodness of fit. 
In such a case, the complicated profiles cover more physics, which should be explored separately.
However, to maintain a uniform modeling framework across the sample, we do not adopt the results from these more complex models and therefore do not discuss them further here.

\item MoM-BH$^*$-1 as a very famous LRD \citep{Naidu2025} is not listed in the present sample. Its redshift is $z_{\rm spec}=7.8$ so that the H$\alpha$ line already moves out of the NIRSpec ranges.
It shows strong and complicated H$\beta$ absorption features \citep{Naidu2025}.
We concentrate on objects with H$\alpha$ line in the present sample.
\end{itemize}

\section{Robustness of the two populations}
\label{sec:robustness}
Figure\,\ref{fig:Ve-Vshift} shows that the LRDs separate into two populations in the $\Vshift-\pVe$ plane. In this section, we first demonstrate that the two populations do not arise from our spectral decomposition, and we then test the robustness of this population separation. 

Given the distribution of LRD data points in the $\Vshift-\pVe$ plane, we carry out point‑clustering analysis using the Python package \texttt{k-spaces}\footnote{\url{https://github.com/pachterlab/k-spaces}}.
This package models the data as a mixture of Gaussian distributions in the subspaces and iteratively optimizes the subspace parameters and the cluster assignments by maximizing the likelihood of the observed data.
For our LRD data, we set $K=2$, corresponding to two distinct clusters, with each cluster represented by a one-dimensional subspace. 
The package therefore identifies two linear structures in the $\Vshift-\pVe$ plane and assigns each source to the population with the highest likelihood. 
The clustering result is shown in Figure\,\ref{fig:Ve-Vshift}, recovering two populations that match two distinct sequences evident from visual inspection.

\begin{figure*} 
\centering
{\includegraphics[clip,width=0.9\textwidth]{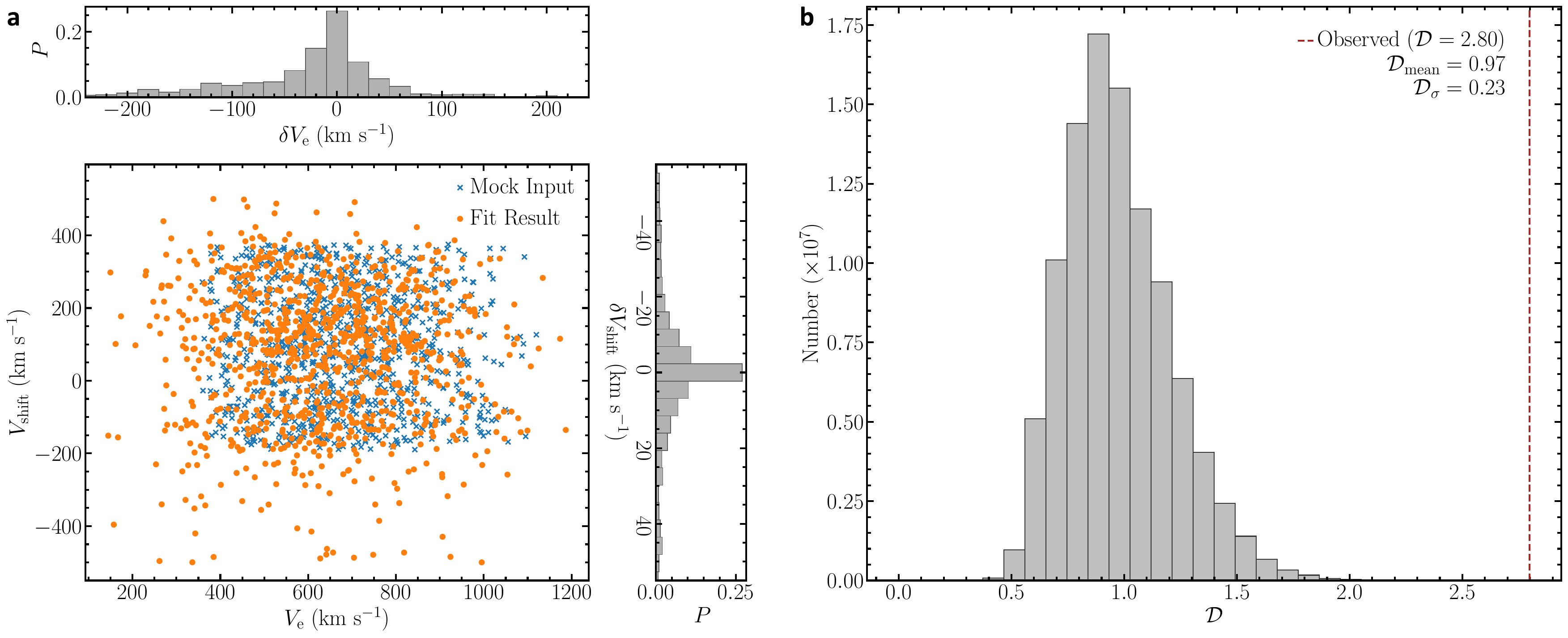}}
\caption{\footnotesize 
Panel {\textbf{a:}} tests of the spectral decomposition procedure using mock data with a uniform distribution in $\Vshift-\pVe$ plane. No separation into two populations for the recovered points indicates that the two observed LRD populations do not arise from the spectral decomposition procedure.
Panel {\textbf{b:}} distribution of the test statistic $\mathcal{D}$ from $10^8$ permutation trials. The observed statistic $\mathcal{D}=2.80$, marked by the red dashed line, lies far away from the distribution of the test statistic, indicating a $p$-value $\lesssim10^{-8}$ (corresponding to a significance of $\gtrsim 5\,\sigma$).
}
\label{fig:Vshift-Ve-Mock}
\end{figure*}

We further test whether the population separation exhibited in the observed sample could be an artifact of the spectral decomposition procedure. 
For this purpose, we construct 1000 mock spectra for the H$\alpha$ region by randomly sampling spectral model parameters within the ranges spanned by the observed LRDs with absorption. 
This ensures a uniform distribution of the mock data in the $\Vshift-\pVe$ plane as shown in Figure\,\ref{fig:Vshift-Ve-Mock}\textbf{a}.
The wavelength sampling and flux uncertainty levels of the mock spectra are randomly drawn from the observed spectra. Corresponding noise is added to the final mock spectra to mimic real observational conditions. 
We subsequently fit these mock spectra using exactly the same spectral decomposition procedure as for the observed data. Figure\,\ref{fig:Vshift-Ve-Mock}\textbf{a} compares the input and output $\Vshift$ and $\pVe$. 
Although the outputs are more scattered than the inputs owing to the uncertainties, no separation into two distinct populations can be found in the $\Vshift-\pVe$ plane. 
This result indicates that the observed two population separation is unlikely to arise from the fitting procedure, but instead reflects an intrinsic difference among the LRD sources.

To assess the statistical significance of the separation between the two populations, we employ the multivariate two-sample Kolmogorov-Smirnov test \citep{Peacock1983, Fasano1987}, as implemented in the Python package \texttt{fasano-franceschini-test}\footnote{\url{https://github.com/wmpg/fasano-franceschini-test}} \citep{Chow2025}.
For this test, the null hypothesis is that the two populations originate from the same underlying distribution. 
The test statistic $\mathcal{D}$ is defined as the maximum difference between the fractions of the two samples contained in the two-dimensional orthants constructed around each data point. 
This quantity can be interpreted as a measure of the separation between the two populations. 
The significance level of the test statistic for the observed data is then evaluated using a permutation test \citep{Puritz2021}, namely, in which data points are randomly permuted between the two populations.
We obtain a test statistic of $\mathcal{D}=2.80$ for the LRD data shown in Figure\,\ref{fig:Vshift-Ve-Mock}\textbf{b}. 
Among $10^8$ permutation trials (there are a total of $\sim10^{11}$ independent permutations), none yields a test statistic as extreme as observed, indicating a $p$-value below the numerical resolution of the permutation test.
We therefore report an upper limit of $p \lesssim 10^{-8}$ and reject the null hypothesis that the two populations originate from the same underlying distribution.

\section{IOIS equations for LRDs}\label{sec:toymodel}
\begin{figure}
\centering
{{\includegraphics[width=1.0\textwidth,trim=0.8cm 6.1cm -4.0cm 4.cm, clip]{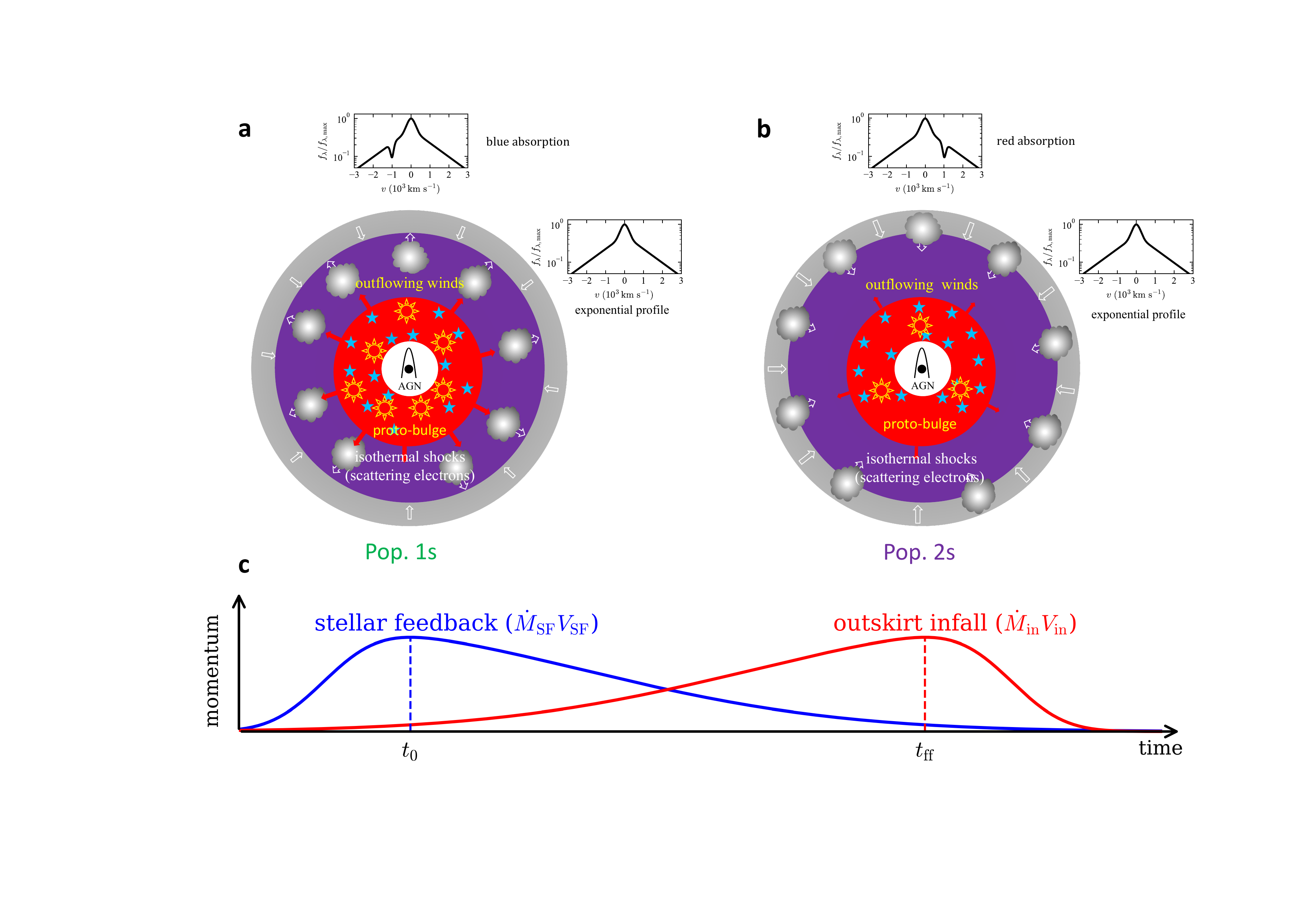}}}
\caption{\footnotesize A schematic illustrating the formation of LRDs and the origin of their spectral features.
Panel {\textbf{a}} for Pop.\,1s: the proto-bulge enters the phase of stellar feedback to the collapsing outskirts of the primordial clouds, in which the stellar winds and CCSN explosions collide with the CDI. 
The momentum of the CDI is lower than that of the feedback, giving rise to outflowing clumps that produce blueshifted absorption features.
Panel {\textbf{b}} for Pop.\,2s: after the stellar feedback peak, the momentum of the CDI dominates over that of the proto-bulges causing the outskirts to collapse and producing redshifted absorption features.
The evolutionary sequence of ${\textbf{a}}\rightarrow{\textbf{b}}$ observationally corresponds to Pop.\,1s and 2s, respectively.
The symbol ${\color{blue}{\bigstar}}$ represents massive stars, \supernova{} supernovae, and grey clouds the clumps formed from self-gravity instability of the primordial cloud.
The purple areas represent the isothermal shocks formed by collisions between the CDI and outflows, which generate warm electrons.
When the clumps are located on the line of sight, blueshifted or redshifted absorption features are observed. 
A central AGN hosting a relatively low-mass black hole is formed through direct collapse of the primordial clouds \citep{Cenci2025,Pacucci2026b,Dekel2025} and produces the intrinsically narrow Balmer lines.
\label{fig:cartoon}}
\end{figure}

Recent studies \citep{Cenci2025, Cenci2026,Kritos2026, Liempi2026, Chisholm2026, Chon2026, Dekel2025, Pacucci2026b} have associated LRDs with direct-collapse black holes, compact starbursts, and forming globular or nuclear star clusters, and in some cases, with subsequent black-hole growth.
These models mainly address the compact central source rather than the absorption-line kinematics studied here. 
We consider whether the two $\Vshift$–$V_{\rm e}$ populations arise during the collapse of a centrally concentrated protogalactic gas cloud. 
Because $t_{\rm ff}\propto\rho^{-1/2}$, its dense core can form a compact nuclear star cluster while the lower-density envelope is still infalling. 
Simulations of high-redshift proto-galaxies show that massive bound clusters form preferentially in gas-rich, high-pressure starbursts and mergers \citep{Li2017, Li2018, Kim2018, Ma2020, Li2022}, while their survival after gas removal depends on the competition between self-gravity and stellar feedback \citep{Li2019}. 
Feedback can also make nuclear star formation and black-hole feeding strongly time-dependent \citep{Angles2017, Torrey2017}. 
Motivated by these results, we consider the competition between stellar outflows from a compact proto-bulge and CDI from the surrounding primordial cloud, and address whether this interaction can account for the two LRD populations identified above. 
As the theoretical part of the present paper, we aim to quantitatively explain the two populations, advancing our understanding of the nature of LRDs.
Figure\,\ref{fig:cartoon} shows the scenario of the theoretical model.

\subsection{Inhomogeneous primordial clouds}
\begin{figure} 
\centering
{\includegraphics[clip,width=0.95\textwidth]{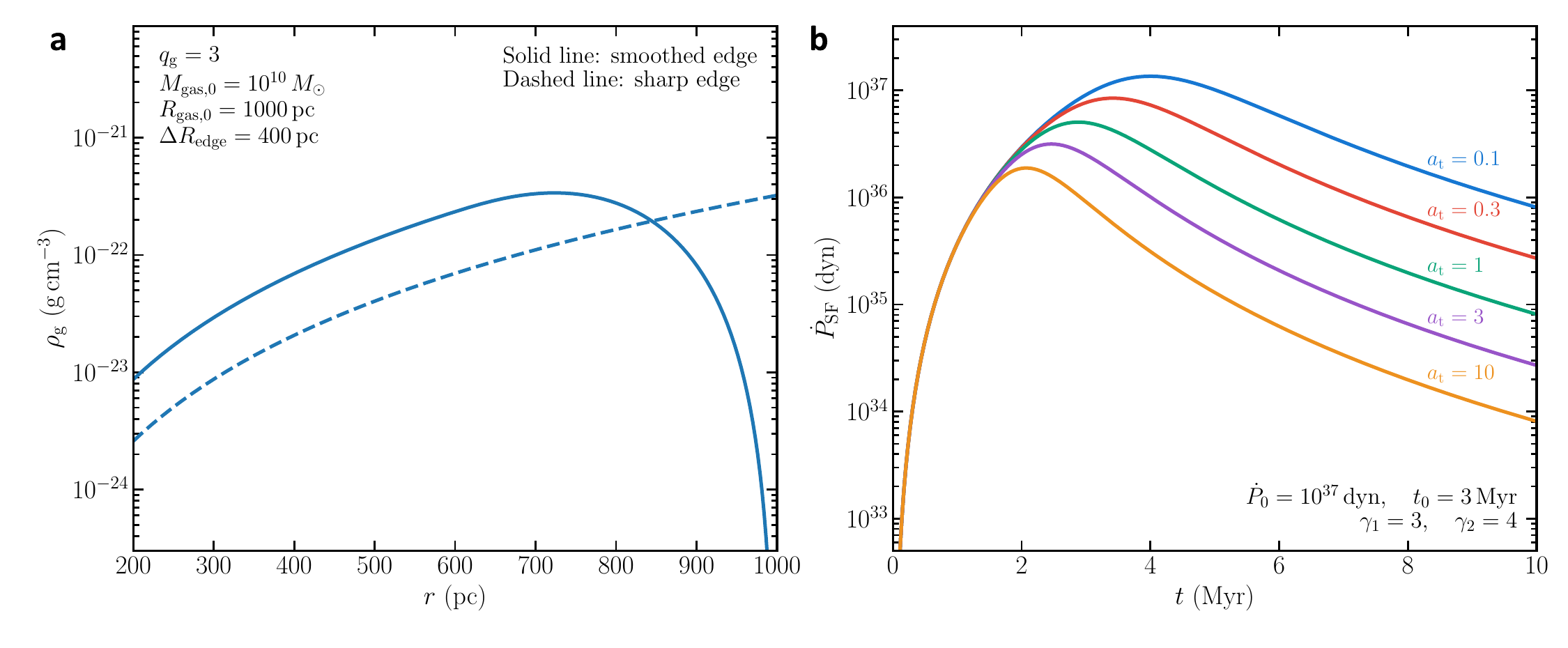}}
\caption{\footnotesize 
Panel {\textbf{a:}} Initial density profiles of primordial clouds for different $q_{\rm g}=3$. Solid and dashed curves show profiles with and without outer-edge smoothing, respectively. The profiles are normalized to the same total mass, $M_{\rm gas,0}=10^{10}\,M_\odot$, with $R_{\rm gas,0}=1000$ pc. The smoothed profiles have a transition width of $\Delta R_{\rm edge}=400$ pc.
Panel {\textbf{b:}} Form of the stellar-feedback momentum injection rate for different values of $a_{\rm t}$, with $\dotP=10^{37}\,\mathrm{dyn}$, $t_0=3\,\mathrm{Myr}$, $\gamma_1=3$, and $\gamma_2=4$.
}
\label{fig:density}
\end{figure}

We assume that the proto-bulge is formed in the center of an inhomogeneous spherical primordial cloud and its initial density profile is described by 
\begin{equation}
\rho_{\rm g}(0,R)=\rho_0 x^{\qg}W(x), 
\end{equation}
where $\qg$ denotes the power-law index, $x\equiv R/R_{\rm gas,0}$, with $R_{\rm gas,0}$ denoting the initial outer radius of the cloud, and $\rho_0$ is a normalization density chosen to preserve the specified total cloud mass ($M_{\rm gas,0}$). 
To avoid an abrupt density truncation at the outer boundary, we introduce a smooth tapering function $W(x)$, which is for a smooth density transition layer of width $\Delta R_{\rm edge}$ at the boundary \citep{Bieri2016}.
Defining $x_t=1-\Delta R_{\rm edge}/R_{\rm gas,0}$, we adopt $W(x)=1$ for $x\leq x_t$, $W(x)=1-10y^3+15y^4-6y^5$ for $x_t<x<1$, and $W(x)=0$ for $x\geq1$, where $y=(x-x_t)/(1-x_t)$.
This polynomial function provides a gradual transition from the power-law density profile to the surrounding vacuum while ensuring continuity of the function and its first and second derivatives across both ends of the transition region. The impact of boundary smoothing on the density profile is shown in Figure\,\ref{fig:density}\textbf{a}.

\subsection{Collapse-driven Infalling of Outskirt}
Collapse of homogeneous clouds had been extensively studied \citep{Hunter1962,Penston1969,Larson1969}.
We develop a canonical yet physically motivated model of LRDs to show their natures in the framework of inhomogeneous collapse of primordial clouds.
The dense core is undergoing feedback-free starbursts forming the proto-bulges with a very high star formation efficiency \citep{Dekel2025} (see recent evidence of dust emissions for it \citep{Catone2026}).
The efficiency $(\eta_{\rm SF})$ in the outskirts is much lower than that in the core.
We use $(\rho_{\rm g},V_{\rm g},M_{\rm g})$ to denote density, and radial velocity and gas masses of outskirt part, and $(\rho_{\star, {\rm g}},V_{\star, {\rm g}},M_{\star, {\rm g}})$ to denote density, velocity and stellar masses of stars formed in the outskirts during the collapse.
All these parameters are functions of $(t,R)$, but we omit them in all equations for brevity.
The continuity equation of the outskirt gas reads
\begin{equation}\label{eq:rhog}
\frac{\pp \rho _{\rm g}}{\pp t}+\frac{1}{R^{2}}\frac{\pp \left(R^{2}\rho _{\rm g}V_{\rm g}\right)}{\pp R}
=-\dot {\rho }_{\star, {\rm g}}
\end{equation}
where $\dot {\rho }_{\star, {\rm g}}$ is the star formation rate density consuming the gas in the outskirts and $V_{\rm g}$ is the collapsing velocity.
To illustrate the role of star formation, we take the simplest version of star formation law as $\dot{\rho}_{\star, {\rm g}}=K_{\star, {\rm g}}\rho_{\rm g}$ in the outskirts, where $K_{\star, {\rm g}}\approx \eta_{\rm SF}/t_{\rm ff}$ is a constant.
During the collapse, we take the polytropic relation $p_{\rm g}=K_{\rm g}\rho_{\rm g}^{\gamma}$ for the outskirt gas, where $K_{\rm g}$ and $\gamma$ are constants.
The momentum equation of the gas reads
\begin{equation}\label{eq:Vg}
\frac{\pp V_{\rm g}}{\pp t}+V_{\rm g} \frac{\pp V_{\rm g}}{\pp R}=-\frac{1}{\rho_{\rm g}} \frac{\pp p_{\rm g}}{\pp R}-\frac{G M_{\rm en}(t,R)}{R^{2}},
\end{equation}
where 
\begin{equation}
   M_{\rm en}(t,R)
= M_{\rm PB}
+ M_{\star}(t,<R)
+ M_{\rm g}(t,<R)
+ M_{\rm sh}(t)\Theta\left[R-R_{\rm sh}(t)\right]. 
\end{equation}
Here, $M_{\rm en}(t,R)$ denotes the total mass enclosed
within radius $R$, $M_{\star}(<R)$ and $M_{\rm g}(<R)$
represent the enclosed stellar and gas masses, respectively, $\Theta[]$ is the Heaviside step function, and $M_{\rm PB}$ is mass of the proto-bulge.
We have the mass and momentum rates of the CDI at any radius as
\begin{equation}\label{eq:dotMin}
    \dot{M}_{\rm g}(t,R)=4\pi R^2 \rho_{\rm g} V_{\rm g},\quad
     \dot{P}_{\rm g}(t,R)=4\pi R^2 \rho_{\rm g} V_{\rm g}^2.
\end{equation}

\subsection{Feedback from proto-bulges}
The outflows from the stellar winds and CCSNs are described by
\begin{equation}
    \rho_{\rm SF,0}=\frac{\dot{M}_{\rm SF}}{4\pi R^2V_{\rm SF,0}},
\end{equation}
where \(V_{\rm SF,0}\) is the velocity of the stellar wind, which is taken to be time-independent for simplicity. The density and velocity are given at the outer boundary radius ($R_{\rm PB}$) of the proto-bulges. 
We account for the deceleration of stellar outflows due to the gravitational pull of the enclosed mass, which gives
\begin{equation}
V_{\rm SF}(R)=\sqrt{V_{\rm SF,0}^2-2\Delta\Phi_{\rm SF}(R)},\quad
\rho_{\rm SF}(R)=\frac{\dot{M}_{\rm SF}}{4\pi R^2V_{\rm SF}(R)},
\end{equation}
where the gravitational potential difference \(\Delta\Phi_{\rm SF}(R)\) is given by
\begin{equation}
\Delta\Phi_{\rm SF}(R)
=
G(M_{\rm PB}+M_{\star,\rm PB})
\left(\frac{1}{R_{\rm PB}}-\frac{1}{R}\right)
+
4\pi G\int_{R_{\rm PB}}^{R}
\left(\frac{1}{s}-\frac{1}{R}\right)
s^2\rho_\star(s,t)\,\mathrm{d}s.
\end{equation}
Here, $M_{\star,\rm PB}$ denotes the cumulative mass of stars entering the regions of the proto-bulge.
Main sequence lifetimes of population III stars are given by \citep{Schaerer2002}
\begin{equation}
\log\left(\frac{\tau_{\mathrm{evo}}}{\mathrm{Gyr}}\right) = 1.01 - 4.43\xi + 2.09\xi^2 - 0.47\xi^3 + 0.04\xi^4,
\end{equation}
where $\xi=\log_{10}\left(m_*/\sunm\right)$, and $m_*$ is the mass of stars.
For $m_*\gtrsim 20\,\sunm$, we have $\tau_{\rm evo}\lesssim 7.3\,$Myr.
Therefore, we would consider the stars with $\gtrsim 20\,\sunm$ for stellar feedback from the proto-bulges.
Initial mass functions for massive stars are complicated \citep{Venditti2026}, but simulations of population III stars show a double power-law like form of initial mass functions for $10-10^3\,\sunm$ range \citep{Hirano2014,Hirano2015} (see also a summary \citep{Venditti2026} for population III star IMF in early Universe).
This corresponds to a double power-law of stellar feedback with time. For simplicity, we take $\dot{M}_{\rm SF}$ from the proto-bulges in a form of
\begin{equation}\label{eq:dotMSF}
    \dot{M}_{\rm SF}(t)
    = \frac{\dot{P}_{\rm SF}(t)}{V_{\rm SF,0}}
    = \frac{\dotP}{V_{\rm SF,0}}
    \left[
    \left(\frac{t}{t_0}\right)^{-\gamma_1}
    + a_t\left(\frac{t}{t_0}\right)^{\gamma_2}
    \right]^{-1}\approx 50\,\left(\frac{\dot{P}_{0,36}}{V_{\rm SF,3000}}\right)\left[
    \left(\frac{t}{t_0}\right)^{-\gamma_1}
    + a_t\left(\frac{t}{t_0}\right)^{\gamma_2}
    \right]^{-1}\,\sunm\,{\rm yr}^{-1},
\end{equation}
where $a_t$ is a parameter describing turning point of the outflows jointly with $t_0$ from rising to falling, $\gamma_1$ and $\gamma_2$ are indices of the outflow rates.
Here, $\dot{P}_{0,36}=\dot{P}_{0}/10^{36}\,{\rm dyn}$ and $V_{\rm SF,3000}=V_{\rm SF,0}/3000\,{\rm km\,s^{-1}}$.
This corresponds to a timescale of $t_{\rm SF}\sim M_{\rm PB}/\dot{M}_{\rm SF}(t)\approx 20\,M_{\rm PB,9}\dot{M}_{\rm SF,50}^{-1}$Myr, where $M_{\rm PB,9}=M_{\rm PB}/10^9\,\sunm$ and $\dot{M}_{\rm SF,50}=\dot{M}_{\rm SF}/50\,\sunm\,{\rm yr}^{-1}$.
Figure\,\ref{fig:density} shows the curves of stellar feedback momentum injection rates with time.
The values of $t_0\sim 3\,$Myr and $a_t\sim 0.3$ are justified by the evolution of population III stars.

\subsection{Stars formed inside the slim-shell and outskirts}
\label{sec:stellar_distribution}
We describe the stellar component using a radial
phase-space distribution function, $f_\star(t,R,\vstar)$,
where $R$ and $\vstar$ denote the radial position and
velocity, respectively. 
We distinguish
two stellar populations according to their formation
sites: stars formed from the CDI gas and those
formed within the shell. Their distribution functions
are denoted by $f_{\star,\rm g}$ and $f_{\star,\rm sh}$,
respectively, such that
\begin{equation}\label{eq:fstar_total}
f_\star(t,R,\vstar)
=f_{\star,\rm g}(t,R,\vstar)
+f_{\star,\rm sh}(t,R,\vstar).
\end{equation}
Once formed, stars are treated as collisionless
particles moving under the gravitational field of
the system. 
Dynamical evolution of each stellar population
is governed by the collisionless Boltzmann equation
with a source term accounting for newly formed stars,
\begin{equation}\label{eq:stellar_boltzmann}
\frac{\partial f_{\star,o}}{\partial t}
+\frac{1}{R^2}\frac{\partial}{\partial R}
\left(R^2 V_{\star} f_{\star,o}\right)
+\frac{\partial}{\partial V_{\star}}
\left(a_\star f_{\star,o}\right)
=\mathcal{S}_o,
\end{equation}
where the subscript $o\in\{\rm g,sh\}$ identifies the stellar
population, and
$a_\star(t,R)=-{GM_{\rm en}(t,R)}/{R^2}$
is the radial gravitational acceleration.

We assume that newly formed stars inherit the
radial velocity of their parent gas or shell,
without introducing an additional velocity
dispersion at birth. The corresponding source
terms are given by
\begin{equation}\label{eq:stellar_sources}
\mathcal{S}_{\rm g}
=\dot{\rho}_{\star,\rm g}\delta(V_{\star}-V_{\rm g})\Theta(R-R_{\rm sh}),
\qquad
\mathcal{S}_{\rm sh}
=\frac{\dot{M}_{\star,\rm sh}}{4\pi R_{\rm sh}^2}
\delta(R-R_{\rm sh})\delta(V_{\star}-V_{\rm sh}).
\end{equation}
Therefore, the stellar mass density can be obtained by integrating
the distribution function over radial velocity,
\begin{equation}\label{eq:stellar_density}
\rho_\star(t,R)=\int_{-\infty}^{+\infty}f_\star(t,R,\vstar)\,d\vstar.
\end{equation}
Consequently, the stellar mass enclosed within
radius $R$ is
\begin{equation}\label{eq:stellar_enclosed_mass}
M_\star(t,<R)
=M_{\star,\rm PB}(t)
+4\pi\int_{R_{\rm PB}}^R
\rho_\star(t,r)r^2\,dr.
\end{equation}

\subsection{The slim-shell of infall-outflow interactions}
We take the slim-shell approximation ($\Delta R_{\rm sh}\lesssim R_{\rm sh}$) to treat the IOIS, inside which the physics should be considered to explain the observed phenomenon.
Actually, self-gravity instability of the shell plays a key role in the geometry of the shell, which can be described by the Jeans length of $\lambda_{\rm J}=\sigma_{\rm cl}^2/G\Sigma_{\rm sh}$, where $\Sigma_{\rm sh}\approx M_{\rm sh}/4\pi R_{\rm sh}^2$ is the surface density of the shell.
The instability leads to velocity dispersions of clumps, and we assume that it follows
\begin{equation}
    \sigma_{\rm cl}=\alpha \sigma_0,
\end{equation}
where $\alpha$ is a parameter describing the fragmentation velocity of $\sigma_0\approx\sqrt{GM_{\rm sh}/R_{\rm sh}}$.
If $\alpha\ll 1$, the self-gravity instability is not developed (i.e., $\sigma_{\rm cl}\ll\sigma_0$); for $\alpha\gg 1$, the instability is so strong that the shell will collapse into a sphere ($\sigma_{\rm cl}\gg\sigma_0$).
We suggest $\alpha\sim 0.1-0.2$ justified by the FWHM of H$\alpha$ absorption features (FWHM\,$\sim 200\,\kms$).
In such a case, the shell thickness is given by 
$\Delta R_{\rm sh}=\beta \lambda_{\rm J}$, and we have
\begin{equation}\label{eq:DeltaR}
    \frac{\Delta R_{\rm sh}}{R_{\rm sh}}=4\pi \alpha^2\beta
    \approx 0.28\,\alpha_{0.15}^2\beta,
\end{equation}
where $\alpha_{0.15}=\alpha/0.15$, implying a slim-shell governed by the IOIS.
We take the slim-shell approximation, where the equations hold as in geometrically thin shell \citep{Chevalier1983}.
The most uncertainties of the thickness is due to $\beta$.
The shell density and scattering optical depth are
\begin{equation}\label{eq:nsh}
    n_{\rm es}=\frac{M_{\rm es}}{4\pi R_{\rm sh}^2\Delta R_{\rm sh}m_{\rm p}},\quad{\rm and}\quad
    \tau_{\rm es}=0.6\,M_{\rm es,9}R_{\rm sh,100}^{-2},
\end{equation}
where $M_{\rm es,9}=M_{\rm es}/10^9\sunm$. 

The mass and momentum conservation is still valid.
As we show subsequently, the shocks are actually isothermal for the typical values of present density, temperature and shock velocity.
The equations of mass and momentum conservation for the shell are
\begin{equation}\label{eq:Msh}
    \dfrac{dM_{\rm sh}}{dt}=4\pi R_{\rm sh}^2\left[\rho_{\rm g}\left(V_{\rm sh}+V_{\rm g}\right)+\rho_{\rm SF}\left(V_{\rm SF}-V_{\rm sh}\right)\right]-4\pi R_{\rm sh}^2\Delta R_{\rm sh}\dot{\rho}_{\star, \rm sh},
\end{equation}
and
\begin{equation}\label{eq:momentum}
M_{\rm sh}\left(\frac{dV_{\rm sh}}{dt}\right)
=4\pi R_{\rm sh}^2\left[
\rho_{\rm SF}(V_{\rm SF}-V_{\rm sh})^2
-\rho_{\rm g}(V_{\rm sh}+V_{\rm g})^2
\right]-\frac{GM_{\rm sh}}{R_{\rm sh}^2}
\left[M_{\rm PB}+M_\star(<R_{\rm sh})+\frac{M_{\rm sh}}{2}
\right],
\end{equation}
where $\dot{\rho}_{\star, \rm sh}$ is the star formation rate density in the shell, $M_{\rm sh}$ the shell mass with radius $R_{\rm sh}$, $V_{\rm sh}=dR_{\rm sh}/dt$ its velocity. 
We take the same form of star formation rates in the shell $\dot{\rho}_{\star, \rm sh}=K_{\star, \rm sh}\rho_{\rm cl}$ as the outskirt but with different efficiency in the shell, where $\rho_{\rm cl}=M_{\rm cl}/4\pi R_{\rm sh}^2\Delta R_{\rm sh}$ and $M_{\rm cl}$ is the total mass of the cold clumps producing the H$\alpha$ absorption features.
The shell is composed of two phase medium expressed as
\begin{equation}
  M_{\rm sh}=M_{\rm cl}+M_{\rm es}.  
\end{equation}
In order to calculate the $M_{\rm es}$, we have to introduce a physical connection between cold clumps and warm gas. 
For the simplest consideration, we assume a pressure-balance among the clumps and warm gas, i.e., $k_{\rm B}n_{\rm cl}T_{\rm cl}= k_{\rm B}n_{\rm es}T_{\rm es}$, where $k_{\rm B}$ is the Boltzmann constant, $n_{\rm cl}$ and $T_{\rm cl}$ are the density and temperature of the clumps, respectively.
The clumps determine the absorption properties of clumps, therefore, can in principle be constrained by the H$\alpha$ absorption features.

The warm medium is maintained by the compression of the slim-shell driven by the ram-pressure of the CDI and outflows.
The compression work of the ram pressure is $\delta W=p_{\rm SF}\delta \mathV_1+p_{\rm in}\delta \mathV_2\approx (p_{\rm SF}+p_{\rm in})\delta \overline{\mathV}$,  where 
$p_{\rm SF}=\rho_{\rm SF}(V_{\rm SF}-V_{\rm sh})^2$ and
$p_{\rm in}=\rho_{\rm g}(V_{\rm sh}+V_{\rm g})^2$ are the ram pressures of the stellar feedback and infall, $\delta \mathV_1$ and $\delta \mathV_2$ are compressed volumes corresponding to the pressures, and $\delta \overline{\mathV}$ is the mean value of the compressed volumes of $\delta \mathV_1$ and $\delta \mathV_2$.
The increases of the thermal energies over the entire shell are $\delta U=\Delta \mathV_{\rm sh}\delta \left(k_{\rm B}n_{\rm es}T_{\rm es}\right)\approx \Delta \mathV_{\rm sh}\left(k_{\rm B}n_{\rm es}T_{\rm es}\right)$, where $\Delta \mathV_{\rm sh}$ is the volume of the slim-shell.
We therefore have the heating equation of the warm electrons given by $\delta W=\delta U$ in the form of
\begin{equation}\label{eq:heating}
  k_{\rm B}n_{\rm es}T_{\rm es}=c_0\left(p_{\rm SF}+p_{\rm in}\right),
\end{equation}
where $c_0=\delta \overline{\mathV}/\Delta \mathV_{\rm sh}$ is a factor describing the compression due to ram pressures.
The factor $c_0$ is very hard to self-consistently determine. 
However, we can simply estimate it from $c_0\approx \delta R_{\rm sh}/\Delta R_{\rm sh}$, where $\delta R_{\rm sh}\approx \Delta t_{\rm ff}V_{\rm ram}$ is the compressed radius within $\Delta t_{\rm ff}$, $V_{\rm ram}$ is the compression velocity and $\Delta t_{\rm ff}\approx 10^9\,n_{4}^{-1}T_4^{1/2}\,$s is the free-free cooling timescale.
We have $c_0\approx 2\times 10^{-3}\,V_{1000}n_4^{-1}T_5^{1/2}\Delta R_{\rm 50pc}^{-1}$, 
where $\Delta R_{\rm 50pc}=\Delta R_{\rm sh}/50\,$pc and $V_{1000}=V_{\rm ram}/10^3\,\kms$.
The condition of $c_0\ll 1$ guarantees the validity of the isothermal approximation of the slim-shell during the collisions between the CDI and stellar-feedback outflows.  
Considering uncertainties of above approximations, we take $c_0$ ($\sim 10^{-3}$) as a free adjustable parameter in our calculations.
The dissipation rates of the kinetic energies are given by
\begin{equation}
    \dot{E}_{\rm dis}(t)=\frac{1}{2}\left(\frac{\dot{M}_{\rm SF}}{V_{\rm SF}}\right)\left(V_{\rm SF}-V_{\rm sh}\right)^3+\frac{1}{2}\left(\frac{\dot{M}_{\rm g}}{V_{\rm g}}\right)\left(V_{\rm g}+V_{\rm sh}\right)^3.
\end{equation}
The radiation equation of the scattering electrons inside the shell reads
\begin{equation}\label{eq:Lrad}
    \eta_{\rm e}\dot{E}_{\rm dis}(t)=L_{\rm rad}=4\pi R_{\rm sh}^2\Delta R_{\rm sh} \epsilon_{\rm ff},
\end{equation}
where $\eta_e$ is the efficiency with which dissipated kinetic energy is converted into radiation from warm electrons.
Eqs.(\ref{eq:heating}) and (\ref{eq:Lrad}) provide total masses of the warm gas,
\begin{equation}
    M_{\rm es}=\left[\frac{4\pi k_{\rm B}R_{\rm sh}^2\Delta  R_{\rm sh}}{\epsilon_0^2c_0\left(p_{\rm SF}+p_{\rm in}\right)}\right]^{1/3}\left(\eta_{\rm e}\dot{E}_{\rm dis}\right)^{2/3}m_p\approx 1.0\times 10^9\,R_{\rm sh,100}^{2/3}\Delta R_{\rm sh,10}^{1/3}c_{-3}^{-1/3}p_{-10}^{-1/3}\eta_{0.1}^{2/3}\dot{E}_{\rm dis,44}^{2/3}\sunm,
\end{equation}
where $m_{\rm p}$ is the proton mass, $c_{-3}=c_0/10^{-3}$, $p_{-10}=\left(p_{\rm SF}+p_{\rm in}\right)/10^{-10}\,{\rm erg\,cm^{-3}}$, indicating that $M_{\rm es}$ is only a small fraction of the total shell.
It should also be noted that $M_{\rm es}$ only weakly depends on the presumed constant $c_0$.
The remaining power $(1-\eta_{\rm e})\dot{E}_{\rm dis}$ is converted into the turbulent energy of the clumps, free-bound emission and line cooling.
The temperature of the electrons is determined by the balance between shock heating and radiative cooling.
The shell surface density will drive formation of clumps following the dynamics of the shell.
It is then expected that the velocity of the shell should be equal to that inferred from the absorption features ($V_{\rm sh}=V_{\rm shift}$).
The model can produce the evolutionary tracks of $V_{\rm shift}-\pVe$, which can be easily compared with observations.

As a brief summary, we develop a self-consistent model of the IOIS in order to describe the dynamical evolution of the LRDs.
In this model, the observational properties of the LRDs are mainly derived by the interaction between the CDI and outflows as the stellar feedback from the proto-bulges. 
Given the initial parameters of a primordial cloud and the proto-bulge, the IOIS equations generate the evolutionary tracks in the $\Vshift-\pVe$ plane.
Comparing these tracks with observations, we can estimate fundamental parameters of the LRDs. 

\section{Evolutionary tracks of IOIS}
To investigate how the competition between stellar feedback and CDI shapes the evolutionary tracks of LRDs, we numerically solve the IOIS equations.
Since we focus on the IOIS dynamics, we fix some of the parameters in models, i.e., $K_{\star, \rm g}=2\times 10^{-4}\,{\rm Myr}^{-1}$, $K_{\star, \rm sh}=3\times 10^{-4}\,{\rm Myr}^{-1}$, $\alpha=0.18$, $\beta=1$, $V_{\rm SF,0}=4000\,\kms$ for all the calculations.
In this paper, we allow for star formation but keep a low efficiency ($\eta_{\rm SF}\sim 10^{-3}$) inside the slim-shell and the CDI.

\begin{figure*} 
\centering
{\includegraphics[clip,width=1\textwidth]{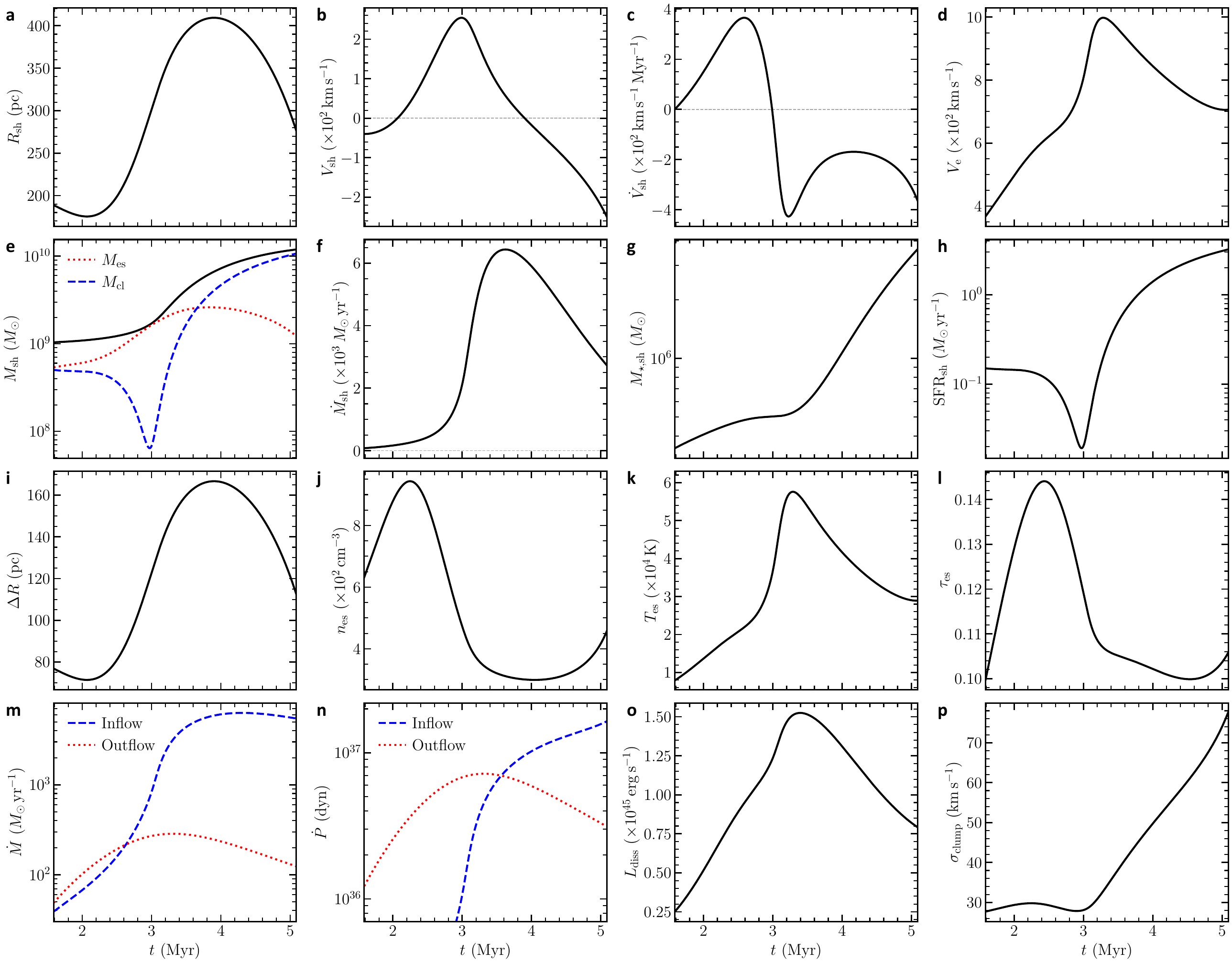}}
\hfill
\caption{\footnotesize The structures and evolution of the slim-shell for MR3.
}
\label{fig:phy_diag}
\end{figure*}

In order to conveniently explain the complicated properties of the IOIS, we take fundamental parameters of $(M_{\rm gas,0},R_{\rm gas,0})=(1.4\times10^{10}\,\sunm, 1.2\,{\rm kpc})$
as the fiducial model (hereafter MR3), and other parameters are listed in Table \ref{tab:combined-model-parameters}.
Solution of this model is shown in Figure\,\ref{fig:phy_diag}.
The shell initially contracts, subsequently expands as stellar feedback strengthens, and eventually collapses as the feedback weakens and the CDI becomes dominant (see Figure~\ref{fig:phy_diag}\textbf{a}).
Meanwhile, the shell continuously accumulates mass, with cold clumps dominating its mass budget at late times (Figure~\ref{fig:phy_diag}\textbf{e}), leading to an enhancement of star formation within the shell (Figure~\ref{fig:phy_diag}\textbf{h}).
The dissipation luminosity and electron temperature peak at $\sim 3.3\,{\rm Myr}$ and subsequently decline, while the electron-scattering optical depth remains $\tau_{\rm es}\sim 0.1$.

\begin{figure*}[!htbp]
\centering
\includegraphics[clip,width=\textwidth]{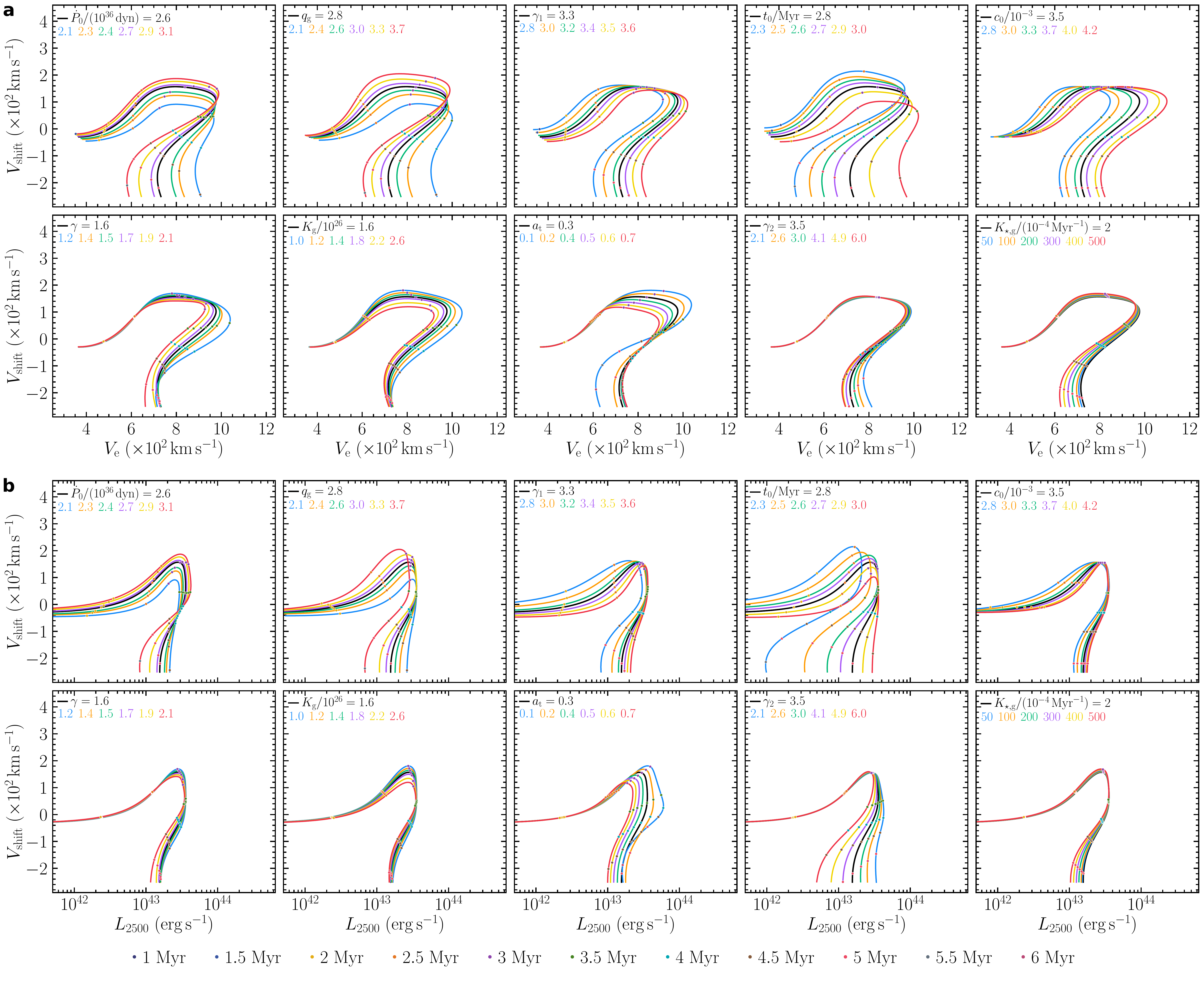}
\caption{\footnotesize The $\Vshift-\pVe$ and $\Vshift-L_{2500}$ planes.
This series of tracks is MR1 with $(M_{\rm gas,0},R_{\rm out,0})=(5.0\times10^{9}\sunm, 0.88\,$kpc) and other parameters listed in Table\,\ref{tab:combined-model-parameters}.
The legend numbers correspond to line colors.
All black curves are the model MR1.
Colored dots mark evolutionary times.}
    \label{fig:MR-I}
\end{figure*}

\begin{figure*}[!htbp]
\centering
\includegraphics[clip,width=\textwidth]{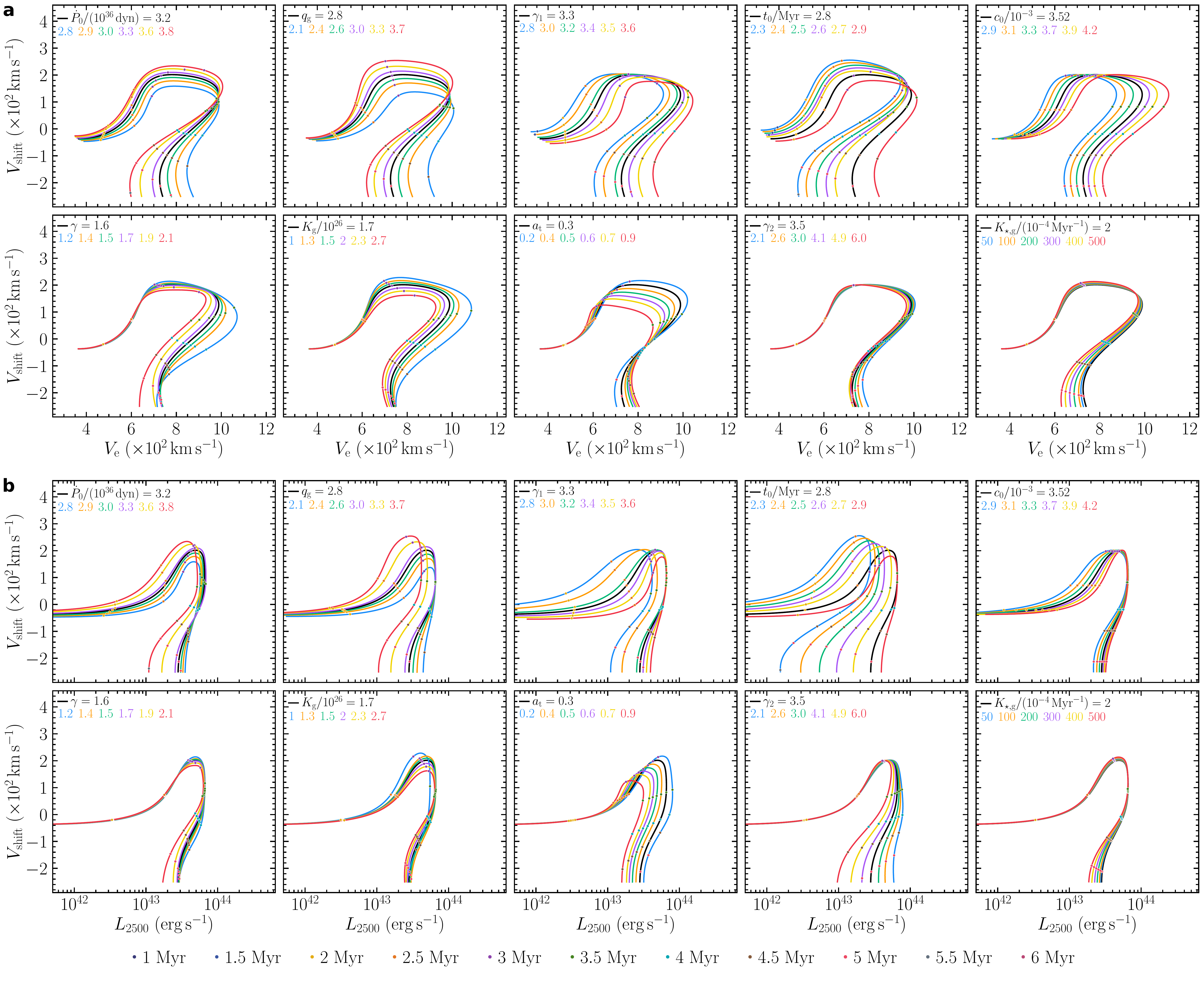}
\caption{\footnotesize The same as Figure\,\ref{fig:MR-I}, but for model MR2.}
\label{fig:MR-II}
\end{figure*}

\begin{figure*}[!htbp]
\centering
\includegraphics[clip,width=\textwidth]{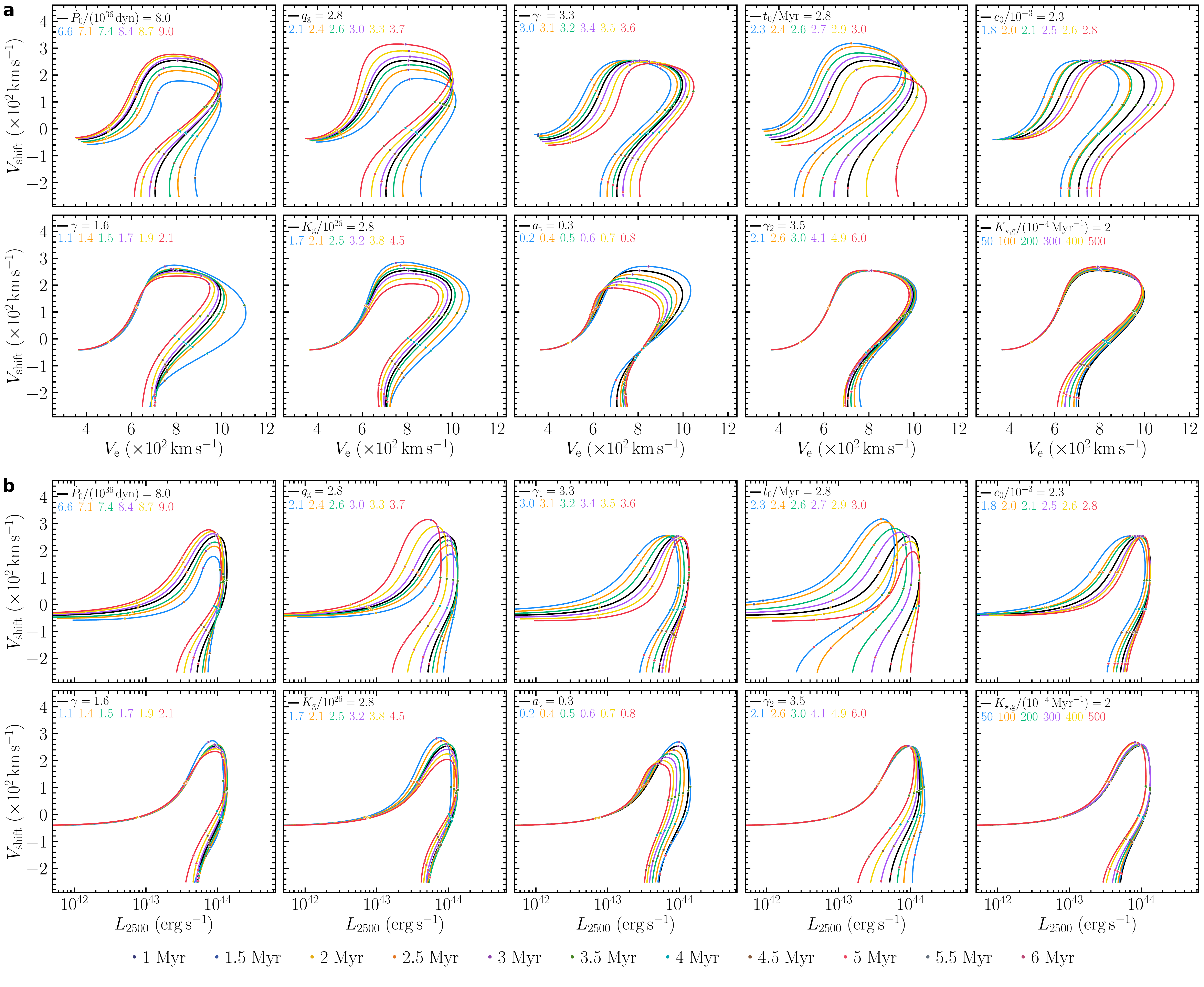}
\caption{\footnotesize The same as Figure\,\ref{fig:MR-I}, but for model MR3.}
\label{fig:MR-III}
\end{figure*}

\begin{figure*}[!htbp]
\centering
\includegraphics[clip,width=\textwidth]{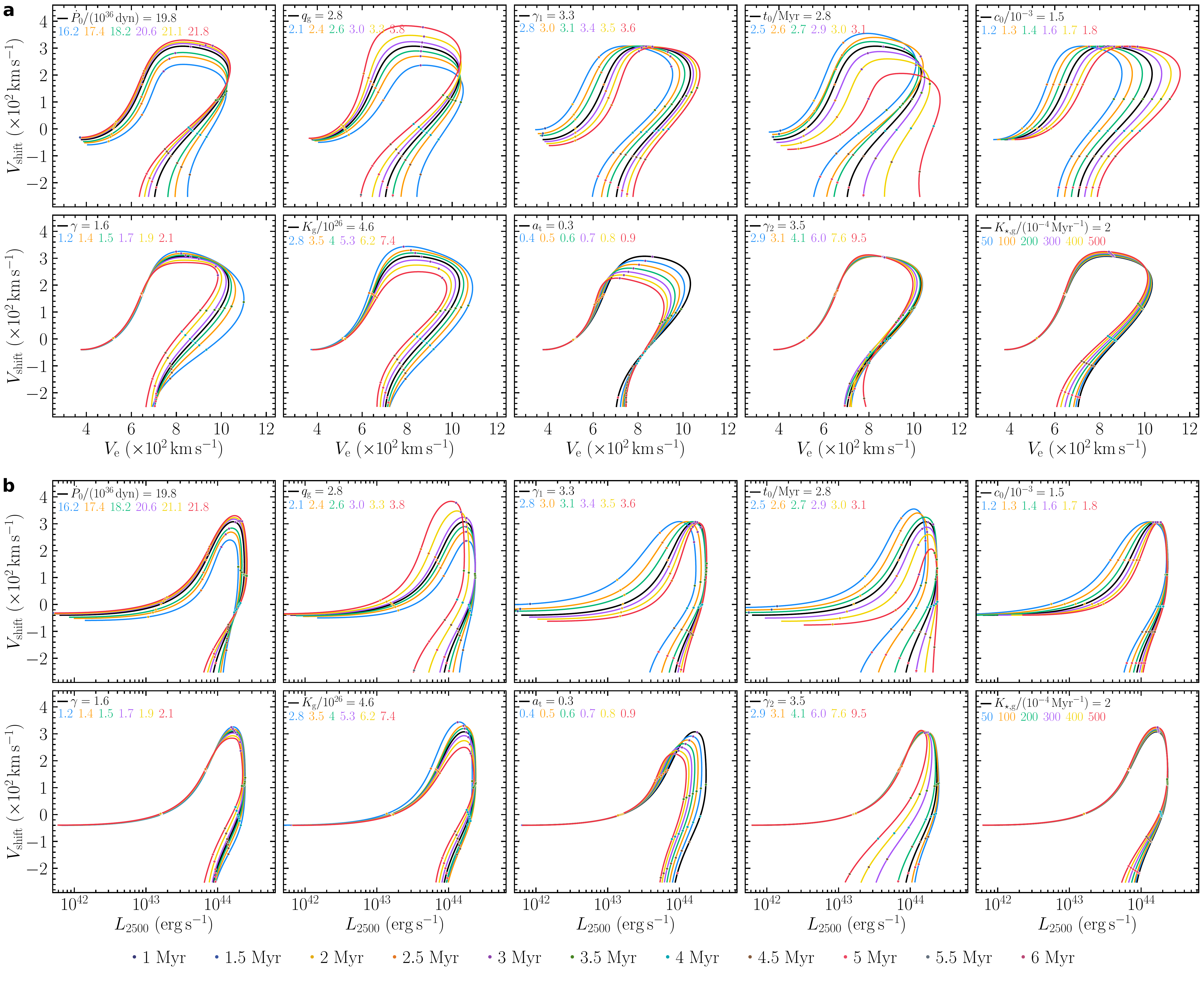}
\caption{\footnotesize The same as Figure\,\ref{fig:MR-I}, but MR4.}
\label{fig:MR-IV}
\end{figure*}

\begin{figure*}[!htbp]
\centering
\includegraphics[clip,width=\textwidth]{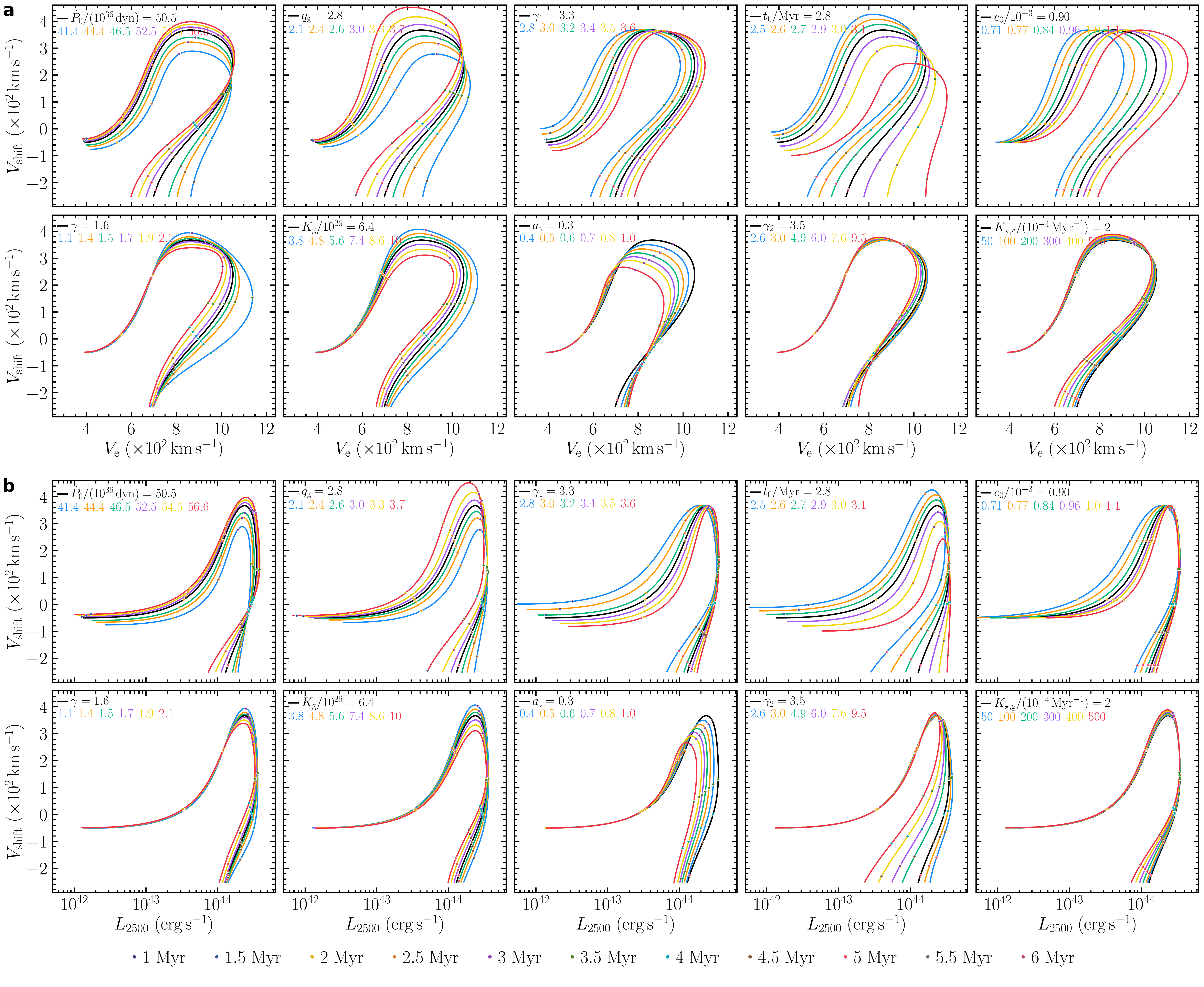}
\caption{\footnotesize The same as Figure\,\ref{fig:MR-I}, but for model MR5.}
 \label{fig:MR-V}
\end{figure*}

Figures \ref{fig:MR-I}$-$\ref{fig:MR-V} show detailed dependence on all the parameters for various cases in MR1-MR5.
For each model, we fix $(M_{\rm gas,0}, R_{\rm gas,0})$ and vary the rest parameters one at a time.
In the $\Vshift-\pVe$ plane, the horseshoe-shaped tracks exhibit the following characteristics.
First, the tracks are very sensitive to three parameters $(\dotP,\qg,t_0)$. In particular, $\Delta \log\dotP=0.17$ leads to $\Delta \Vshift\approx 150\,\kms$ and $\Delta \pVe\approx 400\,\kms$. 
Decreasing $\dotP$ results in steepening declining phase, and thus the track opens become wider.
We note that the track opens become narrower and narrower when $\dotP$ increases.
For the case of $\dotP$ higher than a critical value, the track opens will be close, namely, the outflows will break the primordial cloud, we omit these cases in the figure.
We find that flatter density distributions lead to wider tracks and lower values of $\Vshift$.
Similar roles of $t_0$ are found in the track horseshoes, the later $t_0$, the wider the opens and lower $\Vshift$.
Second, $\gamma_1$ and $c_0$ have similar effects on the tracks, which only drive horizontal shifts without significant changes of track opens.
Increases of $c_0$, which describes the work done by the ram pressures, move the tracks towards the right, namely, the medium becomes warmer. 
$\gamma_1$ determines the times of competition between the CDI and the outflows, and hence mainly drive the horizontal shifts of the tracks. 
Third, the roles of the polytropic relation ($K_{\rm g}, \gamma$) coupled with the collapse dynamics are weaker than those of $\dotP,\qg,\gamma_1,c_0,t_0$.
Decreasing $\gamma$ prolongs the turning phase, and less effects on $\Vshift$, but $K_{\rm g}$ intermediately affects horseshoe shapes.
Increasing $K_{\rm g}$ leads to a systematic contraction of the track horseshoes, with decreases of both $\Vshift$ and $\pVe$.
Fourth, $a_{\rm t}$ plays some roles in turning phase of the horseshoe shapes but $\gamma_2$ only does minor roles in the tracks.
Last, star formation ($K_{\star, \rm g}$) plays a minor role in the three planes, however, we note that it might be important for individual sources with high star formation efficiencies.

In contrast to the horseshoe-shaped tracks, the LRDs are evolving along the horn-shaped tracks in the $\Vshift-L_{2500}$ plane.
First of all, there is generally a very sharp phase after the peak $\Vshift$ for all the cases.
Actually, this corresponds to the turning phase since the dissipating powers reach a saturated state, which also exhibits in the $\pVe-L_{2500}$ plane (see Figure\,\ref{fig:Ve-LUV}). 
The saturated-$L_{2500}$ is intermediately sensitive to $\dotP$.
Second, the horn-shaped tracks are mostly sensitive to $\qg$, $\gamma_1$, $t_0$, and $a_{\rm t}$, but less to $\dotP$. 
Since $t_0$ determines the maximum interactions between the outflows and the given CDI, it leads to both $\Vshift$-shifts and $L_{2500}$-shifts.
Moreover, $t_0$ also sensitively determines declining part of the horns (see this $t_0$-panel).
$\qg$ plays a role in the tracks similar to $t_0$.
The rising phase of the tracks are sensitive to $\gamma_1$ and $c_0$.
Slow rising of the stellar feedback leads to flatter increase of $L_{2500}$.
Last, the declining part of the horns is sensitive to $\gamma_2$.

\section{UV continuum}
Young stars formed in the two regions might contribute to the observed UV continuum if their star formation rates are high enough, which are given by
$\dot{\cal{R}}_{\star}=\dot{\cal{R}}_{\star,\rm sh}+\dot{\cal{R}}_{\star,\rm outskirt}$,    
where $\dot{\cal{R}}_{\star,\rm sh}=4\pi R_{\rm sh}^2\Delta R_{\rm sh}\dot{\rho}_{\star,\rm sh}$,
$\dot{\cal{R}}_{\star,\rm outskirt}=4\pi\int_{R_{\rm sh}}^{R_0}
\dot{\rho}_{\star,\rm g}
R^2dR$, and the star formation rate density ($\dot{\rho}_{\star,\rm g}$) is given by Eq.\,(\ref{eq:rhog}), and $\dot{\rho}_{\star,\rm sh}$ by Eq.\,(\ref{eq:Msh}).
Accordingly, we have the observed UV continuum in NIRSpec as
\begin{equation}
    L_{\rm UV}^{\rm obs}=L_{\rm UV}({\textrm{compact}})+L_{\rm UV}({\textrm{BH~accretion}})+L_{\rm UV}({\textrm{extended}}),
\end{equation}
where $L_{\rm UV}({\textrm{compact}})$ is the dominant component produced by the warm electrons ($\lesssim100\,$pc, and the contribution from young stars within the shell is neglegible), $L_{\rm UV}({\textrm{BH~accretion}})$ is contributed by accretion onto the central black holes and spatially unresolved, and $L_{\rm UV}({\textrm{extended}})$ is contributed by young stars in the slim-shell and CDI from the extended regions ($\sim 100\,$pc).
$L_{\rm UV}({\textrm{extended}})$ could be wavelength-dependent and partially spatially resolved by JWST-IFU observations \citep{Ishikawa2026}.

If $L_{\rm UV}^{\rm obs}$ is dominated by $L_{\rm UV}({\textrm{BH~accretion}})$, the $\pVe-L_{\rm UV}$ correlation will be fully broken. 
This lends indirect support to the idea that the central black holes are not massive,  consistent with the mass estimates corrected for electron-scattering effects \citep{Rusakov2026}.
Moreover, $L_{\rm UV}({\textrm{compact}})$ cannot be contributed by the dense ionized cocoon, which is assumed to generate only the Balmer breaks because of its low temperature.
We note that there is growing evidence for weak extended UV continuum in some LRDs \citep{Rinaldi2025,Ishikawa2026,Ji2026,Cloonan2026} or weak companions \citep{Baggen2026,Pacucci-Urry2026}, plausibly contaminating the observed UV continuum emissions from the compact regions.
Considering that the observed UV continuum remains dominated by the compact regions from the IFU observations of a small sample \citep{Ishikawa2026}, we think that the $\pVe-L_{\rm UV}$ relation is still robust.

From Figure\,\ref{fig:Ve-LUV}\textbf{a}, several points are noteworthy. 
First, observations indicate that the UV emission region at shorter wavelength is more extended, and the optical image is more compact than that in the UV band.
There is an expanding phase as shown in Figure\,\ref{fig:phy_diag}, in which the temperatures become higher and warm electrons denser so that shorter wavelength emissions are more extended.
This $\lambda-$dependent extension can be naturally explained by the present model.
Second, the ionized cocoon model can be tested by the current results.
Therefore, the current relation disfavors the dense ionized cocoon model in light of the spectral properties of exp-LRDs.
Additionally, the optical continuum shapes have much greater diversity than those of the UV continuum as shown in Figure\,\ref{fig:Ve-LUV}\textbf{b}.
No dependence of SEDs on the two populations is found.
This is generally consistent with the non-correlation between the UV and optical slopes, confirming different origins of the optical and UV continua \citep{deGraaff2026}.
Third, in the popular dense ionized cocoon model ($\sim 40\,$AU in \cite{Naidu2025}), the scattering electrons are spatially separated from the UV continuum regions governed by star formation \citep[more than 80\%;][]{Baggen2024,Perez-Gonzalez2026,Sun2026,Cloonan2026} or AGN radiation \citep{Baggen2024,Madau2026}.
The present $\pVe-L_{\rm UV}$ correlation, which illustrates the relation between the warm electrons and UV continuum, disfavors the cocoon model for LRDs and provides strong constraints on the potential relation between dynamical dissipation of galactic flows and the formation of the exponential H$\alpha$ profiles.

\section{Growth of central black holes}\label{sec:SEAMBH}
Accreting black holes are growing from seeds as $\mbh(t)=M_0\exp\left[(1-\eta_{\rm a})\dot{m}t/t_{\rm E}\right]$, where $t_{\rm E}=0.45\,$Gyr is the Salpeter time, $\dot{m}=\dot{M}_{\bullet}c^2/L_{\rm E}$ is the dimensionless accretion rate, $L_{\rm E}$ is the Eddington luminosity,  and $\eta_{\rm a}$ is the radiation efficiency of the accretion.
According to the SEDs of slim accretion disks \citep{Wang1999a,Wang1999b,Mineshige2000, Wang2013}, the photoionizing luminosity of hydrogen atoms is given by $L_{\rm ion}\approx \kappa_{\rm ion}^{-1}\ell_0\left(1+a_{\rm E}\ln\dot{m}_2\right)L_{\rm E}$, where $\ell_0\approx 3.8$, $\kappa_{\rm ion}\approx 50$ is the bolometric correction factor via the ionizing power and $a_{\rm E}\approx 0.5$ in \cite{Wang2013}.
With the help of the BLR covering factor, we have H$\alpha$ luminosity of $L_{\rm H\alpha}\approx 10^{41}\,\ell_{\rm H\alpha}M_{5}\,\ergs$, where $\ell_{\rm H\alpha}={\mathscr{C}}_{0.1}\kappa_{50}^{-1}\left(1+a_{\rm E}\ln\dot{m}_2\right)$, $\mathscr{C}_{0.1}=\mathscr{C}/0.1$ is the covering factor of the BLR, $\kappa_{\rm 50}=\kappa_{\rm ion}/50$, and $M_5=\mbh/10^5\,\sunm$ is the mass of the central accreting black hole (the heavy seed through direct collapse of primordial clouds).
For $(1-\eta_{\rm a}) \dot{m}t/t_{\rm E}\sim 5$, we have $\mbh(t)\approx 10^7M_5\,\sunm$ at $t=t_{\bullet}\approx 5\,\dot{m}_{500}^{-1}\,$Myr, where $\dot{m}_{500}=\dot{m}/500$. AGNs with $\dot{m}\sim 500$ is not rare in local super-Eddington AGNs \citep{Du2014,Du2019}.
After evolutionary episodes from Pop.\,1s to 2s, the feedback from $10^{7}\,\sunm$ AGNs would be important for the spectral absorption features.
However, the triggering mechanism of super-Eddington accretion onto heavy seed black holes remains open on sub-parsec scales \citep{Cenci2025,Pacucci2025}.

\clearpage

\renewcommand{\baselinestretch}{1.6}

\clearpage

\clearpage

\clearpage

\clearpage

\clearpage

\clearpage

\clearpage

\clearpage

\clearpage

\clearpage

\clearpage
\begin{figure*} 
\centering
{\includegraphics[clip,width=0.5\textwidth]{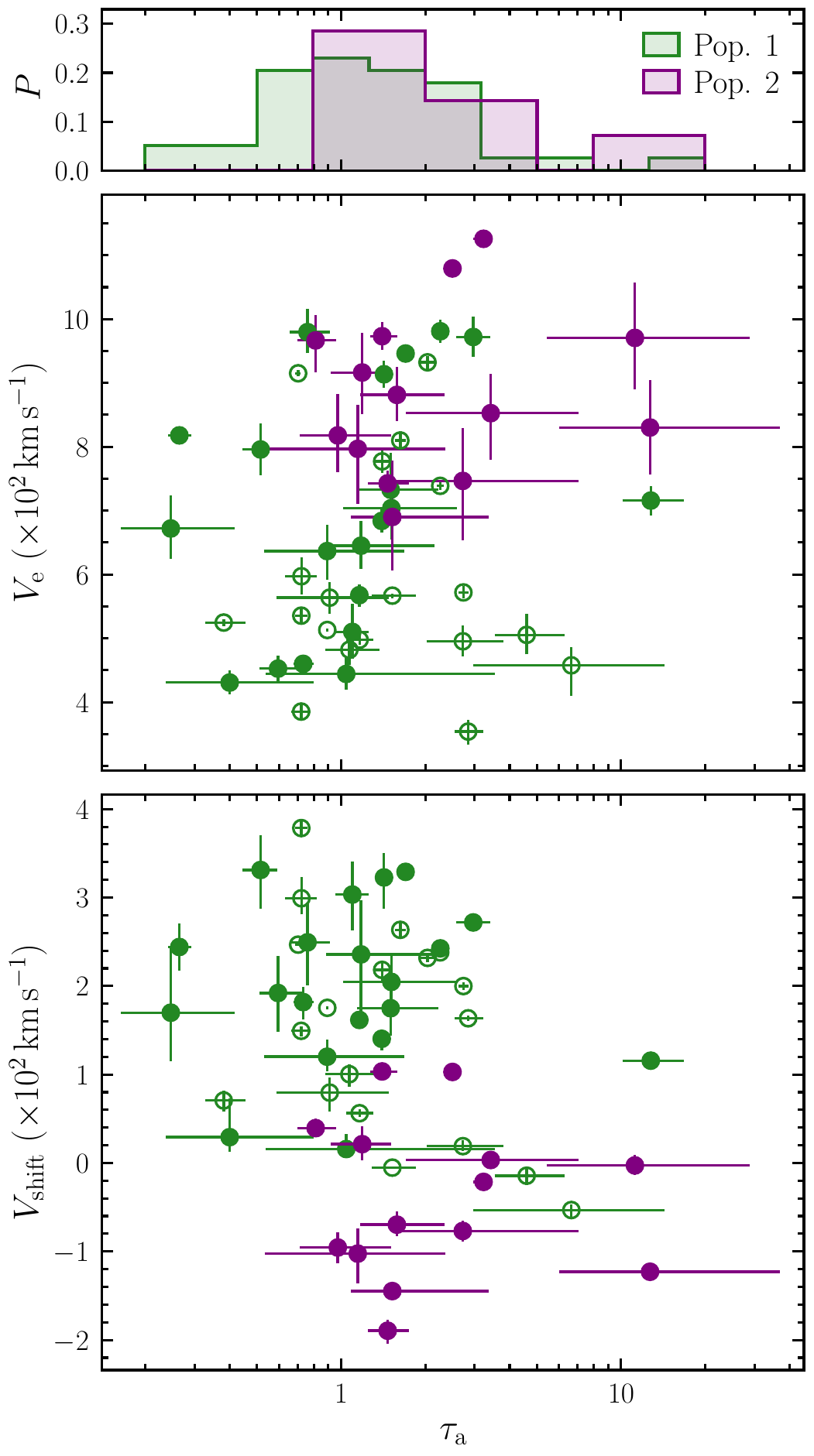}}
\caption{\footnotesize 
H$\alpha$ absorption depth distribution and non-correlations with absorption offset velocity and exponential profile velocity.
$P$ is the normalized fraction of $\tau_{\rm a}$-bins.
}
\label{fig:Ve-Balmer}
\end{figure*}

\clearpage

\newcolumntype{C}{c}
\newcommand{\asymerr}[1]{#1}

\begin{ThreePartTable}
\renewcommand{\arraystretch}{0.75}
\setlength{\LTleft}{\fill}
\setlength{\LTright}{\fill}
\setlength{\tabcolsep}{0.5pt}
\scriptsize
\begin{longtable}{l c c c C r@{\,}l r@{\,}l r@{\,}l r@{\,}l r@{\,}l r@{\,}l r@{\,}l C}
    \caption{\textbf{LRDs with Exponential Profile}}\label{tab:exp-LRDs} \\
    \toprule
    Source & {RA} & {Dec} & {\textit{z}} & Ref. &
    \multicolumn{2}{c}{FWHM$_n$} &
    \multicolumn{2}{c}{FWHM$_c$} &
    \multicolumn{2}{c}{$V_{\text{blue}}$} &
    \multicolumn{2}{c}{$V_{\text{red}}$} &
    \multicolumn{2}{c}{$V_{\text{shift}}$} &
    \multicolumn{2}{c}{FWHM$_a$} &
    \multicolumn{2}{c}{$\tau_a$} &
    {$\log L_{2500}$} \\
    & {(deg)} & {(deg)} & & &
    \multicolumn{2}{c}{(km\,s$^{-1}$)} &
    \multicolumn{2}{c}{(km\,s$^{-1}$)} &
    \multicolumn{2}{c}{(km\,s$^{-1}$)} &
    \multicolumn{2}{c}{(km\,s$^{-1}$)} &
    \multicolumn{2}{c}{(km\,s$^{-1}$)} &
    \multicolumn{2}{c}{(km\,s$^{-1}$)} &
    \multicolumn{2}{c}{} &
    {(erg\,s$^{-1}$)} \\
    \midrule
    \endfirsthead

    \caption[]{\textbf{LRDs with Exponential Profile (continued)}} \\
    \toprule
    Source & {RA} & {Dec} & {\textit{z}} & Ref. &
    \multicolumn{2}{c}{FWHM$_n$} &
    \multicolumn{2}{c}{FWHM$_c$} &
    \multicolumn{2}{c}{$V_{\text{blue}}$} &
    \multicolumn{2}{c}{$V_{\text{red}}$} &
    \multicolumn{2}{c}{$V_{\text{shift}}$} &
    \multicolumn{2}{c}{FWHM$_a$} &
    \multicolumn{2}{c}{$\tau_a$} &
    {$\log L_{2500}$} \\
    & {(deg)} & {(deg)} & & &
    \multicolumn{2}{c}{(km\,s$^{-1}$)} &
    \multicolumn{2}{c}{(km\,s$^{-1}$)} &
    \multicolumn{2}{c}{(km\,s$^{-1}$)} &
    \multicolumn{2}{c}{(km\,s$^{-1}$)} &
    \multicolumn{2}{c}{(km\,s$^{-1}$)} &
    \multicolumn{2}{c}{(km\,s$^{-1}$)} &
    \multicolumn{2}{c}{} &
    {(erg\,s$^{-1}$)} \\
    \midrule
    \endhead

    \midrule
    \endfoot

    \bottomrule
    \endlastfoot

    \multicolumn{20}{c}{\textbf{Population 1s (39 objects)}} \\
Abell2744-1130 & 3.6102 & -30.4210 & 4.0194 & (a) & $185$ & \asymerr{$_{-3}^{+3}$} & $<$ & $122$ & $462$ & \asymerr{$_{-11}^{+11}$} & $458$ & \asymerr{$_{-14}^{+14}$} & $182$ & \asymerr{$_{-20}^{+17}$} & $266$ & \asymerr{$_{-27}^{+28}$} & $0.73$ & \asymerr{$_{-0.05}^{+0.07}$} & $43.40 \pm 0.01$ \\
Abell2744-36000 & 3.5790 & -30.3626 & 6.2507 & (b) & $246$ & \asymerr{$_{-3}^{+3}$} & $264$ & \asymerr{$_{-110}^{+113}$} & $434$ & \asymerr{$_{-16}^{+17}$} & $471$ & \asymerr{$_{-25}^{+26}$} & $192$ & \asymerr{$_{-44}^{+42}$} & $431$ & \asymerr{$_{-67}^{+72}$} & $0.60$ & \asymerr{$_{-0.09}^{+0.15}$} & $43.71 \pm 0.03$ \\
Abell2744-QSO1 & 3.5835 & -30.3967 & 7.0363 & (c,d) & $79$ & \asymerr{$_{-17}^{+20}$} & $200$ & \asymerr{$_{-125}^{+81}$} & $441$ & \asymerr{$_{-19}^{+21}$} & $420$ & \asymerr{$_{-20}^{+22}$} & $29$ & \asymerr{$_{-17}^{+44}$} & $161$ & \asymerr{$_{-40}^{+34}$} & $0.40$ & \asymerr{$_{-0.16}^{+0.40}$} & $42.79 \pm 0.02$ \\
CEERS-EGS-1244 & 215.2407 & 53.0360 & 4.4772 & (e) & $189$ & \asymerr{$_{-9}^{+9}$} & $<$ & $437$ & $745$ & \asymerr{$_{-39}^{+40}$} & $845$ & \asymerr{$_{-49}^{+52}$} & $331$ & \asymerr{$_{-44}^{+39}$} & $499$ & \asymerr{$_{-105}^{+114}$} & $0.52$ & \asymerr{$_{-0.07}^{+0.08}$} & $43.63 \pm 0.03$ \\
DESI\_J0129+0628 & 22.3786 & 6.4787 & 0.2467 & (f) & $77$ & \asymerr{$_{-1}^{+1}$} & $49$ & \asymerr{$_{-25}^{+28}$} & $566$ & \asymerr{$_{-9}^{+9}$} & $484$ & \asymerr{$_{-6}^{+6}$} & $71$ & \asymerr{$_{-12}^{+12}$} & $108$ & \asymerr{$_{-13}^{+12}$} & $0.38$ & \asymerr{$_{-0.05}^{+0.07}$} & $42.50 \pm 0.18$ \\
DESI\_J0826-0100 & 126.5270 & -1.0004 & 0.6273 & (f) & $100$ & \asymerr{$_{-22}^{+21}$} & $<$ & $388$ & $341$ & \asymerr{$_{-22}^{+19}$} & $366$ & \asymerr{$_{-23}^{+22}$} & $164$ & \asymerr{$_{-3}^{+3}$} & $122$ & \asymerr{$_{-7}^{+8}$} & $2.84$ & \asymerr{$_{-0.30}^{+0.38}$} & $43.46 \pm 0.12$ \\
DESI\_J0944-0249 & 146.0470 & -2.8191 & 0.6622 & (f) & $267$ & \asymerr{$_{-10}^{+10}$} & $<$ & $41$ & $505$ & \asymerr{$_{-14}^{+14}$} & $565$ & \asymerr{$_{-18}^{+18}$} & $378$ & \asymerr{$_{-8}^{+9}$} & $360$ & \asymerr{$_{-24}^{+25}$} & $0.72$ & \asymerr{$_{-0.04}^{+0.04}$} & $43.74 \pm 0.08$ \\
DESI\_J1025+5028 & 156.4740 & 50.4787 & 0.8824 & (f) & $402$ & \asymerr{$_{-12}^{+11}$} & $<$ & $197$ & $943$ & \asymerr{$_{-11}^{+11}$} & $921$ & \asymerr{$_{-12}^{+12}$} & $232$ & \asymerr{$_{-5}^{+5}$} & $271$ & \asymerr{$_{-8}^{+9}$} & $2.04$ & \asymerr{$_{-0.11}^{+0.12}$} & $43.68 \pm 0.08$ \\
DESI\_J1119+0219 & 169.9300 & 2.3198 & 0.4682 & (f) & $104$ & \asymerr{$_{-1}^{+1}$} & $<$ & $177$ & $590$ & \asymerr{$_{-27}^{+28}$} & $604$ & \asymerr{$_{-36}^{+38}$} & $299$ & \asymerr{$_{-18}^{+24}$} & $233$ & \asymerr{$_{-38}^{+48}$} & $0.72$ & \asymerr{$_{-0.09}^{+0.10}$} & $43.36 \pm 0.12$ \\
DESI\_J1137+5520 & 174.3930 & 55.3412 & 0.4358 & (f) & $94$ & \asymerr{$_{-2}^{+2}$} & $<$ & $181$ & $537$ & \asymerr{$_{-24}^{+25}$} & $590$ & \asymerr{$_{-29}^{+31}$} & $80$ & \asymerr{$_{-21}^{+17}$} & $125$ & \asymerr{$_{-28}^{+27}$} & $0.91$ & \asymerr{$_{-0.32}^{+0.57}$} & $41.82 \pm 0.34$ \\
DESI\_J1321-0214 & 200.4040 & -2.2381 & 0.2244 & (f) & $95$ & \asymerr{$_{-1}^{+1}$} & $<$ & $100$ & $493$ & \asymerr{$_{-9}^{+9}$} & $502$ & \asymerr{$_{-10}^{+10}$} & $56$ & \asymerr{$_{-5}^{+4}$} & $97$ & \asymerr{$_{-6}^{+6}$} & $1.16$ & \asymerr{$_{-0.12}^{+0.14}$} & $42.31 \pm 0.26$ \\
DESI\_J1343+3934 & 205.8240 & 39.5717 & 0.2933 & (f) & $84$ & \asymerr{$_{-1}^{+1}$} & $<$ & $105$ & $379$ & \asymerr{$_{-11}^{+12}$} & $391$ & \asymerr{$_{-12}^{+11}$} & $149$ & \asymerr{$_{-6}^{+5}$} & $112$ & \asymerr{$_{-14}^{+16}$} & $0.72$ & \asymerr{$_{-0.06}^{+0.06}$} & $42.94 \pm 0.18$ \\
DESI\_J1423+5202 & 215.9070 & 52.0378 & 0.6236 & (f) & $147$ & \asymerr{$_{-13}^{+13}$} & $<$ & $295$ & $805$ & \asymerr{$_{-18}^{+19}$} & $749$ & \asymerr{$_{-23}^{+23}$} & $218$ & \asymerr{$_{-15}^{+10}$} & $273$ & \asymerr{$_{-18}^{+24}$} & $1.40$ & \asymerr{$_{-0.08}^{+0.09}$} & $42.53 \pm 0.23$ \\
DESI\_J1611+0917 & 242.7600 & 9.2913 & 0.6952 & (f) & $187$ & \asymerr{$_{-8}^{+9}$} & $<$ & $90$ & $550$ & \asymerr{$_{-9}^{+10}$} & $594$ & \asymerr{$_{-12}^{+12}$} & $200$ & \asymerr{$_{-4}^{+4}$} & $279$ & \asymerr{$_{-6}^{+6}$} & $2.73$ & \asymerr{$_{-0.10}^{+0.12}$} & $43.56 \pm 0.08$ \\
DESI\_J1641+0708 & 250.2610 & 7.1351 & 0.5350 & (f) & $144$ & \asymerr{$_{-20}^{+40}$} & $<$ & $211$ & $475$ & \asymerr{$_{-25}^{+25}$} & $489$ & \asymerr{$_{-26}^{+27}$} & $100$ & \asymerr{$_{-15}^{+11}$} & $155$ & \asymerr{$_{-27}^{+24}$} & $1.07$ & \asymerr{$_{-0.19}^{+0.30}$} & $42.89 \pm 0.21$ \\
DESI\_J1646+1426 & 251.6580 & 14.4468 & 0.7070 & (f) & $176$ & \asymerr{$_{-9}^{+9}$} & $<$ & $49$ & $892$ & \asymerr{$_{-21}^{+22}$} & $727$ & \asymerr{$_{-14}^{+14}$} & $263$ & \asymerr{$_{-10}^{+9}$} & $387$ & \asymerr{$_{-15}^{+15}$} & $1.63$ & \asymerr{$_{-0.07}^{+0.08}$} & $43.38 \pm 0.12$ \\
DESI\_J1654+0337 & 253.7100 & 3.6283 & 0.6408 & (f) & $134$ & \asymerr{$_{-9}^{+9}$} & $214$ & \asymerr{$_{-66}^{+49}$} & $767$ & \asymerr{$_{-8}^{+8}$} & $711$ & \asymerr{$_{-7}^{+7}$} & $238$ & \asymerr{$_{-2}^{+2}$} & $228$ & \asymerr{$_{-5}^{+5}$} & $2.26$ & \asymerr{$_{-0.06}^{+0.07}$} & $43.17 \pm 0.12$ \\
DESI\_J1717+3807 & 259.4240 & 38.1312 & 0.1959 & (f) & $143$ & \asymerr{$_{-1}^{+1}$} & $<$ & $40$ & $987$ & \asymerr{$_{-8}^{+8}$} & $844$ & \asymerr{$_{-5}^{+5}$} & $247$ & \asymerr{$_{-2}^{+2}$} & $168$ & \asymerr{$_{-4}^{+4}$} & $0.70$ & \asymerr{$_{-0.02}^{+0.02}$} & $43.47 \pm 0.04$ \\
DESI\_J1909+5831 & 287.4760 & 58.5201 & 0.4273 & (f) & $104$ & \asymerr{$_{-3}^{+4}$} & $218$ & \asymerr{$_{-141}^{+129}$} & $485$ & \asymerr{$_{-27}^{+28}$} & $506$ & \asymerr{$_{-24}^{+25}$} & $19$ & \asymerr{$_{-6}^{+7}$} & $170$ & \asymerr{$_{-15}^{+15}$} & $2.72$ & \asymerr{$_{-0.70}^{+1.08}$} & $43.04 \pm 0.23$ \\
DESI\_J2127-0448 & 321.8580 & -4.8025 & 0.5842 & (f) & $180$ & \asymerr{$_{-28}^{+26}$} & $<$ & $653$ & $429$ & \asymerr{$_{-48}^{+31}$} & $485$ & \asymerr{$_{-51}^{+33}$} & $-53$ & \asymerr{$_{-8}^{+6}$} & $163$ & \asymerr{$_{-19}^{+20}$} & $6.65$ & \asymerr{$_{-3.68}^{+7.64}$} & $42.63 \pm 0.27$ \\
DESI\_J2255+1542 & 343.8980 & 15.7045 & 0.4273 & (f) & $90$ & \asymerr{$_{-4}^{+4}$} & $<$ & $353$ & $526$ & \asymerr{$_{-35}^{+38}$} & $485$ & \asymerr{$_{-30}^{+32}$} & $-14$ & \asymerr{$_{-11}^{+8}$} & $215$ & \asymerr{$_{-19}^{+23}$} & $4.60$ & \asymerr{$_{-1.07}^{+1.69}$} & $42.55 \pm 0.36$ \\
FRESCO-GN-15498 & 189.2855 & 62.2808 & 5.0867 & (d) & $60$ & \asymerr{$_{-25}^{+19}$} & $390$ & \asymerr{$_{-57}^{+53}$} & $679$ & \asymerr{$_{-21}^{+21}$} & $688$ & \asymerr{$_{-21}^{+22}$} & $140$ & \asymerr{$_{-13}^{+8}$} & $99$ & \asymerr{$_{-6}^{+7}$} & $1.40$ & \asymerr{$_{-0.09}^{+0.10}$} & $43.25 \pm 0.17$ \\
G23\_4286 & 3.6192 & -30.4233 & 5.8287 & (c,d) & $189$ & \asymerr{$_{-30}^{+33}$} & $<$ & $639$ & $643$ & \asymerr{$_{-49}^{+44}$} & $629$ & \asymerr{$_{-49}^{+47}$} & $120$ & \asymerr{$_{-16}^{+20}$} & $89$ & \asymerr{$_{-19}^{+25}$} & $0.89$ & \asymerr{$_{-0.36}^{+0.78}$} & $43.16 \pm 0.05$ \\
GDS-13704 & 53.1265 & -27.8181 & 5.9187 & (g) & $207$ & \asymerr{$_{-13}^{+13}$} & $<$ & $367$ & $518$ & \asymerr{$_{-41}^{+44}$} & $501$ & \asymerr{$_{-54}^{+57}$} & $303$ & \asymerr{$_{-41}^{+37}$} & $486$ & \asymerr{$_{-68}^{+76}$} & $1.10$ & \asymerr{$_{-0.14}^{+0.16}$} & $43.29 \pm 0.03$ \\
GLIMPSE-17775 & 342.2008 & -44.5437 & 3.5025 & (h) & $314$ & \asymerr{$_{-6}^{+6}$} & $267$ & \asymerr{$_{-106}^{+115}$} & $902$ & \asymerr{$_{-7}^{+7}$} & $734$ & \asymerr{$_{-6}^{+6}$} & $244$ & \asymerr{$_{-27}^{+27}$} & $563$ & \asymerr{$_{-35}^{+34}$} & $0.26$ & \asymerr{$_{-0.02}^{+0.03}$} & $43.39 \pm 0.00$ \\
JADES-GN-28074 & 189.0646 & 62.2738 & 2.2601 & (c) & $266$ & \asymerr{$_{-3}^{+3}$} & $264$ & \asymerr{$_{-43}^{+46}$} & $949$ & \asymerr{$_{-6}^{+7}$} & $943$ & \asymerr{$_{-6}^{+6}$} & $329$ & \asymerr{$_{-7}^{+7}$} & $513$ & \asymerr{$_{-9}^{+9}$} & $1.70$ & \asymerr{$_{-0.04}^{+0.04}$} & $43.66 \pm 0.01$ \\
JADES-GN-38147 & 189.2707 & 62.1484 & 5.8674 & (e) & $340$ & \asymerr{$_{-21}^{+24}$} & $<$ & $740$ & $615$ & \asymerr{$_{-47}^{+46}$} & $793$ & \asymerr{$_{-58}^{+61}$} & $205$ & \asymerr{$_{-29}^{+30}$} & $243$ & \asymerr{$_{-41}^{+65}$} & $1.51$ & \asymerr{$_{-0.50}^{+1.07}$} & $43.73 \pm 0.04$ \\
JADES-GN-68797 & 189.2291 & 62.1462 & 5.0392 & (c,e,h) & $430$ & \asymerr{$_{-23}^{+24}$} & $<$ & $126$ & $935$ & \asymerr{$_{-18}^{+19}$} & $1026$ & \asymerr{$_{-20}^{+20}$} & $243$ & \asymerr{$_{-9}^{+8}$} & $317$ & \asymerr{$_{-11}^{+12}$} & $2.26$ & \asymerr{$_{-0.13}^{+0.15}$} & $43.47 \pm 0.03$ \\
JADES-GS-204851 & 53.1386 & -27.7903 & 5.4813 & (c) & $307$ & \asymerr{$_{-21}^{+29}$} & $<$ & $611$ & $698$ & \asymerr{$_{-52}^{+58}$} & $768$ & \asymerr{$_{-58}^{+63}$} & $175$ & \asymerr{$_{-31}^{+24}$} & $256$ & \asymerr{$_{-47}^{+46}$} & $1.50$ & \asymerr{$_{-0.36}^{+0.73}$} & $43.39 \pm 0.06$ \\
OCEANS-101393 & 214.8494 & 52.8118 & 3.8501 & (i) & $119$ & \asymerr{$_{-41}^{+47}$} & $<$ & $335$ & $429$ & \asymerr{$_{-26}^{+27}$} & $460$ & \asymerr{$_{-26}^{+27}$} & $16$ & \asymerr{$_{-9}^{+17}$} & $221$ & \asymerr{$_{-40}^{+48}$} & $1.04$ & \asymerr{$_{-0.51}^{+2.50}$} & $42.93 \pm 0.16$ \\
OCEANS-102364 & 215.0221 & 52.9208 & 4.5421 & (i) & $142$ & \asymerr{$_{-7}^{+7}$} & $576$ & \asymerr{$_{-52}^{+49}$} & $578$ & \asymerr{$_{-19}^{+17}$} & $557$ & \asymerr{$_{-18}^{+18}$} & $162$ & \asymerr{$_{-3}^{+3}$} & $112$ & \asymerr{$_{-6}^{+6}$} & $1.16$ & \asymerr{$_{-0.07}^{+0.07}$} & $43.22 \pm 0.03$ \\
PAN-1115 & 40.0158 & -1.6594 & 1.7311 & (j) & $152$ & \asymerr{$_{-12}^{+13}$} & $625$ & \asymerr{$_{-82}^{+75}$} & $782$ & \asymerr{$_{-24}^{+23}$} & $649$ & \asymerr{$_{-27}^{+26}$} & $116$ & \asymerr{$_{-5}^{+5}$} & $258$ & \asymerr{$_{-13}^{+13}$} & $12.77$ & \asymerr{$_{-2.65}^{+3.98}$} & $42.84 \pm 0.09$ \\
RUBIES-EGS-28812 & 214.9241 & 52.8491 & 4.2243 & (c) & $280$ & \asymerr{$_{-26}^{+32}$} & $<$ & $486$ & $677$ & \asymerr{$_{-49}^{+52}$} & $612$ & \asymerr{$_{-38}^{+41}$} & $236$ & \asymerr{$_{-66}^{+61}$} & $280$ & \asymerr{$_{-65}^{+79}$} & $1.18$ & \asymerr{$_{-0.29}^{+0.97}$} & $43.15 \pm 0.04$ \\
RUBIES-EGS-42046 & 214.7954 & 52.7888 & 5.2762 & (c,e,h,k) & $340$ & \asymerr{$_{-16}^{+15}$} & $<$ & $492$ & $905$ & \asymerr{$_{-22}^{+22}$} & $922$ & \asymerr{$_{-23}^{+24}$} & $323$ & \asymerr{$_{-35}^{+28}$} & $594$ & \asymerr{$_{-42}^{+46}$} & $1.42$ & \asymerr{$_{-0.07}^{+0.09}$} & $43.73 \pm 0.04$ \\
RUBIES-EGS-55604 & 214.9830 & 52.9560 & 6.9835 & (c,h,k) & $544$ & \asymerr{$_{-59}^{+59}$} & $175$ & \asymerr{$_{-99}^{+122}$} & $936$ & \asymerr{$_{-30}^{+30}$} & $1008$ & \asymerr{$_{-36}^{+36}$} & $272$ & \asymerr{$_{-6}^{+6}$} & $246$ & \asymerr{$_{-12}^{+13}$} & $2.96$ & \asymerr{$_{-0.38}^{+0.45}$} & $44.13 \pm 0.02$ \\
RUBIES-UDS-182791 & 34.2138 & -5.0870 & 4.7149 & (c,k) & $240$ & \asymerr{$_{-10}^{+9}$} & $<$ & $421$ & $876$ & \asymerr{$_{-34}^{+35}$} & $1083$ & \asymerr{$_{-38}^{+42}$} & $249$ & \asymerr{$_{-48}^{+45}$} & $403$ & \asymerr{$_{-65}^{+56}$} & $0.76$ & \asymerr{$_{-0.10}^{+0.15}$} & $43.43 \pm 0.06$ \\
SDSS\_J1022+0841 & 155.5355 & 8.6989 & 0.2227 & (l) & $111$ & \asymerr{$_{-4}^{+4}$} & $123$ & \asymerr{$_{-75}^{+72}$} & $563$ & \asymerr{$_{-4}^{+4}$} & $571$ & \asymerr{$_{-4}^{+4}$} & $-5$ & \asymerr{$_{-1}^{+1}$} & $173$ & \asymerr{$_{-7}^{+7}$} & $1.52$ & \asymerr{$_{-0.24}^{+0.32}$} & $42.96 \pm 0.13$ \\
SDSS\_J1025+1402 & 156.3762 & 14.0359 & 0.1006 & (l) & $172$ & \asymerr{$_{-1}^{+1}$} & $156$ & \asymerr{$_{-15}^{+16}$} & $504$ & \asymerr{$_{-1}^{+1}$} & $522$ & \asymerr{$_{-1}^{+1}$} & $175$ & \asymerr{$_{-1}^{+1}$} & $136$ & \asymerr{$_{-1}^{+1}$} & $0.89$ & \asymerr{$_{-0.01}^{+0.01}$} & $42.65 \pm 0.08$ \\
XMMLSS-z2LRD1 & 34.3009 & -4.6948 & 2.2570 & (m) & $195$ & \asymerr{$_{-17}^{+22}$} & $<$ & $401$ & $659$ & \asymerr{$_{-48}^{+53}$} & $685$ & \asymerr{$_{-53}^{+59}$} & $170$ & \asymerr{$_{-55}^{+73}$} & $272$ & \asymerr{$_{-97}^{+165}$} & $0.25$ & \asymerr{$_{-0.08}^{+0.17}$} & $43.61$ \\
    \midrule
    \multicolumn{20}{c}{\textbf{Population 2s (14 objects)}} \\
Abell2744-45924 & 3.5848 & -30.3436 & 4.4648 & (d) & $323$ & \asymerr{$_{-11}^{+11}$} & $276$ & \asymerr{$_{-188}^{+182}$} & $1148$ & \asymerr{$_{-10}^{+9}$} & $1103$ & \asymerr{$_{-9}^{+9}$} & $-21$ & \asymerr{$_{-1}^{+1}$} & $285$ & \asymerr{$_{-5}^{+5}$} & $3.23$ & \asymerr{$_{-0.26}^{+0.26}$} & $44.00 \pm 0.00$ \\
DARKHORSE-5070 & 53.0920 & -27.9031 & 3.6433 & (n,o) & $533$ & \asymerr{$_{-15}^{+16}$} & $1003$ & \asymerr{$_{-117}^{+110}$} & $749$ & \asymerr{$_{-22}^{+21}$} & $736$ & \asymerr{$_{-21}^{+22}$} & $-190$ & \asymerr{$_{-15}^{+12}$} & $188$ & \asymerr{$_{-6}^{+7}$} & $1.47$ & \asymerr{$_{-0.22}^{+0.28}$} & $43.14 \pm 0.02$ \\
DEEP23-z2LRD1 & 351.8995 & -0.2282 & 2.2605 & (p) & $180$ & \asymerr{$_{-13}^{+14}$} & $733$ & \asymerr{$_{-452}^{+339}$} & $835$ & \asymerr{$_{-61}^{+60}$} & $995$ & \asymerr{$_{-76}^{+79}$} & $21$ & \asymerr{$_{-18}^{+20}$} & $543$ & \asymerr{$_{-70}^{+71}$} & $1.19$ & \asymerr{$_{-0.27}^{+0.32}$} & $43.53 \pm 0.02$ \\
DeepDive-20910 & 214.9490 & 52.8518 & 3.7197 & (q) & $836$ & \asymerr{$_{-87}^{+88}$} & $1746$ & \asymerr{$_{-200}^{+166}$} & $694$ & \asymerr{$_{-92}^{+101}$} & $684$ & \asymerr{$_{-79}^{+83}$} & $-145$ & \asymerr{$_{-3}^{+5}$} & $89$ & \asymerr{$_{-26}^{+21}$} & $1.52$ & \asymerr{$_{-0.44}^{+1.85}$} & $42.91 \pm 0.03$ \\
DeepDive-51909 & 34.4549 & -5.1327 & 4.6258 & (q) & $468$ & \asymerr{$_{-22}^{+23}$} & $225$ & \asymerr{$_{-139}^{+237}$} & $965$ & \asymerr{$_{-23}^{+24}$} & $982$ & \asymerr{$_{-21}^{+22}$} & $103$ & \asymerr{$_{-6}^{+6}$} & $226$ & \asymerr{$_{-9}^{+9}$} & $1.40$ & \asymerr{$_{-0.13}^{+0.18}$} & $43.47 \pm 0.02$ \\
ECOSMOS-z2LRD1 & 149.8604 & 1.6461 & 2.3910 & (m) & $285$ & \asymerr{$_{-30}^{+35}$} & $<$ & $712$ & $894$ & \asymerr{$_{-76}^{+86}$} & $1045$ & \asymerr{$_{-90}^{+102}$} & $-3$ & \asymerr{$_{-11}^{+12}$} & $165$ & \asymerr{$_{-21}^{+26}$} & $11.21$ & \asymerr{$_{-5.78}^{+17.55}$} & $43.36$ \\
FRESCO-GN-9771 & 189.2810 & 62.2473 & 5.5405 & (d) & $312$ & \asymerr{$_{-3}^{+3}$} & $<$ & $293$ & $1126$ & \asymerr{$_{-8}^{+8}$} & $1032$ & \asymerr{$_{-7}^{+7}$} & $103$ & \asymerr{$_{-3}^{+3}$} & $305$ & \asymerr{$_{-5}^{+5}$} & $2.50$ & \asymerr{$_{-0.15}^{+0.16}$} & $43.80 \pm 0.03$ \\
GTO-WIDE-UDS-4446 & 34.2707 & -5.2177 & 4.6869 & (c) & $162$ & \asymerr{$_{-11}^{+12}$} & $<$ & $366$ & $868$ & \asymerr{$_{-44}^{+47}$} & $895$ & \asymerr{$_{-45}^{+48}$} & $-70$ & \asymerr{$_{-13}^{+15}$} & $109$ & \asymerr{$_{-17}^{+16}$} & $1.58$ & \asymerr{$_{-0.41}^{+0.76}$} & $43.69 \pm 0.03$ \\
J1148-7111 & 177.1017 & 52.9080 & 4.3402 & (r) & $494$ & \asymerr{$_{-97}^{+89}$} & $719$ & \asymerr{$_{-509}^{+671}$} & $776$ & \asymerr{$_{-96}^{+84}$} & $815$ & \asymerr{$_{-96}^{+76}$} & $-102$ & \asymerr{$_{-34}^{+28}$} & $243$ & \asymerr{$_{-35}^{+37}$} & $1.15$ & \asymerr{$_{-0.61}^{+1.21}$} & $43.33 \pm 0.03$ \\
JADES-GS-159717 & 53.0975 & -27.9013 & 5.0776 & (c) & $196$ & \asymerr{$_{-22}^{+22}$} & $831$ & \asymerr{$_{-415}^{+237}$} & $870$ & \asymerr{$_{-75}^{+63}$} & $834$ & \asymerr{$_{-73}^{+63}$} & $3$ & \asymerr{$_{-5}^{+5}$} & $255$ & \asymerr{$_{-33}^{+52}$} & $3.42$ & \asymerr{$_{-1.72}^{+3.63}$} & $43.34 \pm 0.04$ \\
RUBIES-EGS-42232 & 214.8868 & 52.8554 & 4.9529 & (c,e,h,k) & $476$ & \asymerr{$_{-56}^{+57}$} & $<$ & $283$ & $834$ & \asymerr{$_{-83}^{+86}$} & $824$ & \asymerr{$_{-72}^{+75}$} & $-123$ & \asymerr{$_{-6}^{+5}$} & $127$ & \asymerr{$_{-21}^{+25}$} & $12.69$ & \asymerr{$_{-6.68}^{+24.13}$} & $43.14 \pm 0.06$ \\
RUBIES-EGS-49140 & 214.8922 & 52.8774 & 6.6849 & (c,e,h,k) & $117$ & \asymerr{$_{-48}^{+35}$} & $934$ & \asymerr{$_{-399}^{+196}$} & $951$ & \asymerr{$_{-50}^{+43}$} & $981$ & \asymerr{$_{-51}^{+41}$} & $39$ & \asymerr{$_{-10}^{+11}$} & $394$ & \asymerr{$_{-43}^{+50}$} & $0.81$ & \asymerr{$_{-0.11}^{+0.15}$} & $43.74 \pm 0.02$ \\
RUBIES-UDS-154183 & 34.4107 & -5.1297 & 3.5480 & (c,h,k) & $678$ & \asymerr{$_{-102}^{+99}$} & $509$ & \asymerr{$_{-327}^{+603}$} & $805$ & \asymerr{$_{-65}^{+70}$} & $831$ & \asymerr{$_{-58}^{+68}$} & $-96$ & \asymerr{$_{-18}^{+17}$} & $276$ & \asymerr{$_{-27}^{+27}$} & $0.97$ & \asymerr{$_{-0.26}^{+0.53}$} & $42.88 \pm 0.12$ \\
RUBIES-UDS-172350 & 34.3690 & -5.1039 & 5.5827 & (c,h,k) & $555$ & \asymerr{$_{-68}^{+64}$} & $728$ & \asymerr{$_{-470}^{+539}$} & $784$ & \asymerr{$_{-98}^{+94}$} & $707$ & \asymerr{$_{-93}^{+79}$} & $-77$ & \asymerr{$_{-12}^{+12}$} & $194$ & \asymerr{$_{-34}^{+30}$} & $2.72$ & \asymerr{$_{-1.17}^{+4.34}$} & $43.25 \pm 0.13$ \\
    \midrule
    \multicolumn{20}{c}{\textbf{Non-absorption sources (38 objects)}} \\
DARKHORSE-160128 & 53.0503 & -27.9001 & 3.6140 & (n) & $310$ & \asymerr{$_{-17}^{+17}$} & $<$ & $166$ & $628$ & \asymerr{$_{-21}^{+21}$} & $584$ & \asymerr{$_{-18}^{+18}$} &  &  &  &  &  &  & $43.26 \pm 0.01$ \\
DARKHORSE-35453 & 53.0570 & -27.8744 & 3.6598 & (n) & $232$ & \asymerr{$_{-67}^{+63}$} & $580$ & \asymerr{$_{-117}^{+124}$} & $601$ & \asymerr{$_{-31}^{+29}$} & $520$ & \asymerr{$_{-32}^{+32}$} &  &  &  &  &  &  & $42.82 \pm 0.03$ \\
DESI\_J0009+0811 & 2.3634 & 8.1861 & 0.3720 & (f) & $128$ & \asymerr{$_{-2}^{+2}$} & $<$ & $155$ & $399$ & \asymerr{$_{-16}^{+16}$} & $490$ & \asymerr{$_{-17}^{+17}$} &  &  &  &  &  &  & $42.63 \pm 0.15$ \\
DESI\_J0243+0349 & 40.9083 & 3.8211 & 0.4584 & (f) & $113$ & \asymerr{$_{-3}^{+3}$} & $<$ & $150$ & $508$ & \asymerr{$_{-18}^{+19}$} & $573$ & \asymerr{$_{-21}^{+22}$} &  &  &  &  &  &  & $42.82 \pm 0.22$ \\
DESI\_J0829+1312 & 127.3390 & 13.2104 & 0.3986 & (f) & $103$ & \asymerr{$_{-1}^{+1}$} & $286$ & \asymerr{$_{-78}^{+58}$} & $649$ & \asymerr{$_{-10}^{+10}$} & $675$ & \asymerr{$_{-10}^{+10}$} &  &  &  &  &  &  & $43.27 \pm 0.09$ \\
DESI\_J1042+3721 & 160.6770 & 37.3632 & 0.6080 & (f) & $682$ & \asymerr{$_{-200}^{+173}$} & $553$ & \asymerr{$_{-61}^{+47}$} & $771$ & \asymerr{$_{-24}^{+34}$} & $699$ & \asymerr{$_{-17}^{+17}$} &  &  &  &  &  &  & $43.36 \pm 0.12$ \\
DESI\_J1056+2754 & 164.0840 & 27.9044 & 0.4617 & (f) & $97$ & \asymerr{$_{-2}^{+2}$} & $<$ & $146$ & $536$ & \asymerr{$_{-25}^{+25}$} & $495$ & \asymerr{$_{-22}^{+23}$} &  &  &  &  &  &  & $43.20 \pm 0.14$ \\
DESI\_J1502+0250 & 225.7180 & 2.8411 & 0.2906 & (f) & $96$ & \asymerr{$_{-2}^{+2}$} & $123$ & \asymerr{$_{-25}^{+23}$} & $555$ & \asymerr{$_{-13}^{+13}$} & $426$ & \asymerr{$_{-8}^{+9}$} &  &  &  &  &  &  & $42.80 \pm 0.20$ \\
FRESCO-GN-12839 & 189.3443 & 62.2634 & 5.2414 & (r) & $323$ & \asymerr{$_{-51}^{+52}$} & $1448$ & \asymerr{$_{-308}^{+320}$} & $655$ & \asymerr{$_{-144}^{+109}$} & $477$ & \asymerr{$_{-132}^{+102}$} &  &  &  &  &  &  & $43.48 \pm 0.07$ \\
FRESCO-GN-4014 & 189.3001 & 62.2120 & 5.2280 & (r) & $241$ & \asymerr{$_{-42}^{+42}$} & $<$ & $1355$ & $816$ & \asymerr{$_{-147}^{+117}$} & $681$ & \asymerr{$_{-150}^{+99}$} &  &  &  &  &  &  & $42.58 \pm 0.55$ \\
G23\_13821 & 3.6206 & -30.4000 & 6.3441 & (c,d) & $107$ & \asymerr{$_{-42}^{+40}$} & $<$ & $402$ & $656$ & \asymerr{$_{-46}^{+49}$} & $639$ & \asymerr{$_{-49}^{+51}$} &  &  &  &  &  &  & $43.18 \pm 0.05$ \\
GDN-PAH-14 & 189.1998 & 62.1615 & 5.1829 & (h) & $390$ & \asymerr{$_{-33}^{+37}$} & $396$ & \asymerr{$_{-235}^{+574}$} & $1638$ & \asymerr{$_{-61}^{+55}$} & $1341$ & \asymerr{$_{-46}^{+41}$} &  &  &  &  &  &  & $44.42 \pm 0.00$ \\
GLIMPSE-43084 & 342.2334 & -44.5391 & 3.7482 & (h) & $264$ & \asymerr{$_{-22}^{+20}$} & $<$ & $255$ & $562$ & \asymerr{$_{-21}^{+22}$} & $569$ & \asymerr{$_{-19}^{+20}$} &  &  &  &  &  &  & $43.48 \pm 0.00$ \\
J0100-12446 & 15.0482 & 28.0097 & 4.6989 & (r) & $289$ & \asymerr{$_{-25}^{+27}$} & $<$ & $481$ & $481$ & \asymerr{$_{-28}^{+28}$} & $515$ & \asymerr{$_{-30}^{+30}$} &  &  &  &  &  &  & $43.45 \pm 0.02$ \\
J0100-16221 & 15.0340 & 28.0516 & 4.3490 & (r) & $389$ & \asymerr{$_{-82}^{+81}$} & $<$ & $321$ & $699$ & \asymerr{$_{-51}^{+55}$} & $667$ & \asymerr{$_{-40}^{+44}$} &  &  &  &  &  &  & $43.43 \pm 0.02$ \\
J0100-2017 & 15.0580 & 28.0724 & 4.9380 & (r) & $313$ & \asymerr{$_{-25}^{+26}$} & $<$ & $1110$ & $724$ & \asymerr{$_{-136}^{+130}$} & $641$ & \asymerr{$_{-117}^{+103}$} &  &  &  &  &  &  & $43.54 \pm 0.01$ \\
J1120-14389 & 170.0037 & 6.7196 & 4.8969 & (r) & $149$ & \asymerr{$_{-34}^{+37}$} & $459$ & \asymerr{$_{-165}^{+166}$} & $659$ & \asymerr{$_{-58}^{+57}$} & $725$ & \asymerr{$_{-59}^{+59}$} &  &  &  &  &  &  & $43.46 \pm 0.01$ \\
JADES-GN-53501 & 189.2951 & 62.1936 & 3.4297 & (c,e) & $174$ & \asymerr{$_{-12}^{+13}$} & $<$ & $337$ & $467$ & \asymerr{$_{-45}^{+47}$} & $590$ & \asymerr{$_{-41}^{+45}$} &  &  &  &  &  &  & $43.21 \pm 0.06$ \\
JADES-GN-73488 & 189.1974 & 62.1772 & 4.1326 & (c,e,g) & $131$ & \asymerr{$_{-5}^{+5}$} & $106$ & \asymerr{$_{-53}^{+51}$} & $577$ & \asymerr{$_{-20}^{+21}$} & $687$ & \asymerr{$_{-22}^{+24}$} &  &  &  &  &  &  & $43.34 \pm 0.03$ \\
JADES-GN-954 & 189.1520 & 62.2596 & 6.7605 & (g,h) & $209$ & \asymerr{$_{-14}^{+14}$} & $913$ & \asymerr{$_{-405}^{+331}$} & $667$ & \asymerr{$_{-129}^{+106}$} & $822$ & \asymerr{$_{-143}^{+119}$} &  &  &  &  &  &  & $43.76 \pm 0.03$ \\
JADES-GS-38562 & 53.1359 & -27.8716 & 4.8215 & (c) & $161$ & \asymerr{$_{-7}^{+7}$} & $<$ & $489$ & $730$ & \asymerr{$_{-72}^{+79}$} & $649$ & \asymerr{$_{-71}^{+78}$} &  &  &  &  &  &  & $43.37 \pm 0.04$ \\
OCEANS-1794 & 214.8148 & 52.7490 & 3.6810 & (i) & $195$ & \asymerr{$_{-5}^{+5}$} & $<$ & $404$ & $651$ & \asymerr{$_{-67}^{+70}$} & $504$ & \asymerr{$_{-52}^{+56}$} &  &  &  &  &  &  & $43.44 \pm 0.02$ \\
RUBIES-EGS-37124 & 214.9910 & 52.9165 & 5.6820 & (c,k) & $178$ & \asymerr{$_{-109}^{+190}$} & $<$ & $399$ & $572$ & \asymerr{$_{-60}^{+76}$} & $562$ & \asymerr{$_{-55}^{+63}$} &  &  &  &  &  &  & $43.05 \pm 0.04$ \\
RUBIES-EGS-50052 & 214.8235 & 52.8303 & 5.2395 & (e) & $234$ & \asymerr{$_{-5}^{+5}$} & $<$ & $580$ & $800$ & \asymerr{$_{-51}^{+52}$} & $752$ & \asymerr{$_{-46}^{+49}$} &  &  &  &  &  &  & $43.72 \pm 0.03$ \\
RUBIES-EGS-50812 & 214.8455 & 52.8483 & 3.5199 & (s) & $352$ & \asymerr{$_{-5}^{+5}$} & $<$ & $686$ & $640$ & \asymerr{$_{-36}^{+36}$} & $658$ & \asymerr{$_{-37}^{+36}$} &  &  &  &  &  &  & $43.05 \pm 0.10$ \\
RUBIES-EGS-60935 & 214.9234 & 52.9256 & 5.2875 & (t) & $292$ & \asymerr{$_{-30}^{+32}$} & $<$ & $529$ & $772$ & \asymerr{$_{-45}^{+49}$} & $736$ & \asymerr{$_{-46}^{+49}$} &  &  &  &  &  &  & $43.30 \pm 0.01$ \\
RUBIES-EGS-925921 & 215.0751 & 52.9438 & 6.9452 & (u) & $232$ & \asymerr{$_{-29}^{+32}$} & $<$ & $1003$ & $1176$ & \asymerr{$_{-228}^{+279}$} & $1338$ & \asymerr{$_{-267}^{+339}$} &  &  &  &  &  &  & $43.53 \pm 0.09$ \\
RUBIES-EGS-926125 & 215.1371 & 52.9886 & 5.2855 & (c,k) & $214$ & \asymerr{$_{-25}^{+23}$} & $687$ & \asymerr{$_{-444}^{+319}$} & $555$ & \asymerr{$_{-106}^{+72}$} & $563$ & \asymerr{$_{-97}^{+67}$} &  &  &  &  &  &  & $43.13 \pm 0.02$ \\
RUBIES-UDS-119957 & 34.2689 & -5.1767 & 4.1489 & (c,h,k) & $236$ & \asymerr{$_{-33}^{+31}$} & $<$ & $797$ & $576$ & \asymerr{$_{-65}^{+61}$} & $580$ & \asymerr{$_{-65}^{+60}$} &  &  &  &  &  &  & $42.97 \pm 0.12$ \\
RUBIES-UDS-139709 & 34.2960 & -5.1499 & 5.6835 & (c) & $333$ & \asymerr{$_{-33}^{+37}$} & $<$ & $1154$ & $1016$ & \asymerr{$_{-136}^{+129}$} & $877$ & \asymerr{$_{-123}^{+111}$} &  &  &  &  &  &  & $43.45 \pm 0.01$ \\
RUBIES-UDS-149298 & 34.4243 & -5.1365 & 5.1474 & (c,k) & $205$ & \asymerr{$_{-20}^{+21}$} & $<$ & $901$ & $364$ & \asymerr{$_{-113}^{+98}$} & $534$ & \asymerr{$_{-130}^{+123}$} &  &  &  &  &  &  & $43.47 \pm 0.01$ \\
RUBIES-UDS-29813 & 34.4534 & -5.2707 & 5.4391 & (c,k) & $243$ & \asymerr{$_{-14}^{+14}$} & $<$ & $681$ & $698$ & \asymerr{$_{-93}^{+106}$} & $803$ & \asymerr{$_{-103}^{+118}$} &  &  &  &  &  &  & $43.15 \pm 0.18$ \\
RUBIES-UDS-31747 & 34.2238 & -5.2602 & 4.1293 & (c,h,k) & $76$ & \asymerr{$_{-43}^{+57}$} & $563$ & \asymerr{$_{-118}^{+119}$} & $436$ & \asymerr{$_{-53}^{+52}$} & $506$ & \asymerr{$_{-52}^{+50}$} &  &  &  &  &  &  & $42.97 \pm 0.13$ \\
RUBIES-UDS-44043 & 34.2418 & -5.2394 & 3.4987 & (t) & $183$ & \asymerr{$_{-58}^{+47}$} & $<$ & $690$ & $990$ & \asymerr{$_{-121}^{+128}$} & $777$ & \asymerr{$_{-95}^{+106}$} &  &  &  &  &  &  & $42.74 \pm 0.17$ \\
RUBIES-UDS-47509 & 34.2646 & -5.2326 & 5.6716 & (c) & $313$ & \asymerr{$_{-17}^{+18}$} & $<$ & $485$ & $720$ & \asymerr{$_{-87}^{+100}$} & $915$ & \asymerr{$_{-93}^{+106}$} &  &  &  &  &  &  & $43.64 \pm 0.06$ \\
RUBIES-UDS-807469 & 34.3761 & -5.3104 & 6.7753 & (c,k) & $210$ & \asymerr{$_{-31}^{+36}$} & $521$ & \asymerr{$_{-290}^{+270}$} & $605$ & \asymerr{$_{-89}^{+89}$} & $750$ & \asymerr{$_{-107}^{+109}$} &  &  &  &  &  &  & $43.62 \pm 0.04$ \\
RUBIES-UDS-970351 & 34.2619 & -5.1052 & 5.2823 & (k) & $204$ & \asymerr{$_{-52}^{+133}$} & $<$ & $1011$ & $813$ & \asymerr{$_{-165}^{+218}$} & $782$ & \asymerr{$_{-179}^{+226}$} &  &  &  &  &  &  & $43.17 \pm 0.19$ \\
XMMLSS-z2LRD2 & 34.4148 & -5.1374 & 2.1010 & (m) & $206$ & \asymerr{$_{-40}^{+47}$} & $553$ & \asymerr{$_{-154}^{+154}$} & $642$ & \asymerr{$_{-60}^{+62}$} & $749$ & \asymerr{$_{-64}^{+68}$} & & & & & & & $43.34$ \\
\end{longtable}
 {\footnotesize
        \footnotesize
        \textbf{Notes.}\\
        $\bullet$ The subscripts $n$, $c$, and $a$ denote the narrow, core, and absorption components, respectively.\\
        $\bullet$ FWHM denotes the full width at half maximum of a Gaussian profile. The reported values are not corrected for instrumental broadening.\\
        $\bullet$ For the absorption component, $\mathrm{FWHM}_{\rm a}=2\sqrt{2\ln 2}\,\sigma_{\rm a}$.\\
        $\bullet$ References: 
        (a) \cite{Tang2026}; 
        (b) \cite{Baggen2026}; 
        (c) \cite{deGraaff2025a}; 
        (d) \cite{Scholtz2026}; 
        (e) \cite{Rusakov2026}; 
        (f) \cite{Lin2026b}; 
        (g) \cite{Rinaldi2025}; 
        (h) \cite{Sneppen2026}; 
        (i) \cite{Davis2026}; 
        (j) \cite{Torralba2026}; 
        (k) \cite{Hviding2025}; 
        (l) \cite{Lin2026a}; 
        (m) \cite{Lyon2026};
        (n) \cite{DEugenio2026}; 
        (o) \cite{Juodzbalis2026}; 
        (p) \cite{Ma2026}; 
        (q) \cite{Yanagiesawa2026}; 
        (r) \cite{Matthee2024}; 
        (s) \cite{Barro2026}; 
        (t) \cite{Kocevski2025}; 
        (u) \cite{Asada2026}.\\
        $\bullet$ Amplification factors of luminosities due to gravitational lensing are corrected for objects: GLIMPSE\_17775 \citep{Kokorev2026}, G23\_4286, G23\_13821, Abell2744-45924, Abell2744-36000 \citep{Greene2024}, Abell2744-QSO1 and Abell2744-1130 \citep{Tang2026}. 
        }
\end{ThreePartTable}

\clearpage
\begingroup
\renewcommand{\baselinestretch}{1.2}\footnotesize\selectfont
\setlength{\tabcolsep}{4pt}
\renewcommand{\arraystretch}{0.944}
\ifdefined\extrarowheight\setlength{\extrarowheight}{0pt}\fi
\setcounter{LTchunksize}{100}
\begin{ThreePartTable}
\begin{longtable}{@{}ll*{11}{c}@{}}
\caption{\textbf{Model parameters for solutions MR1--MR6 and A--E.}}\label{tab:combined-model-parameters}\\
\toprule
\textbf{Model parameters} & \textbf{Physical meanings} & \textbf{MR1} & \textbf{MR2} & \textbf{MR3} & \textbf{MR4} & \textbf{MR5} & \textbf{MR6} & \textbf{A} & \textbf{B} & \textbf{C} & \textbf{D} & \textbf{E} \\
\midrule
\endfirsthead
\endhead
\endfoot
\endlastfoot
\multicolumn{13}{l}{\textbf{Primordial Cloud}}\\*
$K_{\rm g}$ $(10^{26}\,{\rm cgs})$ & Polytropic coefficient & $1.6$ & $1.7$ & $2.8$ & $4.6$ & $6.4$ & $13.0$ & $1.4$ & $1.6$ & $2.5$ & $2.5$ & $1.1$ \\
$K_{\star,\rm g}$ $(10^{-4}\,{\rm Myr}^{-1})$ & Star-formation coefficient & $2$ & $2$ & $2$ & $2$ & $2$ & $2$ & $2$ & $2$ & $2$ & $2$ & $2$ \\
$M_{\rm gas,0}$ ($10^{10}\,M_\odot$) & Initial primordial gas mass & $0.55$ & $0.72$ & $1.40$ & $2.70$ & $4.70$ & $9.90$ & $0.72$ & $0.72$ & $1.40$ & $1.40$ & $1.40$ \\
$q_{\rm g}$ & Radial density power-law index & $2.8$ & $2.8$ & $2.8$ & $2.8$ & $2.8$ & $2.7$ & $3.9$ & $5.4$ & $4.5$ & $4.7$ & $5.3$ \\
$R_{\rm gas,0}$ (kpc) & Initial outer cloud radius & $0.88$ & $0.96$ & $1.20$ & $1.50$ & $1.85$ & $2.40$ & $0.96$ & $0.96$ & $1.20$ & $1.20$ & $1.20$ \\
$\gamma$ & Polytropic exponent & $1.6$ & $1.6$ & $1.6$ & $1.6$ & $1.6$ & $1.6$ & $1.6$ & $1.6$ & $1.6$ & $1.6$ & $1.6$ \\
\midrule
\multicolumn{13}{l}{\textbf{Proto-Bulge}}\\*
$M_{\rm PB}$ ($10^9\,M_\odot$) & Mass of proto-bulge & $0.75$ & $0.50$ & $1.00$ & $2.00$ & $5.50$ & $18.00$ & $0.50$ & $0.50$ & $1.00$ & $1.00$ & $1.00$ \\
$R_{\rm PB}$ (pc) & Radius of proto-bulge & $35$ & $40$ & $50$ & $60$ & $75$ & $100$ & $40$ & $40$ & $50$ & $50$ & $50$ \\
\midrule
\multicolumn{13}{l}{\textbf{Stellar Feedback}}\\*
$a_{\rm t}$ & Weight of declining power-law term & $0.3$ & $0.3$ & $0.3$ & $0.3$ & $0.3$ & $7.9$ & $0.3$ & $0.3$ & $0.3$ & $0.3$ & $0.3$ \\
$\dot P_0$ ($10^{36}\,\mathrm{dyn}$) & Momentum normalization & $2.6$ & $3.2$ & $8.0$ & $19.8$ & $50.5$ & $1410.0$ & $2.8$ & $2.9$ & $7.1$ & $7.4$ & $5.0$ \\
$t_0$ (Myr) & Double-power-law reference time & $2.8$ & $2.8$ & $2.8$ & $2.8$ & $2.8$ & $3.2$ & $2.8$ & $2.8$ & $2.8$ & $2.8$ & $2.8$ \\
$V_{\rm SF,0}$ ($10^3\,\mathrm{km\,s^{-1}}$) & Wind launch speed & $4$ & $4$ & $4$ & $4$ & $4$ & $4$ & $4$ & $4$ & $4$ & $4$ & $4$ \\
$\gamma_1$ & Rise exponent & $3.3$ & $3.3$ & $3.3$ & $3.3$ & $3.3$ & $5.7$ & $3.1$ & $3.0$ & $3.1$ & $3.3$ & $2.5$ \\
$\gamma_2$ & Decline exponent & $3.5$ & $3.5$ & $3.5$ & $3.5$ & $3.5$ & $1.9$ & $5.0$ & $3.1$ & $4.0$ & $4.8$ & $6.4$ \\
\midrule
\multicolumn{13}{l}{\textbf{Slim Shell}}\\*
$c_0$ $(10^{-3})$ & Pressure balance parameter & $3.5$ & $3.5$ & $2.3$ & $1.5$ & $0.9$ & $0.6$ & $3.3$ & $3.5$ & $2.4$ & $2.5$ & $2.8$ \\
$K_{\star,\rm sh}$ $(10^{-4}\,{\rm Myr}^{-1})$ & Star-formation coefficient & $3$ & $3$ & $3$ & $3$ & $3$ & $3$ & $3$ & $3$ & $3$ & $3$ & $3$ \\
$\alpha$ & Dispersion factor & $0.18$ & $0.18$ & $0.18$ & $0.18$ & $0.18$ & $0.18$ & $0.18$ & $0.18$ & $0.18$ & $0.18$ & $0.13$ \\
$\beta$ & Thickness factor & $1$ & $1$ & $1$ & $1$ & $1$ & $1$ & $1$ & $1$ & $1$ & $1$ & $1$ \\
$\eta_{\rm e}$ & Free-free emission efficiency & $0.20$ & $0.30$ & $0.24$ & $0.17$ & $0.10$ & $0.06$ & $0.23$ & $0.20$ & $0.15$ & $0.15$ & $0.18$ \\
\bottomrule
\end{longtable}
\end{ThreePartTable}
\endgroup

\end{document}